\pdfoutput=1   %
\documentclass[journal]{IEEEtran}
\usepackage{amsmath}
\usepackage{amsfonts}
\usepackage{amssymb}
\usepackage{amsthm}
\usepackage{newtxtext,newtxmath}
\usepackage{bm}  %
\usepackage{algorithm}
\usepackage{algpseudocode}
\usepackage{graphicx}
\usepackage{booktabs}
\usepackage{array}
\usepackage{cite}
\usepackage[table]{xcolor}
\usepackage{tikz}
\usepackage{url}
\usepackage[colorlinks=true, linkcolor=blue, citecolor=blue, urlcolor=blue]{hyperref}
\DeclareMathOperator{\tr}{tr}
\DeclareMathOperator{\diag}{diag}
\DeclareMathOperator{\Var}{Var}

\definecolor{breed}{RGB}{214,230,248}
\theoremstyle{plain}
\newtheorem{proposition}{Proposition}
\theoremstyle{definition}

\graphicspath{{figures/}}
\space
\theoremstyle{plain}
\newtheorem{lemma}{Lemma}
\newtheorem{corollary}{Corollary}
\theoremstyle{remark}
\newtheorem{remark}{Remark}   %
\usetikzlibrary{arrows.meta, calc}


\begin{document}

\title{Extended Learning Self-Tuning Regulator: Learning What Repeats and Robust to Changes}  %

\author{Homayoon~Beigi,~\IEEEmembership{Senior~Member,~IEEE}%
\thanks{The author is with the Department of Mechanical Engineering and the Department of Electrical Engineering, Columbia University, New York, NY, USA, and with Recognition Technologies, Inc., South Salem, NY, USA (e-mail: hb87@columbia.edu).}\\[0.8em]%
{\small Columbia University Nonlinear Control Laboratory\\
Technical Report CUNLC-20261209-02\par}}

\maketitle

\begin{abstract}
Robots repeat their tasks, but the trip, payload, friction, or tempo changes between repetitions.  The Learning Self-Tuning Regulator (LSTR) of Li, Beigi, et al. (1990, 1993), tested then on a piezoelectric actuator, learns a local model of the robot at every sampling instant across the repetitions.  Its extension, the ELSTR, also learns along the sampling instants.  In 54 of 70 simulated conditions on two six-link chains, three robots, and a pneumatic-muscle joint, the task or plant changes from trip to trip.  There the ELSTR alone tracked significantly better than the strongest classical iterative learning control (ILC) in 48 and worse in 4, all on the muscle joint.  With its model held over a trip, a change of the plant reaches its position error only through its prediction error.  %
Part of the ELSTR\textquoteright s error still repeats.  This paper splits its velocity error into a prediction error and a shortfall of its law.  The part of their sum that the earlier trips predict leaves a repeatable position error that, for a given mismatch, no proportional gain removes at low frequencies.  Two learning layers aim at it: an offset of the law\textquoteright s reference, learned from the position errors as in ILC (ELSTR+ref), and a correction learned from the law\textquoteright s residual (ELSTR+rc).  %
Over the 70, the ELSTR+ref tracked significantly better than the ELSTR alone in 41 and worse in 6.  Its gains, down to 0.18 of the ELSTR\textquoteright s error, came on idealized chains and with differenced velocities, except on the Pelican.  On the robots a later joint commissioning of the base did as well or better without learning.  The ELSTR+ref\textquoteright s worst repetition was significantly higher than the ELSTR\textquoteright s in none of the 54 that change.  On the serial chain at its higher noise level, on the repeated task and under a drifting friction, the ELSTR with either layer lost 10 to 14\% of the repetitions (error above 0.5~rad).  The ELSTR alone lost under 2\% there.  %
\end{abstract}


\section{Introduction}
\label{sec:intro}

Robots repeat their tasks, but rarely identically.  The {\it Learning Self-Tuning Regulator} (LSTR) of {\it Li, Beigi, et al.} was presented at the ASME Winter Annual Meeting of 1990, was part of a doctoral thesis of 1991, and was published in 1993 (received in May 1990)~\cite{r:beigi-cl-conf-1990,r:beigi-thesis-1991,r:beigi-cl-journal-1993}.  It was tested in experiments on the nonlinear piezoelectric actuator of the tool positioning system of a diamond-turning lathe.  It keeps one estimator of a local model of the plant per sampling instant and updates it across the repetitions.  The model of the next point of the trajectory is thus known before the robot reaches it.  The companion paper~\cite{r-m:beigi-2026-2} revives it, with simulations at a scale that the computers of 1990 did not allow and with bounds on what it knows.  In those simulations the LSTR was the most accurate member of its family at convergence in 33 of 48 conditions.  %
The same paper introduces the {\it Extended LSTR} (ELSTR) and its hybrid start, the H-ELSTR.  At every node of the lattice of repetitions and sampling instants, the ELSTR fuses the prior of the previous instant with that of the previous repetition.  While the plant or the task changes, they learn faster than the LSTR, their worst repetition is lower, and they exhibit no burst at a change of the plant, where the LSTR does~\cite{r-m:beigi-2026-2}.  %

What none of these regulators removes is the error that repeats from one trip to the next.  Classical {\it iterative learning control} (ILC), as practiced by {\it Longman}~\cite{r-m:longman-2000}, removes this error within the passband of its filter.  It does so by a command learned from the tracking errors of the previous repetitions~\cite{r-m:arimoto-1984,r-m:bristow-2006,r-m:ahn-2007}.  However, the command belongs to one trajectory.  When the task stops repeating, it carries the departures of the previous trips into the next one.  The formulation of learning control as an optimization problem in the repetition domain~\cite{r:beigi-cl-conf-1989,r:beigi-cl-conf-1991} identifies, in that domain, the matrix that relates the control history of a repetition to its output history.  The generalized secant learning-adaptive controller~\cite{r:beigi-thesis-1991,r:beigi-cl-journal-1997} identifies the same matrix.  The best learned correction of Section~\ref{sec:floor} is stated in those terms.  This paper asks where the repeatable error of the ELSTR comes from and how it can be removed without losing the ELSTR\textquotesingle s tracking of tasks that change.  It also asks how much that removal costs when the task does change.

Learning across the repetitions has been combined with adaptive and model-based control in several ways.  {\it Sadegh, et al.}~\cite{r-m:sadegh-1990-2} present a unified approach to the design of adaptive and repetitive controllers for robotic manipulators, and {\it Messner, et al.}~\cite{r-m:messner-1991} propose an adaptive learning rule that learns a function of the state rather than of time.  Adaptive ILC has been developed for robot manipulators~\cite{r-m:tayebi-2004} and for discrete-time systems whose trajectory varies from iteration to iteration~\cite{r-m:chi-2008}.  With a high-order internal model, it has also been developed for nonlinear systems whose parameters vary in time and across the iterations~\cite{r-m:yin-2010}.  {\it Lee, et al.}~\cite{r-m:lee-1999-2} combine model predictive control with iterative learning for batch processes.  For tasks that vary, {\it Hoelzle, et al.}~\cite{r-m:hoelzle-2011} propose a basis task approach to ILC, and {\it van Zundert, et al.}~\cite{r-m:vanzundert-2016} treat optimality and flexibility in ILC for varying tasks.  The two learning layers added here have known structures.  The first, the learned reference offset (+ref), shifts the reference of the law.  As in classical ILC, it is learned from the position errors after every repetition.  It thus learns the reference of an inner controller, as the iterative reference learning of {\it Salt Ducaj\'u, et al.}~\cite{r-m:saltducaju-2024} does for the Cartesian impedance control of a manipulator.  The second, the correction (+rc), corrects an inverse-model law from its own residual, in the spirit of the feedback-error learning in the hierarchical model of {\it Kawato, et al.}~\cite{r-m:kawato-1987}.  What this paper adds is specific to the ELSTR.  It splits the velocity error of the ELSTR exactly into the error of its prediction and the shortfall of its law, and it learns a correction from the residual of that law.  It shows that, with the model of the law held over a trip, a change of the plant reaches the position error only through the prediction error.  It derives the map of the law closed with its position loop, through which both layers learn.  It measures the split on the robots, and it evaluates both layers on tasks that change from trip to trip.

This paper makes four contributions.
\begin{enumerate}
\item{{\it Where the repeatable error originates:} The velocity error of the ELSTR splits exactly into the error of its prediction and the shortfall of its law.  An identity of the closed loop (Lemma~\ref{prop:repeat}) is built on the position recursion of~\cite{r-m:beigi-2026-2}.  It shows how the position loop of the law turns the part of their sum that the earlier trips predict into the repeatable error of the measured position.  The sampling term of the reference or the bias of a gyro adds to that part.  With a velocity differenced from the encoder, that loop passes at least half a sample period of a given repeated mismatch into the position error over the trip, whatever the proportional gain (Corollary~\ref{cor:nogain}).}  %
\item{{\it Where a change between the trips enters:} Whatever the plant, the position error of the ELSTR has two terms (Proposition~\ref{prop:plant_p}).  The first is the error that the loop of its law, closed on its own model, leaves when every prediction is exact.  The second is the response of that loop to the prediction error.  With the model held over a trip, a payload, friction, or gravity thus reaches the position error only through the prediction error.  Theorem~2b of~\cite{r-m:beigi-2026-2} bounds that error in every trip under its assumptions.  It reaches the position error through a filter (Proposition~\ref{prop:plant_p}, Corollary~\ref{cor:robust}).  At the gains held on the Pelican, the PUMA 560, and the Delta robot at 1~ms, the $\ell_1$ gain of that filter is 2.5 to 4.1 sample periods.  A new tempo or trip also enters through the first term.  The held model is an idealization, and the bound is qualitative.}  %
\item{{\it Two learning layers:} the learned reference offset (+ref) and a correction of the law learned node by node from its own velocity residual (+rc).  In a model of one joint with its sampling zero, both learn through the law closed with its position loop, a map equal to $1 + O((z-1)^2)$.  Known results of ILC, applied to this map, yield their noise at low frequency in closed form (Proposition~\ref{prop:rc}).  The S setups are those whose velocity is differenced from the encoder.  In a frequency-domain approximation at their commissioned settings, the mean offset converges at every frequency, and the mean correction converges in its passband and not above the crossover.  In the model of a trip of $N$ samples the mean correction diverges, asymptotically by at most 3\% per repetition (Appendix~\ref{app:bf-checks}).  The cause is that its filter acts only on its increment and that the ends of the filter at the start of the trip make the iteration grow.  The correction cannot learn the sampling term of the reference or the bias of a gyro, which the learned reference offset can at its fixed point, well inside the passband of its filter (Corollary~\ref{cor:gamma}).  The convergence of the coupled system, in which the estimators learn from the data that the layers produce, is open.}  %
\item{{\it An evaluation:} Seventy conditions, 48 of them from~\cite{r-m:beigi-2026-2}, cover two idealized six-link chains, models of the Pelican direct-drive arm~\cite{r-m:kelly-2005,r-m:campa-2004}, the PUMA 560~\cite{r-m:armstrong-1986,r-m:corke-1994}, and a Delta robot~\cite{r-m:wu-2024}, and a pneumatic-muscle joint~\cite{r-m:wang-2026}.  Their tasks are repeated exactly, or their trips, variants, payload, friction, or tempo change.  All run under the black-box protocol of~\cite{r-m:beigi-2026-2}.  On the 54 conditions whose task or plant changes from trip to trip, the ELSTR alone tracked better than the strongest classical ILC in 48 and worse in 4, all on the muscle joint.  On those 54, the worst repetition of the ELSTR+ref was significantly higher than that of the ELSTR in none.  In comparisons specified before the runs, the ELSTR+ref tracked better than the ELSTR alone in 41 of the 70 conditions, worse in 6, and not significantly differently in 23, with a median ratio of 0.95.  The ELSTR+rc tracked better than the ELSTR alone in 22, worse in 11, and not significantly differently in 37, with a median ratio of 0.999.  Under a changing tempo the best member with a learning layer, chosen after the runs, tracked better than the best member without one in 3 of the 8 conditions and worse in 4 (Section~\ref{sec:results}).  On the nominal tasks the ratio of the ELSTR+ref to the ELSTR was 0.18 to 0.56 with differenced velocities, except 0.996 on the Pelican, and at least 0.84 with velocity sensors or gyros.  On the Pelican, the PUMA 560, and the Delta robot with differenced velocities, a joint commissioning of the damping and the velocity of the reference was done after the runs.  Without learning, it removed as much of the error of the ELSTR alone as the ELSTR+ref did, or more.  It left about a tenth of that error on the Delta robot and about half on the PUMA 560.  On that base the ELSTR+ref changed the error by a median of $-4$\% to $+6$\% per setup, and the ELSTR+rc by $-3$\% to $+9$\%.  On the muscle joint the layers still cut it to 0.31 and 0.40 of that of the ELSTR (Section~\ref{sec:joint}).}  %
\end{enumerate}

The appendices provide the constants, the robots and tasks, the sensors, the classical ILC, the commissioning, the stopping rule, and the test sets.  They also list the median error of every member and the first repetitions of every condition whose task changes.  They end with the commissioning of the learning layers as it ran and with further checks of the layers.  The other members of the family are in the companion paper~\cite{r-m:beigi-2026-2}.

\section{The ELSTR Family in Brief}
\label{sec:family}

This section presents the members of the family as far as this paper needs them, in the notation of Table~\ref{tab:nomen}, and~\cite{r-m:beigi-2026-2} derives them.  A robot with $n$ joints repeatedly executes a task of $N$ samples of period $T_s$.  The repetitions, which we also call {\it trips}, are indexed by $j$, with repetition 0 the first, and the data by the node $(j,k)$ of the lattice of repetitions and sampling instants.  The reference of trip $j$, $\mathbf{q}_{d,j}(k)$ and $\dot{\mathbf{q}}_{d,j}(k)$, is known at its start, and every trip starts at rest at the first point of its own reference.  The joint states are measured with additive noise,
\begin{equation}
\hat{\mathbf{q}}_j(k) = \mathbf{q}_j(k) + \mathbf{n}_{q,j}(k), \qquad
\hat{\mathbf{v}}_j(k) = \dot{\mathbf{q}}_j(k) + \mathbf{n}_{v,j}(k),
\label{eq:meas}
\end{equation}
where the analysis takes the noise to be zero-mean, white, and independent across the repetitions, apart from the bias of a gyro.  The sensors of the robots depart from this in two ways (Appendix~\ref{app:setup}).  An encoder quantizes the position, and its quantization error, a function of the position, repeats where the motion repeats, while the bias of a gyro drifts as a random walk.  The tables report the error of the true position.  %
At the instant $k$ the dynamics are described by the velocity model of {\it Koivo and Guo}~\cite{r-m:koivo-1983}, written for the measured velocity that the estimators see, $\hat{\mathbf{v}}_j(k) = \bm{\Theta}^T(k)\bm{\psi}_j(k) + \mathbf{w}_j(k)$.  The regressor $\bm{\psi}_j(k)$ stacks the two past measured velocities, the two past inputs scaled by their limits, $\mathbf{u}_{\mathrm{sc}}$, and a unit entry for gravity and friction, so that $\bm{\Theta}^T = [\mathbf{A}_1\ \mathbf{A}_2\ \mathbf{B}_1\ \mathbf{B}_2\ \mathbf{h}]$, and $\mathbf{w}$ is the equation error.  %

{\it The estimators:} Every member applies the recursive least-squares update to a prior $(\bm{\Theta}_p, \bm{\Sigma}_p)$ at node $(j,k)$,
\begin{align}
\bm{\kappa} &= \bm{\Sigma}_p \bm{\psi} \left(\sigma^2 + \bm{\psi}^T \bm{\Sigma}_p \bm{\psi}\right)^{-1}, \nonumber\\
\hat{\bm{\Theta}}_j(k) &= \bm{\Theta}_p + \bm{\kappa} \left[\hat{\mathbf{v}}_j(k) - \bm{\Theta}_p^T \bm{\psi}\right]^T, \label{eq:rls}\\
\bm{\Sigma}_j(k) &= \bm{\Sigma}_p - \bm{\kappa} \bm{\psi}^T \bm{\Sigma}_p, \nonumber
\end{align}
\begin{table}[!tp]   %
\centering
\caption{The symbols of this paper}
\label{tab:nomen}
\scriptsize
\renewcommand{\arraystretch}{1.0}
\begin{tabular}{@{}>{\raggedright\arraybackslash}p{0.33\linewidth}>{\raggedright\arraybackslash}p{0.62\linewidth}@{}}
\toprule
$j$, $k$, $(j,k)$, $l$ & repetition (0 is the first execution), sampling instant, node, joint \\
$n$, $N$, $T_s$ & joints, samples per repetition, sample period \\
$\mathbf{q}_{d,j}$, $\dot{\mathbf{q}}_{d,j}$ & reference of repetition $j$ \\
$\hat{\mathbf{q}}$, $\hat{\mathbf{v}}$, $\mathbf{n}_q$, $\mathbf{n}_v$ & measured position and velocity, their noise \\
$\sigma_q$, $\sigma_v$ & standard deviations of the noise of the measured position and velocity \\
$\mathbf{u}_{\mathrm{sc}}$, $\bm{\Theta}$, $\bm{\psi}$ & input scaled by its limits, parameters, regressor \\
$\hat{\bm{\Theta}}$, $\bm{\Sigma}$, $\bm{\Theta}_p$, $\bm{\kappa}$ & estimate, its covariance, prior, least-squares gain \\  %
$\bm{\Theta}_u$ & model used by the law \\
$\hat{\bm{\Theta}}_0$, $p_0$, $\sigma^2$ & initial estimate and covariance, variance of the equation error \\
$\bar{\lambda}$, $\bar{\lambda}_{\mathrm{r}}$, $q_t$, $q_r$ & forgetting factors and inflations along time and across repetitions \\
$\pi_{\mathrm{T}}$, $\alpha$, $\pi_{\min}$, $\beta$ & fusion weight, smoothing of its score, floor of the weight, weight of the ELSTR in the hybrid start \\
$\mathbf{v}_{\mathrm{des}}$, $\bm{\chi}$, $\mathbf{C}_{\mathrm{p}}(j)$, $c_l(j)$ & velocity target, predicted part fixed by the past, position gains, that of joint $l$ \\
$\hat{\mathbf{A}}_1$, $\hat{\mathbf{B}}_1$ ($\hat{\mathbf{A}}_2$, $\hat{\mathbf{B}}_2$) & estimated matrices of the last velocity and the last input (of the ones before) \\  %
$\bm{\Xi}$, $\mathbf{R}$, $\varepsilon$ & $\hat{\mathbf{B}}_1^T\hat{\mathbf{B}}_1$, damping, its scale \\
$\mathbf{W}$, $\rho$ & weight on the increment, its scale \\
$\mathbf{M}_{\mathrm{v}}$, $\mathbf{M}_{\mathrm{u}}$ & maps of the law from the target and from the last input \\
$\mathbf{p}$, $\mathbf{s}$, $\bm{\gamma}$, $\hat{\mathbf{v}}_p$ & prediction error, shortfall of the law, sampling term of the reference, predicted velocity \\
$\mathbf{e}_j$, $\dot{\mathbf{e}}_j$ & position and velocity errors of trip $j$, reference less measurement \\
$\mathcal{F}^-_{j-1}$, $\mathcal{F}_{j-1}$ & the data of the trips before $j$, and these with the reference of trip $j$ \\
$\bar{\mathbf{e}}_j$, $\bm{\mu}_j$ & repeatable position error, repeatable velocity mismatch \\
$H_c(z)$, $\ddot{\mathbf{q}}_{d,j}$ & map from the mismatch to the repeatable error, acceleration of the reference \\
$\mathbf{u}_{\mathrm{L}}$, $\phi$, $\nu_{\mathrm{L}}$, $Q$, $f_c$ & classical ILC: feedforward, learning gain, phase lead, zero-phase filter, its cutoff \\
$\mathbf{K}_P$, $\mathbf{K}_D$ & gains of its feedback \\
$\mathbf{P}$, $\mathbf{L}$, $\bm{\Delta}_j$, $\mathbf{e}_{\mathrm{fb}}$, $m_{\mathrm{L}}(\omega)$ & map from the control history to the output history, learning matrix, departure of trip $j$, error of the feedback alone on the mean trip, frequency response of $\mathbf{P}\mathbf{L}$ \\
$\mathbf{d}_j$, $\phi_d$ & learned reference offset, its learning gain \\
$\mathbf{v}_{t}$, $\mathbf{e}_{t}$, $\mathbf{b}_j$ & target and residual of the law, correction \\
$\phi_b$, $Q_b$, $f_b$ & learning gain, filter, and cutoff of the correction \\
$F_Q(\omega)$, $F_{Q_b}(\omega)$ & real gains of the zero-phase filters $Q$ and $Q_b$ at the frequency $\omega$ along the trajectory \\
$b_1$, $b_2$, $z_s$ & input coefficients of one joint, its sampling zero $-z_s$, $z_s = b_2/b_1$ \\
$\tau$, $b_3$ & fraction of a sample by which the input is late, coefficient of $u(k-2)$ \\
$u$, $\hat{b}_1$, $\hat{b}_2$, $\hat{z}_s$, $\hat{h}$, $\varepsilon_l$ & scaled input and model of one joint (input coefficients, ratio, constant term), damping scale of joint $l$ \\  %
$\mathbf{x}_j$, $\mathbf{x}^0$ & repeatable position error with the offset, without it \\
$\zeta_j$, $\xi_j$ & deviation of the correction about its mean, varying part of the residual \\
$C_I$, $\mathbf{S}_{\nu}$, $\mathbf{A}$ & gain of integral action, shift by the lead, iteration matrix of a layer on a trip \\
$T(z)$ & map of the law from its target to the velocity reached \\
$G(z)$, $G_d(z)$ & $T$ closed with the position loop: from the correction to minus the residual, and from the offset to the measured position ($G_d = G$ with the backward difference of the offset) \\
$D_u$, $D_T$, $\Phi_c$ & polynomials of the input, of $T$ (its denominator), and of the loop of the law on its model \\  %
$H_p$, $h_p$, $\mathbf{e}_{\mathrm{m},j}$ & map from the prediction error to the position error, its impulse response, error with exact predictions \\
$X(z)$, $\mathbf{v}_{\mathrm{bd},j}$, $V_{\mathrm{bd},j}$, $\Gamma_j$ & transform $\sum_{k \ge 1}x(k)z^{-k}$, backward difference of the reference, transforms of it and of $\bm{\gamma}_j$ \\
$\eta_j$, $\bar{w}$, $N_0$, $\Delta_t$, $\Delta_r$, $\bar{V}_{\mathrm{c},j}(k)$ & from Theorem~2b of~\cite{r-m:beigi-2026-2}: bounds of the prediction error (trip $j$) and of the equation error, first excited sample, largest changes of the parameters per sample and per trip, bound of the error of the model \\
$\bm{\mu}^0$, $\mathbf{b}^*$, $\bm{\delta}_j$ & repeatable residual without the correction, the correction that cancels it, what the mean correction misses \\
$\sigma_\xi^2$, $S_\xi(\omega)$ & variance after the filter, and spectrum, of the varying part of the residual \\  %
$R_f$ & the repetitions to which every controller of a condition runs \\
$\hat{(\cdot)}$, $(\cdot)^T$, $\diag$, $\tr$ & estimate or measured signal, transpose, diagonal matrix, trace \\
\bottomrule
\end{tabular}
\end{table}%
with $\bm{\psi} = \bm{\psi}_j(k)$ and the variance $\sigma^2$ of the equation error, and they differ only in the prior.  The self-tuning regulator (STR) takes the estimate of the previous instant and restarts in every trip.  The LSTR of 1990~\cite{r:beigi-cl-conf-1990,r:beigi-thesis-1991,r:beigi-cl-journal-1993} runs repetition 0 with the STR, whose estimate and covariance at each instant seed one estimator per instant.  Thereafter it takes the estimate of the same instant in the previous repetition, $\bm{\Theta}_p = \hat{\bm{\Theta}}_{j-1}(k)$, with the covariance divided by the forgetting factor $\bar{\lambda}_{\mathrm{r}}$.  The ELSTR has both priors,
\begin{align}
\bm{\Theta}_T &= \hat{\bm{\Theta}}_j(k-1), & \bm{\Sigma}_T &= \bm{\Sigma}_j(k-1)/\bar{\lambda} + q_t\mathbf{I}, \label{eq:prior_t}\\
\bm{\Theta}_R &= \hat{\bm{\Theta}}_{j-1}(k), & \bm{\Sigma}_R &= \bm{\Sigma}_{j-1}(k)/\bar{\lambda}_{\mathrm{r}} + q_r\mathbf{I}, \label{eq:prior_r}
\end{align}
and fuses them by covariance intersection~\cite{r-m:julier-1997},
\begin{align}
\bm{\Sigma}_F^{-1} &= \pi_{\mathrm{T}} \bm{\Sigma}_T^{-1} + (1-\pi_{\mathrm{T}}) \bm{\Sigma}_R^{-1}, \label{eq:ci}\\
\bm{\Theta}_F &= \bm{\Sigma}_F \left[\pi_{\mathrm{T}} \bm{\Sigma}_T^{-1} \bm{\Theta}_T + (1-\pi_{\mathrm{T}}) \bm{\Sigma}_R^{-1} \bm{\Theta}_R\right], \label{eq:ci_theta}
\end{align}
with the weight $\pi_{\mathrm{T}} = \bar{c}_T/(\bar{c}_T + \bar{c}_R)$, kept in $[\pi_{\min}, 1-\pi_{\min}]$, set from a normalized-innovation score of each prior, $X \in \{T, R\}$,
\begin{equation}
d_X = \frac{\left\|\hat{\mathbf{v}}_j(k) - \bm{\Theta}_X^T \bm{\psi}\right\|^2}{\sigma^2 + \bm{\psi}^T \bm{\Sigma}_X \bm{\psi}}, \qquad
\bar{c}_X \leftarrow \alpha\, e^{-d_X/2} + (1-\alpha)\, \bar{c}_X.
\label{eq:conf}
\end{equation}
The law needs the model of node $(j,k+1)$ at the instant $k$, before $\hat{\mathbf{v}}_j(k+1)$ is measured.  It therefore uses the fusion of the priors of that node with the weight of the scores up to node $(j,k)$.  Once $\hat{\mathbf{v}}_j(k+1)$ is measured, the scores are updated by Equation~\ref{eq:conf}, and the priors of the node are fused again with the new weight before the update of Equation~\ref{eq:rls}.  %
The H-ELSTR runs the STR and the ELSTR side by side on the same data and controls with the blend of their models of the next point,
\begin{equation}
\hat{\bm{\Theta}}_{\mathrm{H}} = (1-\beta)\,\hat{\bm{\Theta}}_{\mathrm{STR}} + \beta\,\hat{\bm{\Theta}}_{\mathrm{ELSTR}},
\label{eq:hybrid}
\end{equation}
where $\beta$ is 0 in repetitions 0 and 1, 0.25, 0.5, and 0.75 in repetitions 2 to 4, and 1 from repetition 5 onward.  %

{\it The law:} The regulator uses the model of node $(j,k+1)$ and chooses the scaled input that brings the predicted velocity toward the target,
\begin{equation}
\mathbf{v}_{\mathrm{des},j}(k+1) = \dot{\mathbf{q}}_{d,j}(k+1) + \frac{1}{T_s}\,\mathbf{C}_{\mathrm{p}}(j)\left[\mathbf{q}_{d,j}(k) - \hat{\mathbf{q}}_j(k)\right],
\label{eq:vdes}
\end{equation}
where $\mathbf{C}_{\mathrm{p}}(j) = \diag(c_1(j), \ldots, c_n(j))$ holds the position gains, which the regulator sets itself at the start of every repetition from what it knows of its sensors and its model~\cite{r-m:beigi-2026-2}.  The reference is given at the samples 1 to $N + 1$, so the target of the last input, at $k = N$, uses $\mathbf{q}_{d,j}(N+1)$.  %
Let $\bm{\chi}_j(k)$ be the predicted contribution of the past velocities, the past inputs, and the constant term.  The law minimizes a cost of three terms.  They are the squared error of the predicted velocity, a damping $\mathbf{R}$ on the input, and a weight $\mathbf{W}$ on the change of the next velocity caused by the increment of the input.  This minimization yields,
\begin{equation}
\begin{gathered}
\mathbf{u}_{\mathrm{sc},j}(k) = \mathbf{M}_{\mathrm{v}}\left[\mathbf{v}_{\mathrm{des},j}(k+1) - \bm{\chi}_j(k)\right] + \mathbf{M}_{\mathrm{u}}\,\mathbf{u}_{\mathrm{sc},j}(k-1),\\
\mathbf{M}_{\mathrm{v}} = (\bm{\Xi} + \mathbf{R} + \mathbf{W})^{-1}\hat{\mathbf{B}}_1^T, \qquad \mathbf{M}_{\mathrm{u}} = (\bm{\Xi} + \mathbf{R} + \mathbf{W})^{-1}\mathbf{W},
\end{gathered}
\label{eq:law}
\end{equation}
where $\bm{\Xi} = \hat{\mathbf{B}}_1^T\hat{\mathbf{B}}_1$, $\mathbf{R} = \varepsilon\,(\tr\bm{\Xi}/n)\,\mathbf{I}$ with the damping $\varepsilon$ commissioned once per robot and sensor, and $\mathbf{W} = \rho\bm{\Xi}$.  The weight is $\rho = 0.3$ where the velocity is differenced and on the muscle joint, and $\rho = 0$ elsewhere.  %
The input is clipped to its limits, and the estimators are given the applied input.  The law carries two safeguards~\cite{r-m:beigi-2026-2}.  It keeps each diagonal entry of the $\hat{\mathbf{B}}_1$ that it inverts at or above 0.2 of its median over repetition 0.  It adds $10^{-6}\|\hat{\mathbf{B}}_1\|\mathbf{I}$ where the reciprocal condition number of $\hat{\mathbf{B}}_1$ falls below $10^{-6}$.  Both are a projection of the model that the law uses~\cite[Thm.~4.4]{r-m:egardt-1979}.  The velocity of the reference in Equation~\ref{eq:vdes} is its derivative.  Where the velocity is differenced, it may instead be its backward difference, $(\mathbf{q}_{d,j}(k+1) - \mathbf{q}_{d,j}(k))/T_s$.  The commissioning on the nominal task chose the one that yielded the smaller error of the ELSTR alone.  It is the backward difference on the Pelican, the PUMA 560, and the muscle joint, and the derivative on the Delta robot at both sample periods (Table~\ref{tab:app_setups}).  %
Algorithm~\ref{alg:family} gathers the members, with the two learning layers of Section~\ref{sec:added}.

\begin{algorithm}[!t]
\caption{The ELSTR Family, Alone or with the Learned Reference Offset (+ref) or the Correction from the Residual (+rc)}
\label{alg:family}
\begin{algorithmic}[1]
\Require the model order, $T_s$, the input limits, $\sigma_q$, $\sigma_v$, the type of the input, $\rho$, the member, and its learning layer, if any
\Statex {\it Commissioned once per robot and sensor on its nominal repeated task:} the damping, the velocity of the reference where the velocity is differenced, and the gains of the learning layer
\State $\hat{\bm{\Theta}} \gets \hat{\bm{\Theta}}_0$ and $\bm{\Sigma} \gets p_0\mathbf{I}$, for the STR and at every node of the member, and $\mathbf{d}_0 \gets \mathbf{0}$, $\mathbf{b}_0 \gets \mathbf{0}$
\For{$j = 0, 1, 2, \ldots$}
    \State receive the reference of trip $j$, set the gains $c_l(j)$ as in~\cite{r-m:beigi-2026-2}, and, for the H-ELSTR, $\beta$
    \For{$k = 1, \ldots, N$}
        \State measure $\hat{\mathbf{q}}_j(k)$ and $\hat{\mathbf{v}}_j(k)$, and form $\bm{\psi}_j(k)$
        \State store $\mathbf{e}_j(k)$ (+ref) or the residual $\mathbf{e}_{t,j}(k)$ of Equation~\ref{eq:rc_resid} (+rc), the measured velocity less the target, which involves no model, so the H-ELSTR stores the same
        \State STR: update its estimate along time by Equation~\ref{eq:rls}, restarted from $\hat{\bm{\Theta}}_0$ at $k = 1$
        \If{$j = 0$}
            \State the member's estimate of node $(0,k)$ is that of the STR, with its covariance
        \Else
            \State LSTR: update node $(j,k)$ from the estimate of node $(j-1,k)$ by Equation~\ref{eq:rls}, with the forgetting $\bar{\lambda}_{\mathrm{r}}$
            \State ELSTR, H-ELSTR: fuse the priors by Equations~\ref{eq:prior_t} to~\ref{eq:conf}, then update by Equation~\ref{eq:rls}
        \EndIf
        \State form the model of node $(j,k+1)$, for the H-ELSTR by Equation~\ref{eq:hybrid}
        \State project: keep each diagonal entry of its $\hat{\mathbf{B}}_1$ at or above 0.2 of its median over repetition 0, and keep $\hat{\mathbf{B}}_1$ invertible
        \State set the target by Equation~\ref{eq:vdes} (+ref: Equation~\ref{eq:vdes_ref})
        \State $\mathbf{u}_{\mathrm{sc},j}(k) \gets$ Equation~\ref{eq:law} (+rc: with the target of Equation~\ref{eq:rc_law}), clipped to the limits
    \EndFor
    \State +ref: $\mathbf{d}_{j+1} \gets$ Equation~\ref{eq:refilc}, then $\mathbf{d}_{j+1}(1) \gets 0$.  +rc: $\mathbf{b}_{j+1} \gets$ Equation~\ref{eq:rc_update}  %
\EndFor
\end{algorithmic}
\end{algorithm}

\section{Classical ILC and the Best Learned Correction}
\label{sec:ilc}

Classical ILC~\cite{r-m:longman-2000} runs a feedback law in every repetition and adds to its output a learned feedforward $\mathbf{u}_{\mathrm{L},j}(k)$.  After every repetition, this feedforward is updated from the tracking errors of the measured states, $\mathbf{e}_j(k) = \mathbf{q}_{d,j}(k) - \hat{\mathbf{q}}_j(k)$ and $\dot{\mathbf{e}}_j(k) = \dot{\mathbf{q}}_{d,j}(k) - \hat{\mathbf{v}}_j(k)$, by the PD-type update,
\begin{multline}
\mathbf{u}_{\mathrm{L},j+1}(k) = Q\Big\{\mathbf{u}_{\mathrm{L},j}(k) \\
+ \phi\left[\mathbf{K}_P\,\mathbf{e}_j(k+\nu_{\mathrm{L}}) + \mathbf{K}_D\,\dot{\mathbf{e}}_j(k+\nu_{\mathrm{L}})\right]\Big\},
\label{eq:ilc}   %
\end{multline}
where $\phi$ is the learning gain, relative to the gains $\mathbf{K}_P$ and $\mathbf{K}_D$ of the feedback, $\nu_{\mathrm{L}}$ is the phase lead in samples, and $Q$ is a second-order Butterworth low-pass filter of cutoff $f_c$.  The filter runs forward and backward along the recorded repetition, so it has no phase and applies its magnitude twice, a real gain $F_Q(\omega) \in [0, 1]$ at the frequency $\omega$ along the trajectory.  The lead compensates the lag of the closed loop, and the cutoff stops the learning where the phase of the loop is no longer matched~\cite{r-m:longman-2000}.  The feedback is a proportional-derivative law scaled by the inertia on the six-link chains, and the PD or the PD+ law of the textbook~\cite{r-m:kelly-2005} on the other robots.  Classical ILC thus knows more of the robot than the regulators do.  Its settings are commissioned once per robot and sensor on the nominal task.  As stronger baselines on the tasks that change, classical ILC is also commissioned on the changing task itself and run as a bank of one ILC per variant of a task family~\cite{r-m:beigi-2026-2}.  Appendix~\ref{app:setup} provides its settings and feedback gains for every robot and sensor (Table~\ref{tab:app_ilc}) and its commissioning.  A task-flexible ILC~\cite{r-m:vandewijdeven-2010,r-m:vanzundert-2016} was run in~\cite{r-m:beigi-2026-2} on the changing trips and task families.  It projects the update of Equation~\ref{eq:ilc} onto the weights of functions of the current reference, its acceleration, velocity, jerk, a constant, and a smoothed sign of its velocity.  This projection lets its command follow a new reference.  %

\subsection{The Best Learned Correction}
\label{sec:floor}

Let us stack the samples of a trip into vectors over the trip, as the control history and the output history of~\cite{r:beigi-cl-conf-1989,r:beigi-cl-conf-1991}.  They are written without the argument $k$, so $\mathbf{e}_j$ holds the position errors of trip $j$ against its own reference.  Two $\sigma$-algebras describe what a term may use.  Let $\mathcal{F}^-_{j-1}$ be the data of the trips before $j$, their references, measurements, and inputs, and let $\mathcal{F}_{j-1}$ be these together with the reference of trip $j$, which is known at its start.  A term {\it learned across the repetitions} and indexed by the sample, such as the feedforward of classical ILC, the learned reference offset, or the correction of Section~\ref{sec:added}, is computed from $\mathcal{F}^-_{j-1}$ alone.  The bank of one classical ILC per variant of a task family also uses the reference of trip $j$, so it is computed from $\mathcal{F}_{j-1}$.  The one-step-ahead law uses that reference and the measurements of trip $j$.  On a task repeated exactly the reference of trip $j$ is that of every trip, so the two carry the same information.  %

\begin{remark}[The Best Learned Correction]
\label{prop:floor}
The following known facts set the frame of this paper.  %
(a) Let $\mathbf{e}_j$ be the error of trip $j$ of a given closed loop, and let $\mathcal{F}$ be $\mathcal{F}^-_{j-1}$ or $\mathcal{F}_{j-1}$.  Let a correction $\mathbf{a}$, measurable with respect to $\mathcal{F}$ and square integrable, be subtracted from that error.  Then,
\begin{multline}
\mathbb{E}\|\mathbf{e}_j - \mathbf{a}\|^2 = \mathbb{E}\,\tr\operatorname{Cov}(\mathbf{e}_j \mid \mathcal{F}) \\
+ \mathbb{E}\big\|\mathbb{E}[\mathbf{e}_j \mid \mathcal{F}] - \mathbf{a}\big\|^2,
\label{eq:floor}
\end{multline}
which is smallest, almost surely uniquely, at $\mathbf{a} = \mathbb{E}[\mathbf{e}_j \mid \mathcal{F}]$, with the value $\mathbb{E}\,\tr\operatorname{Cov}(\mathbf{e}_j \mid \mathcal{F})$.
(b) Let classical ILC run on a fixed feedback whose closed loop, linearized along the mean trip, yields,
\begin{equation}
\mathbf{e}_j = \mathbf{e}_{\mathrm{fb}} - \mathbf{P}\,\mathbf{u}_{\mathrm{L},j} + \bm{\Delta}_j,
\label{eq:histories}
\end{equation}
where $\mathbf{e}_{\mathrm{fb}}$ is the error of the feedback alone on the mean trip and $\mathbf{P}$ is the lower triangular matrix of the pulse responses of that loop along the trip~\cite{r:beigi-cl-conf-1989,r-m:longman-2000}.  The term $\bm{\Delta}_j$ is the error that the feedback alone leaves of the departure of trip $j$ from the mean trip and of its noise.  If $\bm{\Delta}_j$ has zero mean and is independent of $\mathcal{F}^-_{j-1}$, then $\mathbb{E}\|\mathbf{e}_j\|^2 \ge \mathbb{E}\|\bm{\Delta}_j\|^2$ for every command learned from $\mathcal{F}^-_{j-1}$.  The command fixes the conditional mean $\mathbf{e}_{\mathrm{fb}} - \mathbf{P}\,\mathbf{u}_{\mathrm{L},j}$ and leaves the conditional covariance $\operatorname{Cov}(\bm{\Delta}_j)$, so part (a) applies with $\mathbf{a} = \mathbf{0}$.
\end{remark}

Part (a) is the law of total variance, and part (b) and Equation~\ref{eq:amplify} below are the known first-order results of classical ILC~\cite{r-m:gunnarsson-2006,r-m:butcher-2008,r-m:norrlof-2002-2}, stated here in the terms of this paper.  With classical ILC on a fixed linear loop, the learned command shifts the error without changing its conditional covariance, so part (b) is a floor for every learned command.  The learning layers of Section~\ref{sec:added} act through the closed loop of the ELSTR instead.  An offset or a correction moves the operating point and changes the data from which the estimators learn and the gains are set.  It also passes through the clip of the input.  It therefore changes the conditional covariance itself.  For these layers the remark is therefore a guide and not a bound, and Table~\ref{tab:pB_split} shows the varying part moving with them on the idealized chain (Section~\ref{sec:repeat}).  %

The learning law can also add to the second term of Equation~\ref{eq:floor}, since it carries the departures of the previous trips into the next one.  For classical ILC on a fixed feedback the size of this addition is known~\cite{r-m:gunnarsson-2006,r-m:butcher-2008}.  Equation~\ref{eq:ilc} learns from the position and the velocity errors.  In the T and G setups of Section~\ref{sec:setup}, the velocity error carries the noise of the velocity sensor, independent of that of the position.  Let $\mathbf{e}_j$, $\mathbf{e}_{\mathrm{fb}}$, and $\bm{\Delta}_j$ therefore stack the position and the velocity errors in this paragraph, and let $\mathbf{P}$ map the control history to both.  Within the passband of $Q$, Equation~\ref{eq:ilc} is then $\mathbf{u}_{\mathrm{L},j+1} = \mathbf{u}_{\mathrm{L},j} + \mathbf{L}\,\mathbf{e}_j$, with $\mathbf{L}$ the matrix that holds the learning gains $\phi\mathbf{K}_P$ and $\phi\mathbf{K}_D$ and the lead.  The residual $\mathbf{r}_j = \mathbf{e}_{\mathrm{fb}} - \mathbf{P}\,\mathbf{u}_{\mathrm{L},j}$ obeys $\mathbf{r}_{j+1} = (\mathbf{I} - \mathbf{P}\mathbf{L})\,\mathbf{r}_j - \mathbf{P}\mathbf{L}\,\bm{\Delta}_j$.  Let the loop of the learning be diagonal in frequency, with the frequency response $m_{\mathrm{L}}(\omega)$ of $\mathbf{P}\mathbf{L}$ and $|1 - m_{\mathrm{L}}(\omega)| < 1$, which holds only approximately for a finite trip and a loop that varies along the trajectory.  The residual then converges in the mean, and for departures that are white from trip to trip its stationary variance is, approximately,   %
\begin{equation}
\mathbb{E}|e_j(\omega)|^2 = \left[1 + \frac{|m_{\mathrm{L}}(\omega)|^2}{1 - |1 - m_{\mathrm{L}}(\omega)|^2}\right]\mathbb{E}|\Delta_j(\omega)|^2,
\label{eq:amplify}
\end{equation}
where $e_j(\omega)$ and $\Delta_j(\omega)$ are the components of the error and of the departure at the frequency $\omega$ along the trajectory.  For a real $m_{\mathrm{L}}$ between 0 and 2 the factor is $2/(2 - m_{\mathrm{L}})$.  So a law that learns the whole error in one trip, $m_{\mathrm{L}} = 1$, doubles the variance that the departures leave, and a law whose phase is off, with $|1 - m_{\mathrm{L}}|$ near 1, multiplies it many times.

A law commissioned on a repeated task is chosen to converge, not to forget.  On the PUMA 560 with a velocity sensor, the feedback of classical ILC alone left 14.0 mrad on the task repeated exactly.  It left 14.1 mrad when the same path was followed at a tempo that changed from trip to trip.  %
Classical ILC commissioned on the nominal task left 0.187 mrad on the repeated task (Appendix~\ref{app:bf-checks}) and 2.80 mrad under the tempo (Section~\ref{sec:results}).  These are 0.013 and 0.20 of what its feedback left on the same seeds.  On the repeated task, classical ILC commissioned again over 241 settings left 0.117 mrad (Section~\ref{sec:results}).  %
The feedback met the same error under both, while the part of it that repeats at a fixed sample shrank under the tempo.  So the rise is the floor of part (b) and the factor of Equation~\ref{eq:amplify}, which the runs do not separate.  %

The one-step-ahead law of Equation~\ref{eq:law} does not learn a command.  It conditions on the reference of the current trip, which the terms learned across the repetitions cannot do.  It inverts, at every sample, the model of the next node with that reference.  The departure of the trip thus enters the law directly, and what the law pays is the error of its model at the operating point of this trip.  We conjecture that its error grows with the size of the change only as fast as the local dynamics change with the operating point, and Section~\ref{sec:results} checks this on two setups.  The two learning layers of Section~\ref{sec:added}, on the other hand, learn corrections indexed by the sample from the previous repetitions, so part (a) of Remark~\ref{prop:floor}, with $\mathcal{F}^-_{j-1}$, is their guide.  On a task that changes, the departure of the trip from the mean trip is not fixed by $\mathcal{F}^-_{j-1}$.  For these layers it therefore belongs to the varying error.  Equation~\ref{eq:amplify} applies to it where their correction passes to the velocity one for one (Section~\ref{sec:trips}).  %

\section{Where the Repeatable Error Originates}
\label{sec:repeat}

Classical ILC corrects its feedforward from the tracking error itself.  The ELSTR learns a model that predicts the next velocity, and its law drives that prediction toward $\mathbf{v}_{\mathrm{des},j}$ of Equation~\ref{eq:vdes}.  So what the model does not predict and what the law does not reach are fed back only through the position term.  Let $\bm{\Theta}_u$ be the model of node $(j,k+1)$ with which the law computed the input $\mathbf{u}_{\mathrm{sc},j}(k)$, after the projection of its $\hat{\mathbf{B}}_1$ and, for the H-ELSTR, after the blend of Equation~\ref{eq:hybrid}.  Let $\hat{\mathbf{v}}_{p,j}(k+1) = \bm{\Theta}_u^T\bm{\psi}_j(k+1)$ be the velocity that it predicts with the applied input, after the clip.  We define the {\it prediction error} and the {\it shortfall} of the law as,  %
\begin{align}
\mathbf{p}_j(k+1) &= \hat{\mathbf{v}}_j(k+1) - \hat{\mathbf{v}}_{p,j}(k+1), \nonumber\\
\mathbf{s}_j(k+1) &= \hat{\mathbf{v}}_{p,j}(k+1) - \mathbf{v}_{\mathrm{des},j}(k+1),
\label{eq:ps}
\end{align}
the measured minus the predicted velocity, and the predicted velocity minus its target.  The shortfall is known to the controller when it applies the input.  Before the clip, Equation~\ref{eq:law} yields,
\begin{multline}
\mathbf{s}_j(k+1) = -(\mathbf{I} - \hat{\mathbf{B}}_1\mathbf{M}_{\mathrm{v}})\left[\mathbf{v}_{\mathrm{des},j}(k+1) - \bm{\chi}_j(k)\right] \\
+ \hat{\mathbf{B}}_1\mathbf{M}_{\mathrm{u}}\,\mathbf{u}_{\mathrm{sc},j}(k-1),
\label{eq:shortfall}
\end{multline}
with the projected $\hat{\mathbf{B}}_1$.  So the shortfall comes from the damping, from the part of a change of the target that the weight holds back, and from the clip of the input at its limits.  It also depends on the target, which matters in Section~\ref{sec:rescorr}.  %

Let $\mathbf{e}_j(k) = \mathbf{q}_{d,j}(k) - \hat{\mathbf{q}}_j(k)$ be the position error of trip $j$ against its reference, the error from which classical ILC and the learned reference offset learn.  The measured velocity is its target plus the shortfall plus the prediction error, exactly, by Equation~\ref{eq:ps}.  Where the velocity is the backward difference of the measured position, the S setup of Section~\ref{sec:setup}, this closes the position loop exactly, as in~\cite{r-m:beigi-2026-2},
\begin{multline}
\mathbf{e}_j(k+1) = \left(\mathbf{I} - \mathbf{C}_{\mathrm{p}}(j)\right)\mathbf{e}_j(k) \\
- T_s\left[\mathbf{p}_j(k+1) + \mathbf{s}_j(k+1) + \bm{\gamma}_j(k+1)\right],
\label{eq:pos_rec}
\end{multline}
where $\bm{\gamma}_j(k+1) = \dot{\mathbf{q}}_{d,j}(k+1) - [\mathbf{q}_{d,j}(k+1) - \mathbf{q}_{d,j}(k)]/T_s$ is the {\it sampling term} of the reference.  It vanishes where the law takes the backward difference of the reference, and it is of the order of $T_s\ddot{\mathbf{q}}_{d,j}/2$ where the law takes the derivative.  With a velocity sensor or gyros, the T and G setups, the measured velocity is not the difference of the measured positions, and the trapezoidal rule closes the loop only approximately.

Let the {\it repeatable error} of trip $j$ be the part of its position error that the earlier trips predict, $\bar{\mathbf{e}}_j(k) = \mathbb{E}[\mathbf{e}_j(k) \mid \mathcal{F}^-_{j-1}]$, and let the {\it varying error} be the rest, $\mathbf{e}_j(k) - \bar{\mathbf{e}}_j(k)$.  By Remark~\ref{prop:floor}, the repeatable error is the most that a correction subtracted from the error of a given closed loop can remove.  It is what the learning layers aim at, although they act through the loop.  On a task that changes, every error is taken against the reference of its own trip, and the departure of the trip from the mean trip belongs to the varying error.  On a task repeated exactly, $\mathcal{F}^-_{j-1}$ and $\mathcal{F}_{j-1}$ carry the same information.  Where the measurement noise of trip $j$ has zero mean and is independent of $\mathcal{F}^-_{j-1}$, $\bar{\mathbf{e}}_j$ is also the conditional mean of the error of the true position.  It is not quite so with the quantization of an encoder, which repeats with the motion, on the Pelican with an RMS of about 2.8~$\mu$rad for a step of 9.6~$\mu$rad.  %
The {\it repeatable velocity mismatch} is,
\begin{equation}
\bm{\mu}_j(k) = \mathbb{E}\left[\mathbf{p}_j(k) + \mathbf{s}_j(k) + \bm{\gamma}_j(k) \mid \mathcal{F}^-_{j-1}\right]
\label{eq:mu}
\end{equation}
in the S setup.  In the T and G setups it is $\mathbb{E}[\mathbf{p}_j(k) + \mathbf{s}_j(k) - \mathbf{n}_{v,j}(k) \mid \mathcal{F}^-_{j-1}]$, where the noise of a gyro keeps its bias.

\begin{lemma}[Repeatable Error]
\label{prop:repeat}
Let every trip start at rest on its reference, with $\dot{\mathbf{q}}_{d,j}(1) = \mathbf{0}$.  Let the gains $\mathbf{C}_{\mathrm{p}}(j)$ be set at the start of trip $j$ from $\mathcal{F}^-_{j-1}$ and held over the trip, as the regulator of~\cite{r-m:beigi-2026-2} sets them.  Consider joint $l$, with the gain $c = c_l(j)$, $0 < c < 2$, the component $\mu$ of $\bm{\mu}_j$, and, below, $\bar{e}_j(k)$ the component $l$ of $\bar{\mathbf{e}}_j(k)$.
(a) In the S setup, exactly,
\begin{equation}
\bar{e}_j(k+1) = (1 - c)\,\bar{e}_j(k) - T_s\,\mu(k+1),
\label{eq:loop_s}
\end{equation}
with the transfer function $H_c(z) = -T_s z/(z - 1 + c)$ from $\mu$, the static gain $-T_s/c$, and the stable pole $1 - c$.
(b) In the T and G setups, and on the idealized chains, whose velocity is measured, to the accuracy of the trapezoidal rule for the reference and the plant, from $k = 2$ on,
\begin{equation}
\bar{e}_j(k+1) = \left(1 - \tfrac{c}{2}\right) \bar{e}_j(k) - \tfrac{c}{2}\, \bar{e}_j(k-1) - \tfrac{T_s}{2}\left[\mu(k) + \mu(k+1)\right],
\label{eq:loop}
\end{equation}
with the transfer function,
\begin{equation}
H_c(z) = -\frac{T_s}{2}\, \frac{z\,(z+1)}{z^2 - \left(1 - c/2\right) z + c/2},
\label{eq:hc}
\end{equation}
the same static gain, and the stable poles $z = \tfrac{1}{2}\big[1 - \tfrac{c}{2} \pm \sqrt{(1 - \tfrac{c}{2})^2 - 2c}\,\big]$, real for $c \le 6 - 4\sqrt{2} \approx 0.343$ and a complex pair of modulus $\sqrt{c/2}$ above it.
In (a), the repeatable error of trip $j$ vanishes at every sample if and only if $\mu(2), \ldots, \mu(N)$ do, and in (b) the same holds for the trapezoidal recursion.
\end{lemma}

\begin{proof}
(a) With the backward difference, $\hat{\mathbf{v}}_j(k+1) = [\hat{\mathbf{q}}_j(k+1) - \hat{\mathbf{q}}_j(k)]/T_s$, and $\hat{\mathbf{v}}_j(k+1) - \mathbf{v}_{\mathrm{des},j}(k+1) = \mathbf{p}_j(k+1) + \mathbf{s}_j(k+1)$ by Equation~\ref{eq:ps}.  Writing the measured positions as the reference less the error in Equation~\ref{eq:vdes} yields Equation~\ref{eq:pos_rec}.  The gain $c$ is fixed by $\mathcal{F}^-_{j-1}$, so the conditional mean of Equation~\ref{eq:pos_rec} is Equation~\ref{eq:loop_s}, and its $z$-transform yields $H_c$.  (b) The true velocity is $\hat{\mathbf{v}} - \mathbf{n}_v = \mathbf{v}_{\mathrm{des}} + \mathbf{p} + \mathbf{s} - \mathbf{n}_v$.  By Equation~\ref{eq:vdes}, the conditional mean of the velocity of the reference less the true velocity is then $\bar{\dot{e}}(k+1) = -c\,\bar{e}_j(k)/T_s - \mu(k+1)$ for $k \ge 1$, and $\bar{\dot{e}}(1) = 0$, since the trip and its reference start at rest.  The trapezoidal rule, applied to the reference and to the plant, and the zero mean of $\mathbf{n}_q$ yield $\bar{e}_j(k+1) = \bar{e}_j(k) + (T_s/2)[\bar{\dot{e}}(k) + \bar{\dot{e}}(k+1)]$, which is Equation~\ref{eq:loop} from $k = 2$ onward.  Its characteristic polynomial $p(z) = z^2 - (1 - c/2)z + c/2$ yields the poles, and $p(1) = c > 0$, $p(-1) = 2 > 0$, and $c/2 < 1$, so by the conditions of Jury both lie inside the unit circle for $0 < c < 2$.  In both setups, $\bar{e}_j(1) = 0$, since the trip starts on its reference.  If $\mu = 0$, the recursions keep $\bar{e}_j = 0$.  Conversely, if $\bar{e}_j = 0$ at every sample, then $\mu(k+1) = 0$ for $k \ge 1$ in (a), and $\bar{\dot{e}}(k) + \bar{\dot{e}}(k+1) = 0$ with $\bar{\dot{e}}(1) = 0$ in (b), so $\bar{\dot{e}} = 0$ and $\mu = 0$.
\end{proof}

The lemma is an identity of the closed loop.  Part (a) is exact, and it agrees with the position recursion of~\cite{r-m:beigi-2026-2}.  Part (b) is exact only for the trapezoidal recursion, not for the plant.  The gain of trip $j$ is set at its start and held.  The lemma therefore needs no gain that is constant across the trips, and the repeatable error of every trip passes through the filter of its own gain.  The shortfall depends on $\mathbf{v}_{\mathrm{des},j}$, and $\mathbf{v}_{\mathrm{des},j}$ on the measured position, so $\bm{\mu}_j$ is not an input independent of the loop, and the lemma does not say that the loop is stable.  Proposition~\ref{prop:plant_p} below closes the loop on the model of the law.  Consider the model of one joint of Section~\ref{sec:rescorr}, with $\rho = 0.3$ and $\hat{z}_s = z_s$.  There that loop, with the roots of $\Phi_c$ of that proposition, is stable for $0 < c < 1.12$ at $\varepsilon = 0$, and up to $c < 1.35$ at $\varepsilon = 1$.  Both limits are far above the gains from 0.30 to 0.80 of Table~\ref{tab:pB_bf_iter}.  Equation~\ref{eq:pos_rec} holds for any gain, and Equation~\ref{eq:loop_s}, with the condition for the repeatable error to vanish, for a gain schedule fixed before the trip, since it yields $\bar{e}_j(2) = -T_s\,\mu(2)$ whatever the gain.  The poles of part (b) are, for example, $0.41 \pm 0.07i$ at $c = 0.35$ and $0.30 \pm 0.56i$ at $c = 0.8$.  %

\begin{corollary}[No Proportional Gain Removes It]
\label{cor:nogain}
In the S setup, let $\bar{\mathbf{e}}_{j,l}$ and $\bm{\mu}_{j,l}$ stack $\bar{e}_j(k)$ and $\mu(k)$ of Lemma~\ref{prop:repeat} over $k = 2, \ldots, N$.  For every gain $0 < c < 2$ and a given mismatch, exactly over the samples of the trip,
\begin{equation}
\|\bar{\mathbf{e}}_{j,l}\| \ge \frac{T_s\,\|\bm{\mu}_{j,l}\|}{1 + |1 - c|} \ge \frac{T_s}{2}\,\|\bm{\mu}_{j,l}\|.
\label{eq:nogain}
\end{equation}
If, moreover, the law reached $\mathbf{v}_{\mathrm{des},j}$ in the true velocity, a white position noise of variance $\sigma_q^2$ would reach the true position error through the position term alone, $c\,n_q(k)$.  Its stationary variance would be $c\,\sigma_q^2/(2 - c)$, which grows with $c$.
\end{corollary}

\begin{proof}
By Equation~\ref{eq:loop_s} with $\bar{e}_j(1) = 0$, $\bar{\mathbf{e}}_{j,l} = -T_s\mathbf{L}_c\,\bm{\mu}_{j,l}$, with $\mathbf{L}_c$ the lower triangular Toeplitz matrix whose first column is $1, 1 - c, (1 - c)^2, \ldots$.  Its inverse is the identity less $1 - c$ times the shift by one sample, so $\|\mathbf{L}_c^{-1}\| \le 1 + |1 - c| \le 2$, which yields Equation~\ref{eq:nogain}.  With $\mathbf{v}_{\mathrm{des},j}$ reached in the true velocity, the true error $\tilde{e} = q_d - q$ obeys $\tilde{e}(k+1) = (1 - c)\,\tilde{e}(k) + c\,n_q(k)$, whose stationary variance is $c^2\sigma_q^2/[1 - (1 - c)^2] = c\,\sigma_q^2/(2 - c)$.  %
\end{proof}

In other words, the error of the ELSTR repeats only in two cases.  In the first, its prediction is biased or its law falls short in the same way in every trip.  In the second, the sampling term or the bias of a gyro repeats.  The position loop turns a repeated mismatch of the velocity into a position error of $T_s/c$ times its size at low frequencies.  In the S setup it passes at least $T_s/2$ times the mismatch over the trip, whatever the gain.  On a long trip the smallest singular value of $T_s\mathbf{L}_c$ is close to $T_s/(1 + |1 - c|)$, so the bound is nearly tight.  In the T and G setups $H_c$ has a zero at the Nyquist frequency, so there no such bound holds.  %
On the Pelican with differenced velocities, the regulator held its gain at 0.398 over the last 20 repetitions of the runs of Table~\ref{tab:pB_split}.  At $T_s = 5$ ms the factor $T_s/c$ is then 12.6 ms, and a mismatch of $0.01$ rad/s that repeats leaves a position error of 0.13 mrad.  %
A larger proportional gain shrinks this error only at low frequencies.  By Corollary~\ref{cor:nogain}, it also passes more of the noise of the measured position into the error.  So, for a given mismatch, no proportional gain removes the repeatable error.  An integral term along the trip may remove the low-frequency part of a repeated mismatch without a large proportional gain, at the price of a slower position loop.  The law of~\cite{r-m:beigi-2026-2} has none, but Section~\ref{sec:joint} tests one.  Classical ILC escapes the trade-off in another way, since it learns in the repetition domain, where the average over the repetitions takes the place of a high gain.  %

{\it The loop of the law on its own model:} Lemma~\ref{prop:repeat} keeps the shortfall in the mismatch, and the shortfall depends on the error.  The law computes the shortfall from its own model, however, so the loop can be closed on that model, and the plant then enters only through the prediction error.  %
\begin{proposition}[The Plant Enters Through the Prediction Error]
\label{prop:plant_p}
In the S setup, let the law use at each node the model of that node after its projection, which may change from node to node, and let the input not be clipped.
(a) Whatever the plant, along the models that the law used, $\mathbf{e}_j$ is the sum of two terms.  The first is $\mathbf{e}_{\mathrm{m},j}$, the error that the loop with the same models leaves from the same start when every prediction is exact.  The second is the response of that loop to $\mathbf{p}_j$ from rest, with the reference, the sampling term, and the constant terms set to zero.
(b) Let the gains $\mathbf{C}_{\mathrm{p}}(j)$ and the model be held over the trip.  Let the trip start at rest at the first point of its reference, with $\mathbf{q}_{d,j}(0) = \mathbf{q}_{d,j}(1)$ and $\dot{\mathbf{q}}_{d,j}(1) = \mathbf{0}$, so that the backward difference of the reference and the sampling term $\bm{\gamma}_j$ vanish at $k = 1$.  Let also $\mathbf{p}_j(1) = \mathbf{0}$, since no prediction precedes $k = 1$.  Take one joint, with the scaled input $u$, and a model of the form of Section~\ref{sec:rescorr}.  Its coefficients are 1 on the last velocity and 0 on the one before it, $\hat{b}_1 > 0$ and $\hat{b}_2 = \hat{z}_s\hat{b}_1$ on the last two inputs, and the constant term $\hat{h}$.  Let $D_u(z) = (1 + \varepsilon + \rho)z + \hat{z}_s - \rho$, let $D_T(z) = (z - 1)D_u(z) + z + \hat{z}_s$, the denominator of $T$ of Equation~\ref{eq:tg} with $\hat{z}_s$ in place of $z_s$, and let $\Phi_c(z) = (z - 1)D_T(z) + c\,z(z + \hat{z}_s)$, so that $z - 1 + cT = \Phi_c/D_T$, with $\hat{z}_s$ in place of $z_s$ in $T$.  Then the transfer function from $p_j$ to $e_j$ is
\begin{equation}
H_p(z) = -\frac{T_s\,z^2 D_u(z)}{\Phi_c(z)},
\label{eq:hp}
\end{equation}
which depends on neither $\hat{b}_1$ nor $\hat{h}$.  The transfer functions from $p_j$, the reference, $\gamma_j$, $\hat{h}$, and the initial values to every signal of the loop, the input included, have as poles only the roots of $\Phi_c$.  With the transforms $X(z) = \sum_{k \ge 1}x(k)z^{-k}$, the backward difference $v_{\mathrm{bd},j}(k) = [q_{d,j}(k) - q_{d,j}(k-1)]/T_s$ of the reference, and $\Gamma_j(z)$ the transform of the sampling term,
\begin{multline*}
E_{\mathrm{m},j}(z) = \frac{T_s z}{\Phi_c(z)}\,\Big\{[(\varepsilon + \rho)z - \rho]\Big[(z - 1)V_{\mathrm{bd},j}(z) - \frac{\hat{h}}{z - 1}\Big] \\
- z(z + \hat{z}_s)\Gamma_j(z)\Big\} + \frac{D_T(z)\,e_j(1) - T_s[(\varepsilon + \rho)z - \rho]\,\hat{v}_j(1)}{\Phi_c(z)} \\
- \frac{T_s\hat{b}_1[(\varepsilon + \rho)\hat{z}_s + \rho]\,z\,u_j(0)}{\Phi_c(z)},
\end{multline*}
the last two terms being the free response to the initial values, where $e_j(1) = -n_{q,j}(1)$, and $\hat{v}_j(1)$ and $u_j(0)$ are the measured velocity and the past input that the law and the prediction use at $k = 1$.  If the roots of $\Phi_c$ lie inside the unit circle, then, for every $k \ge 1$, $|e_j(k) - e_{\mathrm{m},j}(k)| \le \|h_p\|_1 \max_{i \le k}|p_j(i)|$, where $\|h_p\|_1$ is the sum of the moduli of the impulse response $h_p$ of $H_p$.  The static gain of $H_p$ is $-T_s(1 + \varepsilon + \hat{z}_s)/[c\,(1 + \hat{z}_s)]$.
\end{proposition}

Appendix~\ref{app:plant_p} contains the proof.  Consider the setting of part (b).  Every change of the plant or of its operating point that the model of the law does not predict, such as a payload, friction, or gravity, then reaches the position error only through $\mathbf{p}_j$.  The prediction error reaches it through a filter that depends on the model only through $\hat{z}_s$, and otherwise only on $c$, $\varepsilon$, and $\rho$.  A new tempo or a new trip also enters through $\mathbf{e}_{\mathrm{m},j}$.  The reference and the sampling term fix that error, together with $\hat{h}$, $\hat{z}_s$, $c$, $\varepsilon$, $\rho$, and the start, with $\hat{b}_1u_j(0)$.  Part (a) holds for any number of joints.  It closes the loop that Lemma~\ref{prop:repeat} leaves open, and part (b) provides that loop in closed form for a model held over the trip.  With $\hat{z}_s = z_s$, $\Phi_c$ is the polynomial whose roots leave the unit circle above the gains of 1.12 to 1.35 (Section~\ref{sec:rescorr}).  The zero of the model at $-z_s$, outside the unit circle, hides no unstable input.  Consider the gains that the regulators held on the three S setups where they were stored (Table~\ref{tab:pB_bf_iter}), with their dampings and $\hat{z}_s = z_s = 1.457$.  There $\|h_p\|_1$ equals, to the printed digits, the modulus of the static gain.  It is $2.52\,T_s$ on the Pelican at $c = 0.3975$, 2.47 to $2.58\,T_s$ on the PUMA 560, and 3.69 to $4.11\,T_s$ on the Delta robot at 1~ms.  On the PUMA 560 above $c = 0.409$, it exceeds that modulus by less than 0.3\%.  Above gains of about 0.40, from 0.400 to 0.409 over the dampings of the S setups, the impulse response changes sign.  There $\|h_p\|_1$ exceeds the modulus of the static gain, by 2.5 to 3.4 times at $c = 0.8$.  Over the gains from 0.30 to 0.80 and the dampings of the S setups it lies between $2.37\,T_s$ and $4.69\,T_s$.  A prediction error of at most 0.01~rad/s thus changes the error of the measured position of the Pelican by at most 0.13~mrad, the value that Lemma~\ref{prop:repeat} yields there for a repeated mismatch.  A simulation of one joint tested the proposition.  Its plant had 0.7 times the input gain of the model, a velocity coefficient of 0.97, a constant offset, the noise of the plant, and the third input coefficient $b_3$.  The proposition reproduced the position error to within $2 \times 10^{-17}$~rad.  %

\begin{corollary}[Tracking Under Changes of the Task and the Plant]
\label{cor:robust}
In the S setup, with the gains held over the trip and the start of Proposition~\ref{prop:plant_p}b, let the ELSTR meet the assumptions of Theorem~2b of~\cite{r-m:beigi-2026-2}.  These include bounded regressors and parameters that change by at most $\Delta_t$ from sample to sample and by at most $\Delta_r$ from trip to trip.  They also include its excitation along each trip from the sample $N_0$ onward.  For $k \ge N_0$, that theorem bounds the prediction error of the unprojected model of the law.  The bound is $\bar{w}$, the bound of the equation error, plus a term in its bound $\bar{V}_{\mathrm{c},j}(k)$ of the error of the model.  That term does not increase with $j$ or $k$.  So $\|\mathbf{p}_j(k+1)\| \le \eta_j$ for $k \ge N_0$, with $\eta_j$ the value of that bound at $k = N_0$.  For given constants of that theorem, $\eta_j$ holds in every trip and does not increase from trip to trip.  For the same constants, it grows only with $\Delta_t$, $\Delta_r$, and $\bar{w}$, apart from a start-up term in the initial error of the model that vanishes as $j$ grows.  Let the model of the law, after its projection, be the same at every node of trip $j$, an idealization discussed below, and decoupled at joint $l$.  Let $\hat{\mathbf{A}}_1$, $\hat{\mathbf{A}}_2$ be its blocks of the two past velocities and $\hat{\mathbf{B}}_1$, $\hat{\mathbf{B}}_2$ those of the two past inputs.  Decoupled at joint $l$ means that $\hat{\mathbf{B}}_1$ is diagonal in row and column $l$ and that row $l$ of $\hat{\mathbf{B}}_2$ is zero off the diagonal.  It also means that row $l$ of $\hat{\mathbf{A}}_1$ is the $l$-th unit row and that row $l$ of $\hat{\mathbf{A}}_2$ is zero.  Let $c = c_l(j)$, $\hat{b}_1 = (\hat{\mathbf{B}}_1)_{ll} > 0$, $\hat{z}_s = (\hat{\mathbf{B}}_2)_{ll}/(\hat{\mathbf{B}}_1)_{ll}$, and $\hat{h}$ the entry $l$ of the constant term.  Let the projection be inactive, the input unclipped, and the roots of $\Phi_c$ inside the unit circle, with $\varepsilon_l = \varepsilon\tr\bm{\Xi}/(n\hat{b}_1^2)$ in place of $\varepsilon$ throughout part (b).  Then, with $e_j$, $e_{\mathrm{m},j}$, and $p_j$ the components $l$, for $k > N_0$,
\begin{equation}
|e_j(k) - e_{\mathrm{m},j}(k)| \le \|h_p\|_1\,\eta_j + \sum_{i=1}^{N_0} |h_p(k - i)|\,|p_j(i)|,
\label{eq:robust}
\end{equation}
where the last term, from the samples that the theorem does not cover, decays with the roots of $\Phi_c$.
\end{corollary}

The corollary is conditional, and its bound is qualitative.  With the bound of Theorem~2b at each sample in place of $\eta_j$, the first term of Equation~\ref{eq:robust} also sheds the start-up term as $k$ grows along the trip.  The model of the ELSTR changes from node to node, so it is held over the trip only approximately, where it varies slowly along the trajectory.  Part (a) holds then as well, with a filter that changes along the trip, and the corollary would need the gain of that filter in place of $\|h_p\|_1$.  The learned models are also not of the form of part (b), so the numbers above are those of the model of one joint.  Theorem~2b of~\cite{r-m:beigi-2026-2} assumes the bounded regressors that a proof for the closed loop would have to deliver, and its constants are large.  By Corollary~2 of~\cite{r-m:beigi-2026-2}, under its bound on the initial error of every trip, the same holds for the H-ELSTR.  Its bound is the larger of the bounds of the STR and the ELSTR, and that of the ELSTR alone from repetition 5 onward.  What the corollary does show is where a change between the trips enters.  Along the models that the law used, a change of the plant reaches the position error only through a prediction error.  Under its assumptions, Theorem~2b bounds that error in every trip from the sample $N_0$ onward.  What the model learns of the change moves $\hat{h}$, $\hat{z}_s$, and, with several joints, $\varepsilon_l$, and with them $\mathbf{e}_{\mathrm{m},j}$ and $H_p$.  A change of the task also enters through $\mathbf{e}_{\mathrm{m},j}$.  %

The prediction is biased for three reasons.  First, the past velocities in the regressor are measured with noise, which biases least squares toward zero.  Second, the law reacts to every measurement within one sample, which correlates the regressor with the equation error~\cite{r-m:soderstrom-1983,r-m:vandenhof-1993,r-m:gilson-2005}.  Third, the time prior carries the models of earlier points of the trajectory, where the parameters differ, so the fused model of a node lags along the trajectory~\cite{r-m:beigi-2026-2}.  All three are nearly the same in every repetition of the same task, so they repeat.  The shortfall repeats as well.  A task that saturates the input clips it at the same samples in every repetition, and the damping and the weight hold back the same share of the same targets.

{\it A part that the law removes itself:} Where the velocity is differenced from the encoder and the law takes the derivative of the reference, the sampling term $\bm{\gamma}_j$ of Equation~\ref{eq:pos_rec} is the same in every repetition.  It therefore enters the repeatable mismatch.  The backward difference of the reference, which the law of~\cite{r-m:beigi-2026-2} takes where its commissioning chooses it, removes that term from the start.  On the Pelican with differenced velocities, the ELSTR alone left 0.659 mrad with the derivative and the ELSTR+ref 0.0488 mrad.  With the backward difference, the ELSTR alone left 0.0482 mrad, the same as the ELSTR+ref.  %
Most of what the learned reference offset held there was this term.  Where the commissioning kept the derivative, on the Delta robot, the term remains (Table~\ref{tab:app_setups}), and the learned reference offset may learn it, while the correction cannot (Corollary~\ref{cor:gamma}).

{\it The split measured:} The setups S0 and N1, the seeds, $R_f$, and the tests are defined in Section~\ref{sec:setup}.  Table~\ref{tab:pB_split} measures the split on the repeated task and the changing trips of four setups, over the last 20 repetitions up to $R_f$ of the first 10 seeds.  It cannot measure the conditional mean of Lemma~\ref{prop:repeat} directly.  It measures the {\it persistent mean}, the mean over those 20 repetitions at every sample, and the {\it deviation} from it.  The persistent mean differs from the repeatable error for every controller with a term learned across the trips, whose repeatable error moves from trip to trip and is booked in part as deviation.  It differs also for the ELSTR alone, whose repetition prior never settles.  A mean over 20 trips also keeps a twentieth of the variance of a variation that is white from trip to trip.  So the persistent mean has a floor, the RMS of the deviation divided by $\sqrt{19}$, which the table subtracts for every seed.  %
On the PUMA 560, the Delta robot, and the chain, the persistent mean of the ELSTR is 7 to 33 times this floor, and the subtraction changes it by about 1\% or less.  On the Pelican, the corrected persistent part of the ELSTR is 0.011 mrad on the repeated task, a quarter of its deviation.  The quantization of the encoder, which repeats with the motion, is a quarter of that part, so no law that learns from the encoder removes it all.  On the changing trips it is consistent with zero for all three controllers.  The ELSTR+ref falls below the floor on the Pelican, where the errors of successive trips are negatively correlated for all three controllers (Appendix~\ref{app:bf-checks}).  There the floor removes too much, and a comparison of the persistent means across controllers favors the learning layers.  %

On the S setups, Table~\ref{tab:pB_split} checks the recursion of part (a) with the mean gain of the window.  The recursion is driven by the measured $\bar{\mathbf{p}} + \bar{\mathbf{s}}$ and the window mean $\bar{\bm{\gamma}}$ of the sampling term, computed from the reference of every trip of the window.  The sampling term is zero on the Pelican and the PUMA 560, whose law takes the backward difference of the reference.  The recursion reproduced the persistent mean of the ELSTR to within $10^{-13}$ of it wherever the gain held over the window.  It came within $2 \times 10^{-4}$ on the repeated task of the PUMA 560, where the regulator moved a gain between the trips of the window in nine of the ten seeds.  It came within $4 \times 10^{-4}$ on the Delta robot, where it moved one in all ten seeds.  The mean over the trips of a product with a moving gain is not the product of the means.  With a velocity differenced from the encoder, this recursion is the mean over the window of the identity of Equation~\ref{eq:pos_rec}.  The check therefore verifies the bookkeeping of the run, not the content of the lemma on conditional means.  On the idealized chain, part (b), which holds only to the accuracy of the trapezoidal rule, came within 6\% of the persistent mean.  On the Delta robot, where the law takes the derivative of the reference, the error of the recursion without the sampling term would be 1.5 times the persistent mean itself.  %

The error repeated most on the PUMA 560, the Delta robot, and the idealized chain, where its persistent mean was 87\% to 99\% of its RMS on the nominal task.  There the RMS of the repeatable shortfall exceeded that of the repeatable prediction error, by 2.3 to 130 times, while on the Pelican the two were of the same size.  %
These are RMS values of velocities, and they do not say which of the two causes more of the repeatable position error.  Both reach the position through $H_c$, whose gain in the S setup is $T_s/c$ at low frequencies and $T_s/(2 - c)$ at the Nyquist frequency, so the two may differ in frequency content and may cancel.  The shortfall is also in part the response of the loop to the error itself, through the target in Equation~\ref{eq:shortfall}.  On the Delta robot, a first-order argument suggests that much of the large shortfall offsets the sampling term rather than adding to the error.  The law with the damping $\varepsilon$ lags its target by $\varepsilon/(1 + z_s)$ samples at low frequencies (Section~\ref{sec:rescorr}), 0.41 sample at the commissioned $\varepsilon = 1$.  So the shortfall is about $-0.41\,T_s\ddot{\mathbf{q}}_{d,j}$, while the sampling term of the derivative of the reference is about $+0.5\,T_s\ddot{\mathbf{q}}_{d,j}$.  %
The recursion is linear, so it can be driven by each part alone, which attributes the position error.  On the PUMA 560 and the idealized chain, the repeatable shortfall alone drove nearly all of the persistent mean on the repeated task, 0.099 of 0.100~mrad and 55.8 of 56.1~mrad.  On the chain, $T_s = 5$~ms and the gains are 0.007 to 0.038, so $T_s/c$ reaches 0.71~s on the first joint.  The repeatable prediction error alone drove a tenth of the persistent mean there.  On the Pelican the shortfall alone drove 0.0095~mrad and the prediction error alone 0.011~mrad of the 0.016.  On the Delta robot the measurement confirms the first-order argument.  The shortfall alone would have driven 0.151~mrad and the sampling term alone 0.143~mrad.  The two were largely opposed, with a cosine of $-0.79$ between them, and together they left 0.095~mrad.  The prediction error drove less than 0.001~mrad.  On the Delta robot, then, the persistent error is what remains of the sampling term after the lag of the damped law has offset most of it.  %

{\it The backward difference on the Delta robot:} By this reading, removing the sampling term alone on the Delta robot should leave the shortfall uncancelled and raise the error of the ELSTR.  It did.  We ran the eight conditions of the Delta robot with differenced velocities again with the backward difference of the reference, with all else as commissioned with the derivative.  The ELSTR alone then left 1.46 to 1.59 times its error with the derivative, a median of 1.54, and it was worse in all eight, significantly after Holm\textquotesingle s correction over them.  On the repeated task at 1~ms it left 0.151~mrad, about what the shortfall alone drove in the attribution of the persistent mean.  The ELSTR+ref still tracked better than the ELSTR alone in all eight, at a median of 0.22 of its error, from 0.11 to 0.42, against 0.21 with the derivative.  The error of the ELSTR+ref was higher than with the derivative in four conditions and level in four.  The ELSTR+rc, which with the derivative had tracked worse than the ELSTR alone in six of the eight, now tracked about 7\% better in six and level with it in two.  What the learned reference offset removes on the Delta robot is therefore not the sampling term alone, which the backward difference would remove without learning.  Most of it is what the sampling term and the lag of the law at the damping of 1 leave together.  The backward difference of the reference, at the damping of 0.01 searched with it instead of 1, removes that without learning (Section~\ref{sec:joint}).  Section~\ref{sec:joint} advances that difference by the lag of the law, $\varepsilon/(1 + z_s)$, which is then about 0.004 sample.  %

The ELSTR+ref removed most of the persistent part of the ELSTR on the robots.  Before the floor is subtracted, its persistent mean was 0.0075 against 0.095~mrad on the Delta robot and 0.024 against 0.100~mrad on the PUMA 560.  After it, the means were 0.0066 and 0.020~mrad, although for the learning layers the floor subtracts too much.  The ELSTR+ref left the deviations on these two robots as they were.  On the idealized chain it removed a third of the persistent part and raised the deviation, from 7.7 to 11.7~mrad on the repeated task.  The ELSTR+rc removed about half of the persistent part on the PUMA 560 and none on the Delta robot.  On the changing trips of the idealized chain it removed more than the ELSTR+ref, to a persistent mean of 19.9 from 51.9~mrad before the floor is subtracted.  It raised the deviation from 24.1 to 29.9~mrad.  %

On the chain, the deviation of the ELSTR+ref and the ELSTR+rc rose more than the closed-form noise results allow.  With $\phi_d = \phi_b = 0.1$ and $\rho = 0$ there, Equation~\ref{eq:amplify} and Proposition~\ref{prop:rc} predict a factor of at most $2/(2 - 0.1) = 1.053$ on its variance.  On the repeated task their variance was 2.3 and 3.9 times that of the ELSTR, and on the changing trips 1.18 and 1.54 times.  %
The assumptions of those results fail on the chain.  Its input is clipped at the same samples, the conditional variance of what the law leaves moves with the learned term, and the window is not stationary.  Two of the first ten seeds of each member with a learning layer had repetitions above 0.5 rad inside the window, and a third had ten times the deviation of the others.  These seeds are among the 50 of the repeated task in Section~\ref{sec:results}.  On the robots the deviation of the ELSTR+ref was nearly that of the ELSTR.  It was 0.048 against 0.046~mrad on the Pelican, 0.056 against 0.056 on the PUMA 560, and 0.015 against 0.016 on the Delta robot.  There the ratio of their variances stayed within $2/(2 - 0.2) = 1.11$, the bound at their $\phi_d = 0.2$, and on the chain it did not.  %

\begin{table*}[t]\centering\footnotesize
\caption{The repeatable error measured, over the last 20 repetitions up to $R_f$ of the first 10 seeds.  Tables~\ref{tab:pB_rep} to~\ref{tab:pB_tempo} take instead the final 5\% of $R_f$, three repetitions at $R_f = 60$, over 20 or 50 seeds.  The totals here thus differ from those, as for the ELSTR+rc on the chain at N1, 43.6 mrad here and 38.4 in Table~\ref{tab:pB_rep}.  Total: the RMS of the true position error (mrad).  Mean: the RMS of its persistent mean, the mean over the window at every sample, which estimates the repeatable error, and dev.: the RMS of the deviation from it.  Net: the persistent mean with the floor removed in squares, the floor being what a variation independent from trip to trip leaves in a mean over 20 trips.  It is the median over the seeds of the signed square root of mean$^2 - $dev.$^2/19$, with dev. taken with the divisor 20, and 0$^{\ddagger}$ where that median is negative.  On the Pelican, successive trips are negatively correlated for all three members.  The lag-one correlation of the deviations is $-0.41$ to $-0.30$, against about $-0.05$ for a variation independent from trip to trip, so there this floor removes too much.  Elsewhere the correlation lies between $-0.14$ and $0.65$.  There a floor computed with the measured correlation changes the net values by less than 2\%.  The exceptions are E+ref on the PUMA 560 and on the changing trips of the Delta robot, where it changes them by less than 0.001~mrad (Appendix~\ref{app:bf-checks}).  $\bar{\mathbf{p}}$ and $\bar{\mathbf{s}}$: the RMS of the window means of the prediction error and the shortfall of the ELSTR (mrad/s).  Check: the relative error of the recursion of Lemma~\ref{prop:repeat} started from the persistent mean of the ELSTR, with the mean gain of the window.  The recursion is driven by $\bar{\mathbf{p}} + \bar{\mathbf{s}} + \bar{\bm{\gamma}}$ in part (a) on the S setups and by $\bar{\mathbf{p}} + \bar{\mathbf{s}}$ in part (b) on the idealized chain.  It verifies the bookkeeping of the run where the gain held over the window.  On the PUMA 560 and the Delta robot the gain changed between the trips of some seeds, and on the chain the check shows the error of the trapezoidal rule.  Each column is the median over the seeds by itself, so mean$^2$ + dev.$^2$ need not equal total$^2$.  E+ref and E+rc: the ELSTR with the learned reference offset and with the correction.  The smallest total of a row is in bold.}
\label{tab:pB_split}
\setlength{\tabcolsep}{3.5pt}
\begin{tabular}{@{}lrrrrrrrrrrrrr@{}}
\toprule
 & \multicolumn{7}{c}{ELSTR} & \multicolumn{3}{c}{E+ref} & \multicolumn{3}{c}{E+rc} \\
\cmidrule(lr){2-8}\cmidrule(lr){9-11}\cmidrule(lr){12-14}
Condition & total & mean & net & dev. & $\bar{\mathbf{p}}$ & $\bar{\mathbf{s}}$ & check & total & net & dev. & total & net & dev. \\
\midrule
Pelican S0 & 0.049 & 0.016 & 0.011 & 0.046 & 1.12 & 1.02 & 8e-14 & \textbf{0.048} & 0$^{\ddagger}$ & 0.048 & 0.049 & 0.0095 & 0.047 \\
Pelican S0, trips & \textbf{0.132} & 0.030 & 0$^{\ddagger}$ & 0.129 & 2.41 & 1.43 & 3e-14 & 0.142 & 0$^{\ddagger}$ & 0.141 & 0.136 & 0$^{\ddagger}$ & 0.133 \\
PUMA 560 S0 & 0.115 & 0.10 & 0.099 & 0.056 & 1.60 & 8.51 & 2e-04 & \textbf{0.061} & 0.020 & 0.056 & 0.072 & 0.043 & 0.055 \\
PUMA 560 S0, trips & 0.127 & 0.108 & 0.107 & 0.068 & 1.67 & 9.53 & 1e-14 & \textbf{0.075} & 0.022 & 0.068 & 0.092 & 0.061 & 0.067 \\
Delta S0 & 0.096 & 0.095 & 0.095 & 0.016 & 0.426 & 54.2 & 4e-04 & \textbf{0.017} & 0.0066 & 0.015 & 0.096 & 0.094 & 0.017 \\
Delta S0, trips & 0.088 & 0.085 & 0.085 & 0.021 & 0.584 & 45.5 & 4e-04 & \textbf{0.023} & 0.0046 & 0.021 & 0.087 & 0.084 & 0.022 \\
Six-link N1 & 56.6 & 56.1 & 56.1 & 7.74 & 66.9 & 153 & 0.05 & \textbf{40.5} & 38.5 & 11.7 & 43.6 & 40.5 & 15.2 \\
Six-link N1, trips & 57.8 & 51.9 & 51.6 & 24.1 & 52.1 & 138 & 0.06 & \textbf{39.0} & 28.7 & 26.2 & 40.7 & 18.8 & 29.9 \\
\bottomrule
\end{tabular}
\end{table*}
\space

\section{Two Learning Layers: the Learned Reference Offset and the Correction}
\label{sec:added}

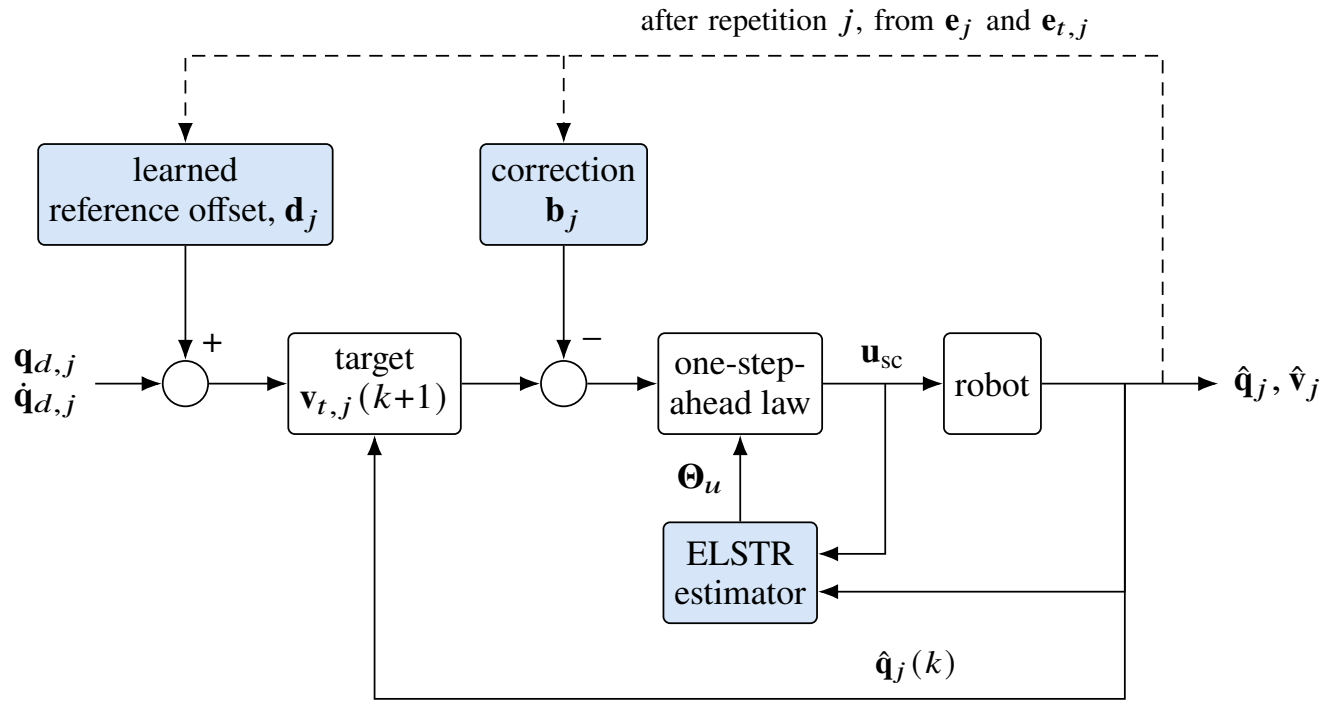
\begin{figure}[!t]
\centering
\resizebox{\linewidth}{!}{%
\begin{tikzpicture}[font=\footnotesize, >={Latex[length=1.6mm]},
  blk/.style={draw, rounded corners=1.5pt, minimum height=8mm, inner sep=2.5pt, align=center},
  lrn/.style={blk, fill=breed},
  sm/.style={draw, circle, inner sep=0pt, minimum size=3.6mm}]
\node[align=center] (ref) at (0,0) {$\mathbf{q}_{d,j}$\\$\dot{\mathbf{q}}_{d,j}$};
\node[sm] (s1) at (1.1,0) {};
\node[blk] (tgt) at (2.6,0) {target\\$\mathbf{v}_{t,j}(k{+}1)$};
\node[sm] (s2) at (4.1,0) {};
\node[blk] (law) at (5.5,0) {one-step-\\ahead law};
\node[blk] (rob) at (7.5,0) {robot};
\node[lrn] (dr) at (1.1,1.5) {learned\\reference offset, $\mathbf{d}_j$};   %
\node[lrn] (br) at (4.1,1.5) {correction\\$\mathbf{b}_j$};
\node[lrn] (est) at (5.5,-1.5) {ELSTR\\estimator};
\draw[->] (ref) -- (s1);
\draw[->] (s1) -- (tgt);
\draw[->] (tgt) -- (s2);
\draw[->] (s2) -- (law);
\draw[->] (law) -- node[above] {$\mathbf{u}_{\mathrm{sc}}$} (rob);
\draw[->] (rob.east) -- ++(1.4,0) node[right] {$\hat{\mathbf{q}}_j, \hat{\mathbf{v}}_j$};
\draw[->] (dr) -- node[pos=0.85, right] {$+$} (s1);
\draw[->] (br) -- node[pos=0.85, right] {$-$} (s2);
\draw[->] (est) -- node[left] {$\bm{\Theta}_u$} (law);  %
\draw[->] (6.65,0) |- ([yshift=1.5mm]est.east);
\draw[->] (8.55,0) |- ([yshift=-1.5mm]est.east);
\draw[->] (8.55,0) -- (8.55,-2.5) -| (tgt.south);
\node[font=\scriptsize, above] at (6.9,-2.5) {$\hat{\mathbf{q}}_j(k)$};
\draw[->, densely dashed] (8.85,0) |- (1.1,2.6) -- (dr.north);
\draw[->, densely dashed] (4.1,2.6) -- (br.north);
\node[font=\scriptsize, above] at (6.5,2.6) {after repetition $j$, from $\mathbf{e}_j$ and $\mathbf{e}_{t,j}$};
\end{tikzpicture}}
\caption{The ELSTR with the two learning layers.  The one-step-\mbox{ahead} law inverts the model of the next node to approach the velocity that it targets.  That model, $\bm{\Theta}_u$ of node $(j,k+1)$, is formed by the ELSTR estimator from the measurements and the applied inputs.  The learned reference offset (+ref) shifts the reference by an offset $\mathbf{d}_j$ learned from the position errors of the previous repetitions.  The correction (+rc) subtracts $\mathbf{b}_j$ from the target, and $\mathbf{b}_j$ is learned from the velocity residuals of the law.  Both are updated between the repetitions (dashed).  The H-ELSTR replaces the estimator by its blend with a self-tuning regulator.}  %
\label{fig:addedlaws}
\end{figure}

Lemma~\ref{prop:repeat} says what must be removed, the repeatable part of $\mathbf{p} + \mathbf{s}$ with the sampling term or the bias of a gyro.  Corollary~\ref{cor:nogain} says that, in the S setup, no larger gain removes it.  Learning in the repetition domain may.  We add such learning to the ELSTR as two learning layers (Figure~\ref{fig:addedlaws}), the learned reference offset (+ref) and the correction (+rc).  %

\subsection{The Learned Reference Offset (+ref)}
\label{sec:refilc}

The first is the way classical ILC is often added to an existing closed loop, by changing the reference that the loop tracks~\cite{r-m:longman-2000}.  Here the loop is the ELSTR, and the reference of its law is shifted by an offset $\mathbf{d}_j(k)$ learned across the repetitions, the learned reference offset,
\begin{multline}
\mathbf{v}_{\mathrm{des},j}(k+1) = \dot{\mathbf{q}}_{d,j}(k+1) + \dot{\mathbf{d}}_j(k+1) \\
+ \frac{1}{T_s}\mathbf{C}_{\mathrm{p}}(j)\left[\mathbf{q}_{d,j}(k) + \mathbf{d}_j(k) - \hat{\mathbf{q}}_j(k)\right],
\label{eq:vdes_ref}
\end{multline}
where $\dot{\mathbf{d}}_j$ is the backward difference of $\mathbf{d}_j$ where the law takes the backward difference of the reference, and its central difference elsewhere.  %
After every repetition the offset is updated from the position errors against the unshifted reference, $\mathbf{e}_j(k) = \mathbf{q}_{d,j}(k) - \hat{\mathbf{q}}_j(k)$, by the P-type law,
\begin{equation}
\mathbf{d}_{j+1}(k) = Q\left\{\mathbf{d}_j(k) + \phi_d\, \mathbf{e}_j(k+\nu_{\mathrm{L}})\right\}, \qquad \mathbf{d}_0 = \mathbf{0},
\label{eq:refilc}
\end{equation}
where $\phi_d$ is the learning gain, $\nu_{\mathrm{L}}$ the phase lead, and $Q$ the zero-phase filter of Equation~\ref{eq:ilc}, here with a lead and a cutoff of its own.  As in classical ILC~\cite{r-m:longman-2000}, the filter acts on the whole update.  In Proposition~\ref{prop:rc} and Corollary~\ref{cor:gamma}, $Q$, $F_Q$, and $\nu_{\mathrm{L}}$ therefore take the offset\textquotesingle s own values.  %
The offset is set to zero at the first sample of every repetition, so every repetition starts on its reference, and the first repetition is that of the ELSTR alone.  This reset after the filter is a projection that lies outside the linear analysis that follows.  The ELSTR keeps learning its models, and the offset removes only what repeats in the error that remains.  Consider the ideal case, in which the law meets its target at every sample, $\mathbf{p}$ and $\mathbf{s}$ do not depend on the offset, and the position loop of Equation~\ref{eq:pos_rec} follows the shifted reference exactly.  It does so from rest with $\mathbf{d}_j(1) = \mathbf{0}$ and the backward difference $\dot{\mathbf{d}}_j$ in the target, while the central difference leaves the sampling term $[\mathbf{d}_j(k+2) - 2\mathbf{d}_j(k+1) + \mathbf{d}_j(k)]/(2T_s)$ in it.  The offset then passes to the position one for one, and the update without a lead shrinks the repeatable error, where $F_Q = 1$, by the factor $1 - \phi_d$ in every repetition.  In other words, the learned reference offset asks the law to aim at a reference that it misses in just the way needed to land on the unshifted one.  Beyond the ideal case, the offset reaches the measured position through nearly the same map as the correction of Section~\ref{sec:rescorr}, the law closed with its position loop.  Proposition~\ref{prop:rc} provides the condition of its convergence.  %

\subsection{Correcting the Law from Its Own Residual (+rc)}
\label{sec:rescorr}

The learned reference offset learns from the position error, through the closed loop.  The split of Equation~\ref{eq:ps} points to a more direct remedy.  At every node the ELSTR knows the velocity at which it aimed and the velocity that it reached.  It can therefore assess its law in the last repetition and correct it in the current one.  Let $\mathbf{v}_{t,j}(k+1)$ be the target of node $(j,k+1)$, the right-hand side of Equation~\ref{eq:vdes}, and let the law aim at the target less a correction $\mathbf{b}_j$ learned across the repetitions,
\begin{equation}
\mathbf{v}_{\mathrm{des},j}(k+1) = \mathbf{v}_{t,j}(k+1) - \mathbf{b}_j(k+1),
\label{eq:rc_law}
\end{equation}
in Equation~\ref{eq:law}.  The {\it residual} of node $(j,k)$ is the measured velocity less the target,
\begin{equation}
\mathbf{e}_{t,j}(k) = \hat{\mathbf{v}}_j(k) - \mathbf{v}_{t,j}(k),
\label{eq:rc_resid}
\end{equation}
and after repetition $j$ the correction is updated node by node,
\begin{equation}
\mathbf{b}_{j+1}(k) = \mathbf{b}_j(k) + \phi_b\, Q_b\{\mathbf{e}_{t,j}(\cdot)\}(k), \qquad \mathbf{b}_0 = \mathbf{0},
\label{eq:rc_update}
\end{equation}
where $\phi_b$ is the learning gain and $Q_b$ a zero-phase second-order Butterworth low-pass filter of cutoff $f_b$, run along the repetition, which here filters only the increment.  With the correction in the law, the definitions of Equation~\ref{eq:ps} yield $\hat{\mathbf{v}}_j(k) = \mathbf{v}_{t,j}(k) - \mathbf{b}_j(k) + \mathbf{s}_j(k) + \mathbf{p}_j(k)$, so the residual is,
\begin{equation}
\mathbf{e}_{t,j}(k) = \mathbf{p}_j(k) + \mathbf{s}_j(k) - \mathbf{b}_j(k),
\label{eq:rc_err}
\end{equation}
where $\mathbf{p}$ carries the noise of the measured velocity.  The correction thus learns the input of the position loop of Lemma~\ref{prop:repeat}, without the sampling term and without the bias of a gyro.  It also moves that input, since the shortfall of Equation~\ref{eq:shortfall} depends on the target.

{\it The map of the law:} Let $T(z)$ be the map of the law from its target to the velocity that it reaches.  Let $G(z)$ be the map from the correction to minus the residual, which closes $T$ with the position loop.  Take one joint with the model of the sampling zero of~\cite{r-m:beigi-2026-2}, $v(k+1) = v(k) + b_1u(k) + b_2u(k-1)$.  A double integrator sampled with a differenced velocity, with an input applied a fraction $\tau$ of a sample late, yields $b_1 = (1-\tau)^2/2$ and $b_2 = 1/2 + \tau - \tau^2$, in units of $T_s$ per unit of input.  So $z_s = b_2/b_1 = 0.59/0.405 = 1.457$ at $\tau = 0.1$.  The same derivation yields a third coefficient, $b_3 = \tau^2/2 = 0.005$, on $u(k-2)$, which the regressor of Section~\ref{sec:family} omits.  %
Take also the law of Equation~\ref{eq:law} with an exact model, no clip, $\mathbf{R} = \varepsilon b_1^2$, and $\mathbf{W} = \rho b_1^2$.  Eliminating the input between the model and the law, and closing the position loop of Equation~\ref{eq:pos_rec} with the target $\mathbf{v}_{t,j}$, yields, in the S setup,
\begin{align}
T(z) &= \frac{z\,(z + z_s)}{(1+\varepsilon+\rho)z^2 + (z_s - 2\rho - \varepsilon)z + \rho}, \nonumber\\
G(z) &= \frac{T(z)\,(z - 1 + c)}{z - 1 + c\,T(z)},
\label{eq:tg}
\end{align}
with $T(1) = G(1) = 1$, and we write $G(\omega)$ for $G(e^{i\omega T_s})$.  At low frequencies $T'(1) = -\varepsilon/(1 + z_s)$, so the law lags its target by $\varepsilon/(1 + z_s)$ samples.  The position loop cancels this lag in $G$, whose first-order terms in $z - 1$ cancel, so $G = 1 + O((z-1)^2)$ at $z = 1$ for every $\varepsilon$.  With $\rho = 0.3$ and $\varepsilon$ from 0 to 1, the position loop of this model is stable for gains below 1.12 to 1.35.  These limits are above the gains of the S setups, taken over the grid of 0.30 to 0.80 in steps of 0.05 (Table~\ref{tab:pB_bf_iter}).  %
With a damping $\varepsilon$ below $(z_s - 1)/2$, which is 0.23 where the velocity is differenced, the weight $\rho = 0$ is admissible only where $|z_s| < 1$, as with a velocity sensor, where $z_s = \tau/(1-\tau) = 0.11$.  With $\rho = 0$, $z_s > 1$, and no damping, $T = G = 1$ would hide an unstable input, $u = z(z - 1)v/[b_1(z + z_s)]$, which is why $\rho = 0.3$ where the velocity is differenced.  %

The learned reference offset reaches the measured position through nearly the same map.  Let an offset $D$ cause the deviation $\delta V_{\mathrm{des}}$ of the target and the deviation $X_q$ of the measured position.  With the backward difference of $\mathbf{d}_j$ in Equation~\ref{eq:vdes_ref}, $T_s\,\delta V_{\mathrm{des}} = [(z - 1 + c)D - cX_q]/z$, and, with the backward difference of the measured position, $X_q(z-1)/z = T_s T\,\delta V_{\mathrm{des}}$.  So the map of the offset, $G_d = X_q/D$, is $T(z - 1 + c)/(z - 1 + cT) = G$.  With the central difference, on the Delta robot, $G_d = G + T(z-1)^2/[2(z - 1 + cT)]$, which is also $1 + O((z-1)^2)$.  %

\begin{proposition}[The Learning Layers in Frequency]
\label{prop:rc}
Take the model of Equation~\ref{eq:tg} in the S setup, with the gain $c$ held over the trips, and treat $Q$, $Q_b$, $G$, and $G_d$ as multipliers at every frequency $\omega$ along the trajectory.
(a) Let the repeatable residual depend on the correction only through $G$, $\mathbb{E}[\mathbf{e}_{t,j} \mid \mathcal{F}^-_{j-1}] = \bm{\mu}^0 - G\{\mathbf{b}_j\}$, with $\bm{\mu}^0 = \mathbb{E}[\mathbf{p}_j + \mathbf{s}_j \mid \mathcal{F}^-_{j-1}]$ at $\mathbf{b} = \mathbf{0}$, the repeatable residual without the correction, which holds no sampling term, taken as fixed.  Let $\mathbf{b}^*$ be the correction that cancels it, $G\{\mathbf{b}^*\} = \bm{\mu}^0$, and let $\bm{\delta}_j = \mathbf{b}^* - \mathbb{E}\,\mathbf{b}_j$.  Then,
\begin{equation}
\bm{\delta}_{j+1}(\omega) = \left[1 - \phi_b\, F_{Q_b}(\omega)\, G(\omega)\right] \bm{\delta}_j(\omega),
\label{eq:rc_conv}
\end{equation}
which converges to zero wherever $|1 - \phi_b F_{Q_b} G| < 1$, and, where $G = 1$, for every $0 < \phi_b < 2$ wherever $F_{Q_b} > 0$.
(b) Let the repeatable position error be $\mathbf{x}^0$ without the offset, taken as fixed, and depend on the offset only through its map $G_d$, $\mathbf{x}_j = \mathbf{x}^0 - G_d\{\mathbb{E}\,\mathbf{d}_j\}$.  With the whole update filtered, as in Equation~\ref{eq:refilc},
\begin{multline}
\mathbf{x}_{j+1}(\omega) = F_Q(\omega)\left[1 - \phi_d\, e^{i\omega\nu_{\mathrm{L}}T_s} G_d(\omega)\right] \mathbf{x}_j(\omega) \\
+ \left[1 - F_Q(\omega)\right] \mathbf{x}^0(\omega),
\label{eq:ref_conv}
\end{multline}
which converges wherever $F_Q|1 - \phi_d e^{i\omega\nu_{\mathrm{L}}T_s}G_d| < 1$, to $(1 - F_Q)\,\mathbf{x}^0/(1 - F_Q + F_Q\phi_d e^{i\omega\nu_{\mathrm{L}}T_s}G_d)$, which vanishes where $F_Q = 1$ and is small where $1 - F_Q$ is small against $\phi_d$.  %
(c) Let the varying part $\xi_j$ of the residual without the correction be independent from one repetition to the next, with the spectrum $S_\xi(\omega)$ along the trajectory.  Where $G = 1$, the deviation of the correction about its mean has the spectrum $\phi_b F_{Q_b} S_\xi/(2 - \phi_b F_{Q_b})$, and what the law misses has the spectrum $2S_\xi/(2 - \phi_b F_{Q_b})$.  For an ideal filter, which passes its band and stops the rest, the stationary variance of a component of the correction at a node is,  %
\begin{equation}
\Var\{b_j(k)\} = \frac{\phi_b}{2 - \phi_b}\, \sigma_\xi^2,
\label{eq:rc_var}
\end{equation}
with $\sigma_\xi^2$ the variance of the varying part after the filter, where it is stationary along the trip.  What the law misses in the band then has the variance $2\sigma_\xi^2/(2 - \phi_b)$, and above the band the varying part passes unchanged.  Where $F_Q = 1$ and $G_d = 1$, the offset without a lead obeys the same, with $\phi_d$ in place of $\phi_b$.  The varying part of the position error without the offset then takes the place of that of the residual.  %
\end{proposition}

\begin{proof}
(a) The correction $\mathbf{b}_j$ is fixed by $\mathcal{F}^-_{j-1}$, so the conditional mean of Equation~\ref{eq:rc_update} is $\mathbb{E}[\mathbf{b}_{j+1} \mid \mathcal{F}^-_{j-1}] = \mathbf{b}_j + \phi_b Q_b\{\bm{\mu}^0 - G\{\mathbf{b}_j\}\}$, and its expectation is $\mathbb{E}\,\mathbf{b}_{j+1} = \mathbb{E}\,\mathbf{b}_j + \phi_b Q_b\{\bm{\mu}^0 - G\{\mathbb{E}\,\mathbf{b}_j\}\} = \mathbb{E}\,\mathbf{b}_j + \phi_b Q_b\{G\{\bm{\delta}_j\}\}$.  Subtracting it from $\mathbf{b}^*$ yields Equation~\ref{eq:rc_conv}, since a zero-phase filter multiplies every frequency by its real gain.  Where $G = 1$, $0 \le F_{Q_b} \le 1$ and $0 < \phi_b < 2$ yield $|1 - \phi_b F_{Q_b}| < 1$ wherever $F_{Q_b} > 0$.  (b) The expectation of Equation~\ref{eq:refilc} is $\mathbb{E}\,\mathbf{d}_{j+1} = F_Q[\mathbb{E}\,\mathbf{d}_j + \phi_d e^{i\omega\nu_{\mathrm{L}}T_s}\mathbf{x}_j]$ at every frequency, and with $G_d\{\mathbb{E}\,\mathbf{d}_j\} = \mathbf{x}^0 - \mathbf{x}_j$ it yields Equation~\ref{eq:ref_conv} and its fixed point.  (c) At one frequency, the deviation $\zeta_j$ of the correction obeys $\zeta_{j+1} = (1 - \phi_b F_{Q_b})\zeta_j + \phi_b F_{Q_b}\xi_j$, where $\xi_j$ is the varying part of the residual without the correction.  $\zeta_j$ depends only on the earlier repetitions and is therefore independent of $\xi_j$, so the stationary spectrum $S_\zeta$ of $\zeta_j$ satisfies $S_\zeta = (1 - \phi_b F_{Q_b})^2 S_\zeta + \phi_b^2 F_{Q_b}^2 S_\xi$, which yields $S_\zeta = \phi_b F_{Q_b} S_\xi/(2 - \phi_b F_{Q_b})$.  What the law misses, $\xi_j - \zeta_j$, has the spectrum $S_\xi + S_\zeta = 2S_\xi/(2 - \phi_b F_{Q_b})$.  The ideal filter yields Equation~\ref{eq:rc_var} at a node, and the offset without a lead, where $F_Q = 1$ and $G_d = 1$, obeys the same recursion with $\phi_d$.
\end{proof}

Parts (a) and (b) are the first-order convergence conditions of ILC~\cite{r-m:norrlof-2002-2} applied to the maps $G$ and $G_d$, and part (c) is the noise result of~\cite{r-m:gunnarsson-2006,r-m:butcher-2008}, Equation~\ref{eq:amplify} with $m_{\mathrm{L}} = \phi_b F_{Q_b} G$.  The proposition is an approximation in frequency.  On a trip of $N$ samples, $Q_b$ and $G$ are $N \times N$ matrices, a forward and backward filter of a finite record and a causal map with a zero initial state.  These matrices do not commute.  The exact statement is the recursion of the trip, $\mathbb{E}[\mathbf{b}_{j+1} \mid \mathcal{F}^-_{j-1}] - \mathbf{b}^*_j = (\mathbf{I} - \phi_b \mathbf{Q}_b \mathbf{G}_{c(j)})(\mathbf{b}_j - \mathbf{b}^*_j)$.  Here $\mathbf{G}_{c(j)}$ is the map at the gain of trip $j$, which changes from trip to trip with the gain, and $\mathbf{b}^*_j$ is the correction that cancels $\bm{\mu}^0$ through it.  Part (a) is the approximation in frequency of that recursion.  The matrices also depend on the ends of the trip.  The code runs both filters with \textit{filtfilt} of MATLAB and its default treatment of the ends.  Beyond the trip, the lead holds the last value of the learning signal.  The central difference of $\mathbf{d}_j$ is zero at the first sample and the backward difference at the last, the residual is zero where it is undefined, and $\mathbf{d}_j(1)$ is reset to zero after the filter.  The numbers in frequency below are therefore not bounds on the trip.  The other assumptions hold only approximately as well.  The repeatable residual $\bm{\mu}^0$ drifts as the estimators learn, and the prediction error depends on the operating point, which the correction moves.  Also, the part of the varying residual that the repetition prior carries from one trip to the next is not independent.  The convergence of the coupled system, in which the estimators learn from the data that the offset or the correction produced, is open, and only the simulations of Section~\ref{sec:results} support it.  %

The weight is $\rho = 0$ with the velocity sensors and gyros of the arms and the Delta robot and on the idealized chains.  There the law with an exact model and $\varepsilon \to 0$ reaches its target in one sample, so $T = 1$.  The residual of Equation~\ref{eq:rc_err} is then $\mathbf{p} + \mathbf{s} - \mathbf{b}_j$ whatever the position loop does, and part (a) holds there with $G = 1$.  The offset there reaches the position through the trapezoidal loop of Lemma~\ref{prop:repeat}(b), which this paper does not analyze.  Where the velocity is differenced, $\rho = 0.3$, and the law reaches only the share $1/(1 + \varepsilon + \rho)$ of a change of its target in one sample.  This share is 0.77 on the Pelican and the muscle joint, 0.71 on the PUMA 560 at $\varepsilon = 0.1$, and 0.43 on the Delta robot at $\varepsilon = 1$ (Table~\ref{tab:app_setups}).  %
At these dampings and for gains $c$ from 0.30 to 0.80, $\mathcal{R}e\{G\}$ is negative above 0.66 to 0.77 of the Nyquist frequency on the Pelican and the muscle joint.  $\mathcal{R}e\{G\}$ is negative above 0.63 to 0.75 of the Nyquist frequency on the PUMA 560 and above 0.45 to 0.60 on the Delta robot.  The range of gains, 0.30 to 0.80, includes the gain of 0.398 on the Pelican.  Over these setups and gains, $G(-1)$ lies between $-0.48$, on the Pelican at $c = 0.30$, and $-0.09$, on the Delta robot at $c = 0.8$.  %
There the factor of Equation~\ref{eq:rc_conv} exceeds 1 for every $\phi_b > 0$, though barely, since $F_{Q_b}$ is near zero there.  The mean correction therefore does not converge above the frequency where $\mathcal{R}e\{G\}$ turns negative, the {\it crossover}.  The zero-phase filter passes every frequency below the Nyquist frequency with a positive gain, so no cutoff bounds the mean correction in the model.  The cutoff only limits its growth rate, since $Q_b$ filters only the increment of Equation~\ref{eq:rc_update}, unlike $Q$ in Equation~\ref{eq:refilc}.  How fast the growth is on a trip of finite length is a question of the long-term stability of ILC~\cite{r-m:longman-2000}, which the matrices of the trip answer.  Consider the model on a trip of finite length, with the ends of the zero-phase filter of the code.  There the iteration matrix $\mathbf{I} - \phi_b \mathbf{Q}_b \mathbf{G}_{c}$ of the mean correction, at a fixed gain $c$, has a spectral radius above 1 on the five setups with differenced velocities.  It ranges from $1 + 6 \times 10^{-6}$ on the PUMA 560, at the gains it held, to 1.03 on the Delta robot at 2~ms.  In this model the mean correction therefore diverges, with its growing mode in the first samples of the trip.  The iteration matrix of the mean offset is computed in the same way, with the zero-phase filters of the code written as $N \times N$ matrices.  Its spectral radius there is 0.79 to 0.81, so the mean offset converges (Table~\ref{tab:pB_bf_iter}, Appendix~\ref{app:bf-checks}).  The error of the ELSTR+rc on the Delta robot with differenced velocities was still rising at $R_f$, by 5\% to 9\% at 1~ms and by 14\% at 2~ms over its last 30 repetitions.  %
In the passband, $f \le f_b$, $G$ is 1 within 0.35\% and 0.04 degrees, so in the model the correction needs no phase lead there.  With an inexact model of the law, $G(1) = 1$ still holds for any static gain $T(1)$ of the law, but $G'(1) = [T(1) - 1]/[c\,T(1)]$, so $G$ is one to second order only where $T(1) = 1$.  The muscle joint with a velocity sensor has $\rho = 0.3$ and $z_s = 0.11$, where $\mathcal{R}e\{T\}$ stays positive at every frequency, with $T(-1) = 0.43$.  Equation~\ref{eq:tg}, written for the S setup, does not cover its position loop.  %

{\it The two updates:} Equation~\ref{eq:refilc} filters the whole update, the form of classical ILC~\cite{r-m:longman-2000}, and Equation~\ref{eq:rc_update} filters only the increment.  By part (b), the first converges wherever $F_Q|1 - \phi_d e^{i\omega\nu_{\mathrm{L}}T_s}G_d| < 1$, which the attenuation of the filter ensures above its cutoff, at the price of a bias where $F_Q < 1$.  At the commissioned settings of the S setups, this factor is at most 0.82 at any frequency in the model, so there the mean offset converges at every frequency.  The second leaves no bias wherever $F_{Q_b} > 0$, so at its fixed point the correction removes the whole mean of the residual.  The price is no contraction above the crossover, and on a trip of finite length the mean grows from the ends of the filter (Appendix~\ref{app:bf-checks}).  This paper does not compare the two forms on the same layer.  %

{\it The lead:} In the model, the layers learn through $G$ and $G_d$, which are equal to $1 + O((z-1)^2)$, so in the model neither needs a lead in its passband.  Up to the cutoff of the learned reference offset, $G$ is 1 within 3\% and 1 degree on the Pelican, the PUMA 560, and the muscle joint.  On the Delta robot, whose cutoff of 51.2 Hz lies far up its band, the offset learns through $G_d$.  It departs from 1 by up to 2.0\% and 0.6 degree at 1 ms and 4.7\% and 1.2 degrees at 2 ms, for gains $c$ from 0.30 to 0.80.  Yet the commissioning chose a lead for the offset on 12 of the 16 setups, up to 3 samples, or 86 degrees at the cutoff of 16 Hz on the Pelican with differenced velocities.  The leads thus suggest a phase lag that the one-joint model lacks, which this paper has not identified.  %
Where the velocity is differenced from an encoder, the residual is itself a differenced velocity, whose white noise is that of the encoder times $\sqrt{2}/T_s$.  The learned reference offset learns from the measured position, whose noise is that of the encoder itself.  The quantization of an encoder is not white, so this holds only roughly.  We therefore expect the correction to need a smaller gain and a lower cutoff there than the learned reference offset, as the commissioning found (Table~\ref{tab:app_setups}).  %

\begin{corollary}[What the Correction Cannot Learn]
\label{cor:gamma}
If the mean correction reaches a fixed point, the repeatable residual vanishes there in the mean wherever $F_{Q_b} > 0$, and under the assumptions of Proposition~\ref{prop:rc} that point attracts only where $|1 - \phi_b F_{Q_b} G| < 1$.  The mean of the repeatable position error that remains there is $H_c\{\mathbb{E}[\bm{\gamma}_j \mid \mathcal{F}^-_{j-1}]\}$ in the S setup with the derivative of the reference.  With a velocity sensor or gyros, it is $H_c\{-\mathbb{E}[\mathbf{n}_{v,j} \mid \mathcal{F}^-_{j-1}]\}$, to the accuracy of Lemma~\ref{prop:repeat}(b), where the conditional mean of $\mathbf{n}_{v,j}$ holds the bias of a gyro.  If the mean offset reaches a fixed point, the repeatable position error vanishes there where $F_Q = 1$.  In the model of Proposition~\ref{prop:rc}, it is small at that fixed point where $1 - F_Q$ is small against $\phi_d$, whatever the sampling term and the bias.  %
\end{corollary}

\begin{proof}
With the correction, $\hat{\mathbf{v}}_j = \mathbf{v}_{t,j} + \mathbf{e}_{t,j}$ by Equation~\ref{eq:rc_resid}, so Equation~\ref{eq:pos_rec}, written with the target $\mathbf{v}_{t,j}$, becomes $\mathbf{e}_j(k+1) = (\mathbf{I} - \mathbf{C}_{\mathrm{p}}(j))\mathbf{e}_j(k) - T_s[\mathbf{e}_{t,j}(k+1) + \bm{\gamma}_j(k+1)]$.  The repeatable velocity mismatch of Lemma~\ref{prop:repeat} is then $\mathbb{E}[\mathbf{e}_{t,j} + \bm{\gamma}_j \mid \mathcal{F}^-_{j-1}]$ in the S setup and $\mathbb{E}[\mathbf{e}_{t,j} - \mathbf{n}_{v,j} \mid \mathcal{F}^-_{j-1}]$ in the T and G setups, which are $\mathbb{E}[\bm{\gamma}_j \mid \mathcal{F}^-_{j-1}]$ and $-\mathbb{E}[\mathbf{n}_{v,j} \mid \mathcal{F}^-_{j-1}]$ where the repeatable residual vanishes.  At a fixed point of the mean correction, the mean of Equation~\ref{eq:rc_update} yields $Q_b\{\mathbb{E}\,\mathbf{e}_{t,j}\} = \mathbf{0}$, so the repeatable residual vanishes in the mean wherever $F_{Q_b} > 0$.  The lemma turns the mismatches into the errors stated.  The offset learns from the position error itself.  At a fixed point of the mean of Equation~\ref{eq:refilc}, $(1 - F_Q)\,\mathbb{E}\,\mathbf{d} = F_Q\phi_d e^{i\omega\nu_{\mathrm{L}}T_s}\mathbf{x}$ at every frequency, so the repeatable position error $\mathbf{x}$ vanishes where $F_Q = 1$.  %
\end{proof}

The results are consistent with Corollary~\ref{cor:gamma}.  On the Delta robot with differenced velocities, where the law takes the derivative of the reference, the ratio of the ELSTR+ref to the ELSTR was 0.18 at both sample periods.  That of the ELSTR+rc was 1.02 and 1.11 there, as it may be where the repeatable $\mathbf{p} + \mathbf{s}$ partly offsets $\bm{\gamma}$.  With gyros the ratios were 0.92 and 0.84 for the ELSTR+ref on the Pelican and the PUMA 560, and 0.98 and 1.003 for the ELSTR+rc (Section~\ref{sec:results}).  %

The H-ELSTR+ref and the H-ELSTR+rc add the same layers, with the same settings, to the H-ELSTR.  The learning gains and cutoffs of both layers, and the lead of the offset, are commissioned once per robot and sensor on the nominal task, on the ELSTR that sets its own gain.  The H-ELSTR versions take the settings of the ELSTR (Appendices~\ref{app:setup} and~\ref{app:bf-comm}).
The same layers, with the same settings, also run on the LSTR (LSTR+ref and LSTR+rc), whose law inverts the model of the next node learned across the repetitions alone.  W+ref puts the same learned reference offset on the warm STR.  The warm STR is the STR that carries its model from trip to trip, a regulator that adapts along time only.  %

\subsection{When the Task Changes from Trip to Trip}
\label{sec:trips}

The learned reference offset and the correction are indexed by the sample, so on a task that changes from trip to trip they carry whatever they learned on the last trip over to the next.  At a fixed point they hold the mean over the trips of what repeats, while the models of the ELSTR, which describe the dynamics near every point rather than a command, follow the change.  Part (c) of Proposition~\ref{prop:rc} applies to the change as well, for both layers.  On a task that changes, the part of $\mathbf{p} + \mathbf{s}$ that is particular to a trip is not fixed by $\mathcal{F}^-_{j-1}$, so it belongs to the varying part.  If it is independent from trip to trip, it enters the correction exactly as the noise does.  A correction with the gain $\phi_b$ then adds, within the band of its filter, $\phi_b/(2 - \phi_b)$ times its variance to what the law misses, while it removes the mean.  The offset does the same with the part of the position error that is particular to a trip and the gain $\phi_d$.  This is Equation~\ref{eq:amplify} with $m_{\mathrm{L}} = \phi_b F_{Q_b} G$ or, within the passband of $Q$, $\phi_d e^{i\omega\nu_{\mathrm{L}}T_s}G_d$.  Both learning layers thus carry the departures of earlier trips into the next one, as classical ILC does.  A layer therefore helps on a changing task only where the repeatable part is large against the part particular to each trip.  The larger the gain, the larger the repeatable part must be.  So a gain commissioned on the identically repeated task may learn too fast for a task that changes.  A change that is correlated from trip to trip, such as a friction that drifts or a load that changes slowly, is easier to follow, so the trade-off is a guide rather than a rule.  %

\section{Evaluation}
\label{sec:eval}

\subsection{Robots, Tasks, and Protocol}
\label{sec:setup}

The controllers run on six simulated systems~\cite{r-m:beigi-2026-2}.  Forty-eight of the 70 conditions are those of~\cite{r-m:beigi-2026-2}.  Two are idealized six-link chains that move in a vertical plane.  One is serial, with a motor at every joint, and the other is driven about the absolute angle of every link, as by belts from the base.  Both run at two noise levels of their sensors, N0 (nominal) and N1 (higher).  Three others are models of the Pelican direct-drive arm~\cite{r-m:kelly-2005,r-m:campa-2004}, of the PUMA 560~\cite{r-m:armstrong-1986,r-m:corke-1994}, and of a Delta robot in its pick-and-place cycle~\cite{r-m:wu-2024}, sampled at 1 and 2 ms.  The last is a model of a horizontal joint turned through a pulley by an antagonistic pair of McKibben pneumatic muscles~\cite{r-m:wang-2026,r-m:tondu-2000}.  All have friction that no controller is told of, an input applied after a computation time of 10\% of the sample, and a noise of 0.5\% of the input limits on the plant.  %
Each muscle of the joint pulls with the static force of {\it Tondu and Lopez}~\cite{r-m:tondu-2000}, from a chamber whose pressure a regulator drives toward its command with a lag of 30 ms.  The input is the difference of the two commands around a co-contraction of 3 bar.  So the input reaches the motion through the dynamics of the air, a state that the velocity model of the regulators does not hold (Appendix~\ref{app:setup}).  %
The Pelican, the PUMA 560, the Delta robot, and the muscle joint are measured by their encoders, with the velocity differenced from them (S0) or with a velocity sensor (T0).  The Pelican and the PUMA 560 also run with gyros (G0).  A {\it setup} is one system with one sensing and sample period, or one chain at one noise level, 16 in all.  Each system has its identically repeated task.  Changing trips scale the amplitudes by 0.8 to 1 and move the centers.  A task family has four variants of one motion.  A payload of up to 30\% of the mass of the last link is drawn anew in every trip.  A friction drifts by up to 50\% with a time constant of 20 trips.  A tempo changes along the path by up to $\pm 20$\% from trip to trip.  On the Delta robot at 2 ms with a velocity sensor and on the muscle joint with differenced velocities, changing trips also change by 5, 10, and 40\% instead of 20\%.  A change $\delta$ draws the factor of the amplitude from $1 - \delta$ to 1 and moves the centers $\delta/0.2$ times as far as in the other changing trips.  %
Every one of these 70 conditions has classical ILC and the learning layers.  %

All regulators run as black boxes~\cite{r-m:beigi-2026-2}.  Each sets its own position gain in every repetition.  The damping of the law, the velocity of the reference where the velocity is differenced, and the gains of the learning layers are commissioned once per robot and sensor on its nominal task.  They are kept for every task of that robot and sensor, with the Delta robot at 1 and at 2~ms counting as two (Appendix~\ref{app:bf-comm} states when, and on which law).  On the Pelican, the PUMA 560, and the muscle joint with differenced velocities, the layers kept settings commissioned before the law took the backward difference of the reference.  The cap on the learning gain was set after a gain of 0.8 had made the ELSTR+ref end above 0.5~rad on one evaluation seed of the PUMA 560 in each of three conditions.  Every controller of a condition runs to the same number of repetitions $R_f$, the first of 60, 120, and 240 at which no controller still improves by more than 1\% per repetition (Appendix~\ref{app:setup}).  Each condition has 20 seeds, or 50 on the repeated tasks of the six-link chains, the Pelican, the PUMA 560, and the muscle joint.  The noise of the sensors and of the input is drawn from a stream of the seed and the repetition.  So is every change of the task or of the plant from one trip to the next.  So a seed is the same for every controller, and the nominal plant is the same in every seed.  The error of a repetition is the RMS of the error of the joints against the true position, pooled over the joints and the samples.  The error of a seed is the mean of these over the final 5\% of the $R_f$ repetitions, and the error of a controller is the median of these over the seeds.  Two controllers of a condition are compared by the median over the seeds of the per-seed ratio of their errors, below 1 where the first is better.  They are also compared by the signed-rank test of {\it Wilcoxon} on the paired errors of the seeds, at $p < 0.05$ after the correction of {\it Holm} over a {\it test set} of conditions tested together.  The test sets are listed with their sizes in Appendix~\ref{app:setup}.  %
The test is on the paired errors, and the effect is the median of the paired ratios, so the two may disagree in direction where the ratios are spread.  A ratio may also disagree with the difference of the two medians over the seeds, which fall on different seeds.  %
The comparisons of the ELSTR+ref and the ELSTR+rc with the ELSTR were specified before the runs.  The best member of a kind and the strongest classical ILC of a condition are chosen after the runs, on the same seeds.  A controller that improves by less than 1\% per repetition counts as converged, so a slow learner may still improve after $R_f$, which favors the faster members at $R_f$.  Over the 600 repetitions of Figure~\ref{fig:plantchange}, for example, the LSTR ended below the ELSTR on the Pelican with differenced velocities, 0.016 against 0.021 mrad.  %

\subsection{Results}
\label{sec:results}

\begin{table}[!t]
\centering\scriptsize
\caption{Controllers and learning layers, with the short designators of Tables~\ref{tab:pB_split} and~\ref{tab:pB_summary}.}
\label{tab:pB_designators}
\setlength{\tabcolsep}{3pt}\setlength{\extrarowheight}{1.5pt}\setlength{\arrayrulewidth}{0.3pt}
\begin{tabular}{@{}>{\raggedright\arraybackslash}p{0.26\linewidth}>{\raggedright\arraybackslash}p{0.71\linewidth}@{}}
\toprule
Designator & Components \\
\midrule
\arrayrulecolor{black!22}
STR & one model, from the previous instant, restarted in every trip \\
\hline
Warm STR & the STR, carrying its model from trip to trip \\
\hline
LSTR (L) & one model per instant, from the same instant of the previous repetition (1990~\cite{r:beigi-cl-conf-1990}) \\
\hline
ELSTR (E) & the LSTR with the prior of the previous instant too, the two fused by covariance intersection \\
\hline
H-ELSTR (H) & the STR and the ELSTR side by side, their models blended, the ELSTR alone from repetition 5 \\
\hline
+ref, +rc & the two learning layers, learned across the repetitions and added to a regulator: the learned reference offset $\mathbf{d}_j$ (Equation~\ref{eq:refilc}) and the correction $\mathbf{b}_j$ from the residual of the law (Equation~\ref{eq:rc_update}) \\
\hline
ELSTR+ref (E+ref) & the ELSTR with the learned reference offset \\
\hline
ELSTR+rc (E+rc) & the ELSTR with the correction \\
\hline
H-ELSTR+ref, H-ELSTR+rc\newline (H+ref, H+rc) & the H-ELSTR with the offset or with the correction \\
\hline
LSTR+ref, LSTR+rc\newline (L+ref, L+rc) & the LSTR with the offset or with the correction \\
\hline
W+ref & the warm STR with the learned reference offset \\
\hline
ILC & classical ILC (Equation~\ref{eq:ilc}) on PD or PD+ feedback, with the commissioning (Section~\ref{sec:ilc} and Appendix~\ref{app:setup}) that has the lowest error in the condition \\
\hline
Task-flexible ILC & classical ILC projected onto functions of the current reference \\
\hline
L/E/H & the best of the LSTR, the ELSTR, and the H-ELSTR in the condition \\
\hline
E/H+ref/rc & the best of E+ref, E+rc, H+ref, and H+rc in the condition \\
\arrayrulecolor{black}
\bottomrule
\end{tabular}
\end{table}

\begin{figure}[!t]   %
\centering
\includegraphics[width=\linewidth]{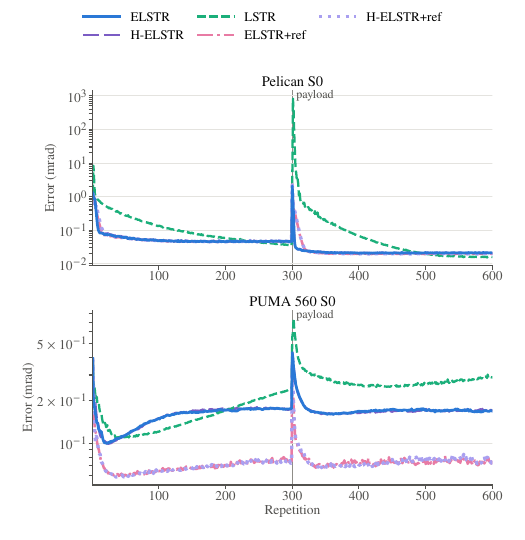}
\caption{A change of the plant: the position error (mrad, logarithmic axis) at every repetition of the repeated task with differenced velocities, the median over 10 seeds.  A payload of 30\% of the mass of the last link acts from repetition 300 onward (the vertical line).  The LSTR, the ELSTR, and the H-ELSTR are those of~\cite{r-m:beigi-2026-2} on the same seeds.}
\label{fig:plantchange}
\end{figure}

\begin{figure*}[!t]
\centering
\includegraphics[width=0.98\textwidth]{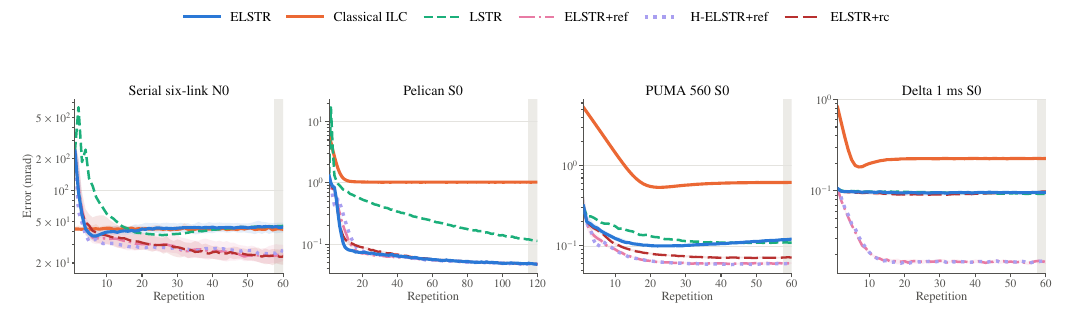}
\caption{The tasks repeated exactly: the position error of every repetition (mrad, logarithmic axis), up to the repetition $R_f$ of the stopping rule of Appendix~\ref{app:setup}.  The curves are the medians over the seeds of the ELSTR, classical ILC, the LSTR, the ELSTR+ref, the H-ELSTR+ref, and the ELSTR+rc.  The interquartile band is shown for all but the LSTR and the H-ELSTR+ref.  The shaded strip at the right is the final 5\% of the repetitions, over which the tables measure the error.  Classical ILC is the strongest of the condition, and S0 is a velocity differenced from the encoder.}
\label{fig:curves_rep}
\end{figure*}

\begin{figure*}[!t]
\centering
\includegraphics[width=0.98\textwidth]{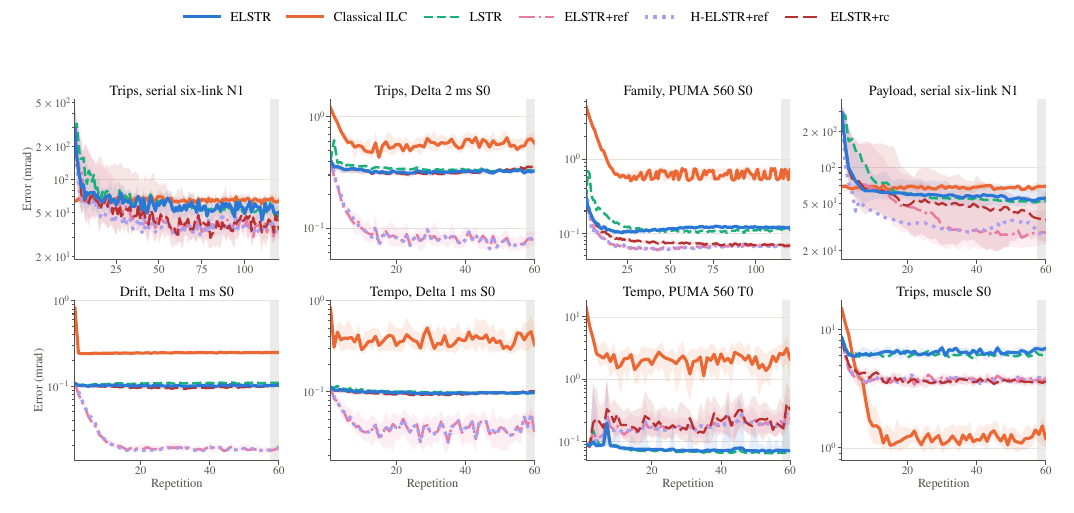}
\caption{The tasks that change from trip to trip, as in Figure~\ref{fig:curves_rep}: changing trips, a task family, a changing payload, a drifting friction, a changing tempo, and the muscle joint under changing trips.  T0 is a velocity sensor.  The curves are the medians over the seeds of every repetition, while the tables average the final repetitions of every seed first.  Where a controller has isolated large repetitions late, its curve may therefore lie below its value in the table.  An example is the ELSTR under the tempo of the PUMA 560 with a velocity sensor.}
\label{fig:curves_vary}
\end{figure*}

\begin{table*}[t]\centering\footnotesize
\caption{The learning layers by group of conditions: the conditions where the first controller was significantly better, worse, or neither (W/L/T) and the median over the conditions of the ratio of the errors.  The ratio of a condition is the median over the seeds of the per-seed ratio of the error of the first controller to that of the second, below 1 where the first is better.  It is printed with more digits where two would round to 1.00.  A condition counts as W or L where the paired signed-rank test yields $p < 0.05$ after Holm\textquotesingle s correction over its test set, and as T, no significant difference, otherwise.  E+ref and E+rc: the ELSTR+ref and the ELSTR+rc, specified before the runs.  L/E/H: the best of the LSTR, the ELSTR, and the H-ELSTR alone in the condition.  E/H+ref/rc: the best of the ELSTR+ref, the ELSTR+rc, the H-ELSTR+ref, and the H-ELSTR+rc.  Both are chosen after the runs, by their median on the same seeds, which favors them.  ILC: of the commissionings of classical ILC in the condition, the one with the lowest median error.  ELSTR vs.\ ILC is the comparison without a learning layer.  The difference between it and E/H+ref/rc vs.\ ILC is what the learning layers contribute against classical ILC.  That difference also includes the hybrid start of the H-ELSTR and the choice of the best member after the runs.}
\label{tab:pB_summary}
\setlength{\tabcolsep}{2.6pt}
\begin{tabular}{@{}lrrrrrrrrrrrrr@{}}
\toprule
 & & \multicolumn{2}{c}{E+ref vs.\ ELSTR} & \multicolumn{2}{c}{E+rc vs.\ ELSTR} & \multicolumn{2}{c}{E+ref vs.\ LSTR} & \multicolumn{2}{c}{E/H+ref/rc vs.\ L/E/H} & \multicolumn{2}{c}{ELSTR vs.\ ILC} & \multicolumn{2}{c}{E/H+ref/rc vs.\ ILC} \\
\cmidrule(lr){3-4}\cmidrule(lr){5-6}\cmidrule(lr){7-8}\cmidrule(lr){9-10}\cmidrule(lr){11-12}\cmidrule(lr){13-14}
Group & Cond. & W/L/T & ratio & W/L/T & ratio & W/L/T & ratio & W/L/T & ratio & W/L/T & ratio & W/L/T & ratio \\
\midrule
Nominal task & 16 & 12/0/4 & 0.87 & 8/3/5 & 0.99 & 9/6/1 & 0.89 & 10/6/0 & 0.94 & 12/3/1 & 0.69 & 13/3/0 & 0.48 \\
Changing trips & 14 & 9/1/4 & 0.95 & 3/3/8 & 0.9997 & 8/4/2 & 0.89 & 7/5/2 & 0.96 & 13/0/1 & 0.52 & 14/0/0 & 0.46 \\
Task families & 8 & 5/1/2 & 0.97 & 2/2/4 & 0.996 & 4/3/1 & 0.81 & 4/4/0 & 0.99 & 7/0/1 & 0.54 & 8/0/0 & 0.47 \\
Changing payload & 8 & 4/1/3 & 0.92 & 2/1/5 & 0.996 & 4/2/2 & 1.01 & 4/2/2 & 0.98 & 8/0/0 & 0.34 & 8/0/0 & 0.24 \\
Drifting friction & 8 & 4/1/3 & 0.86 & 3/0/5 & 0.98 & 4/2/2 & 0.72 & 4/2/2 & 0.89 & 8/0/0 & 0.27 & 8/0/0 & 0.18 \\
Changing tempo & 8 & 2/2/4 & 1.002 & 0/2/6 & 1.01 & 1/4/3 & 1.07 & 3/4/1 & 1.09 & 8/0/0 & 0.17 & 8/0/0 & 0.13 \\
Size of the change & 6 & 4/0/2 & 0.81 & 3/0/3 & 0.79 & 3/3/0 & 0.90 & 3/3/0 & 0.88 & 3/3/0 & 1.83 & 3/3/0 & 1.31 \\
Muscle joint, trips & 2 & 1/0/1 & 0.78 & 1/0/1 & 0.79 & 1/1/0 & 0.87 & 1/1/0 & 0.84 & 1/1/0 & 2.57 & 1/1/0 & 1.47 \\
\midrule
All & 70 & 41/6/23 & 0.95 & 22/11/37 & 0.999 & 34/25/11 & 0.89 & 36/27/7 & 0.96 & 60/7/3 & 0.42 & 63/7/0 & 0.33 \\
\bottomrule
\end{tabular}
\end{table*}
\space
\begin{table*}[t]\centering\footnotesize
\caption{The nominal tasks, repeated exactly: position error (mrad) of the LSTR and of the ELSTR alone, with the learned reference offset (E+ref), and with the correction from its residual (E+rc).  The table also lists the H-ELSTR with either (H+ref, H+rc) and the strongest classical ILC of the row.  S, T, and G: a velocity differenced from the encoder, a velocity sensor, and gyros.  N0 and N1: the noise levels of the idealized six-link chains.  Every controller of a row runs to the same number of repetitions $R_f$ (Appendix~\ref{app:setup}).  Its error is the median over the seeds of the mean of its final 5\% of them, against the true position.  The smallest of these medians in a row is in bold, at the printed precision, so ties at that precision are all bold.  The ratios compare the seeds in pairs instead, so where two errors are close, a bold error may still have a paired ratio above 1.  ref/E and rc/E compare the ELSTR+ref and the ELSTR+rc with the ELSTR alone, and ref/L the ELSTR+ref with the LSTR.  ref/ILC and rc/ILC compare the two with the strongest classical ILC of the row.  That ILC is the one commissioned on the identically repeated task, the one commissioned on the varying task itself, or the bank of one ILC per variant, whichever has the smallest error.  A ratio X/Y is the median over the seeds of the per-seed ratio of the error of X to that of Y on the same seed.  Below 1, X tracked better (0.50 is half the error).  A ratio is printed with more digits where two would round to 1.00.  An asterisk marks it where the paired signed-rank test on the per-seed errors finds the difference significant ($p < 0.05$) after Holm's correction over the conditions of its test set (Appendix~\ref{app:setup}).  The rows have 50 seeds on the repeated tasks of the six-link chains, the Pelican, the PUMA 560, and the muscle joint, and 20 elsewhere.  The power of the test thus differs between the rows of a test set.}
\label{tab:pB_rep}
\setlength{\tabcolsep}{4pt}
\begin{tabular}{@{}lrrrrrrrrrrrr@{}}
\toprule
& \multicolumn{7}{c}{Position error (mrad)} & \multicolumn{5}{c}{Ratios} \\
\cmidrule(lr){2-8}\cmidrule(lr){9-13}
Condition & LSTR & ELSTR & E+ref & H+ref & E+rc & H+rc & ILC & ref/E & rc/E & ref/L & ref/ILC & rc/ILC \\
\midrule
\multicolumn{13}{@{}l}{\it Six-link chains, Pelican, PUMA 560, Delta} \\
Six-link N0 & 45.3 & 44.0 & 24.2 & 25.7 & \textbf{23.3} & 24.0 & 42.8 & 0.59$^{*}$ & 0.54$^{*}$ & 0.55$^{*}$ & 0.56$^{*}$ & 0.53$^{*}$ \\
Six-link N1 & 54.7 & 57.2 & 35.5 & \textbf{29.1} & 38.4 & 33.0 & 69.2 & 0.63 & 0.71 & 0.69 & 0.51$^{*}$ & 0.57 \\
Six-link abs. N0 & \textbf{2.40} & 3.21 & 2.90 & 2.85 & 3.02 & 3.17 & 19.8 & 0.90$^{*}$ & 0.95$^{*}$ & 1.18$^{*}$ & 0.15$^{*}$ & 0.16$^{*}$ \\
Six-link abs. N1 & 8.18 & 9.30 & \textbf{7.75} & \textbf{7.75} & 7.92 & 8.02 & 24.2 & 0.84$^{*}$ & 0.86$^{*}$ & 0.94$^{*}$ & 0.32$^{*}$ & 0.33$^{*}$ \\
Pelican S0 & 0.115 & \textbf{0.048} & \textbf{0.048} & \textbf{0.048} & \textbf{0.048} & 0.049 & 1.03 & 0.996 & 1.002 & 0.41$^{*}$ & 0.047$^{*}$ & 0.047$^{*}$ \\
Pelican T0 & \textbf{0.089} & 0.097 & 0.093 & 0.093 & 0.094 & 0.093 & 0.133 & 0.97$^{*}$ & 0.97$^{*}$ & 1.05$^{*}$ & 0.71$^{*}$ & 0.71$^{*}$ \\
PUMA 560 S0 & 0.111 & 0.121 & 0.061 & \textbf{0.060} & 0.072 & 0.072 & 0.617 & 0.51$^{*}$ & 0.60$^{*}$ & 0.55$^{*}$ & 0.099$^{*}$ & 0.12$^{*}$ \\
PUMA 560 T0 & \textbf{0.058} & 0.065 & 0.064 & 0.064 & 0.064 & 0.064 & 0.117 & 0.99$^{*}$ & 0.99$^{*}$ & 1.11$^{*}$ & 0.55$^{*}$ & 0.55$^{*}$ \\
Delta S0 & 0.093 & 0.097 & \textbf{0.017} & \textbf{0.017} & 0.098 & 0.098 & 0.226 & 0.18$^{*}$ & 1.02$^{*}$ & 0.18$^{*}$ & 0.075$^{*}$ & 0.43$^{*}$ \\
Delta T0 & \textbf{0.013} & 0.016 & 0.016 & 0.016 & 0.016 & 0.016 & 0.017 & 1.0002 & 1.0001 & 1.19$^{*}$ & 0.92$^{*}$ & 0.92$^{*}$ \\
\multicolumn{13}{@{}l}{\it Pelican and PUMA 560 with gyros, Delta at 2 ms} \\
Pelican G0 & 0.058 & 0.059 & \textbf{0.054} & 0.055 & 0.058 & 0.058 & 0.084 & 0.92$^{*}$ & 0.98$^{*}$ & 0.94$^{*}$ & 0.65$^{*}$ & 0.70$^{*}$ \\
PUMA 560 G0 & 0.039 & 0.039 & \textbf{0.033} & \textbf{0.033} & 0.039 & 0.039 & 0.122 & 0.84$^{*}$ & 1.003$^{*}$ & 0.84$^{*}$ & 0.26$^{*}$ & 0.32$^{*}$ \\
Delta 2 ms S0 & 0.362 & 0.354 & \textbf{0.064} & 0.065 & 0.392 & 0.384 & 0.525 & 0.18$^{*}$ & 1.11$^{*}$ & 0.17$^{*}$ & 0.12$^{*}$ & 0.74$^{*}$ \\
Delta 2 ms T0 & \textbf{0.037} & 0.044 & 0.044 & 0.043 & 0.043 & 0.044 & 0.042 & 0.9997 & 0.9998 & 1.17$^{*}$ & 1.04$^{*}$ & 1.04$^{*}$ \\
\multicolumn{13}{@{}l}{\it Muscle joint} \\
Muscle S0 & 6.26 & 6.93 & 3.88 & 3.98 & 3.71 & 3.71 & \textbf{0.936} & 0.56$^{*}$ & 0.53$^{*}$ & 0.61$^{*}$ & 4.07$^{*}$ & 3.99$^{*}$ \\
Muscle T0 & 0.277 & 0.307 & 0.299 & 0.299 & 0.302 & 0.301 & \textbf{0.218} & 0.98$^{*}$ & 1.001 & 1.07$^{*}$ & 1.35$^{*}$ & 1.37$^{*}$ \\
\bottomrule
\end{tabular}
\end{table*}
\space
\begin{table*}[t]\centering\footnotesize
\caption{The changing trips and the task families: position error (mrad) and ratios, as in Table~\ref{tab:pB_rep}.  On the changing trips the reference is scaled and moved from trip to trip, and in a task family every trip is one of four variants of one motion.}
\label{tab:pB_trips}
\setlength{\tabcolsep}{4pt}
\begin{tabular}{@{}lrrrrrrrrrrrr@{}}
\toprule
& \multicolumn{7}{c}{Position error (mrad)} & \multicolumn{5}{c}{Ratios} \\
\cmidrule(lr){2-8}\cmidrule(lr){9-13}
Condition & LSTR & ELSTR & E+ref & H+ref & E+rc & H+rc & ILC & ref/E & rc/E & ref/L & ref/ILC & rc/ILC \\
\midrule
\multicolumn{13}{@{}l}{\it Changing trips} \\
Six-link N0 & 44.4 & 44.5 & 32.6 & 33.8 & \textbf{29.8} & 30.6 & 43.7 & 0.76$^{*}$ & 0.71$^{*}$ & 0.71$^{*}$ & 0.72$^{*}$ & 0.68$^{*}$ \\
Six-link N1 & 54.0 & 54.7 & 38.4 & 38.3 & 39.4 & \textbf{34.9} & 67.9 & 0.69$^{*}$ & 0.70 & 0.73$^{*}$ & 0.56$^{*}$ & 0.57$^{*}$ \\
Six-link abs. N0 & 4.34 & 4.07 & 3.96 & \textbf{3.91} & 4.26 & 4.16 & 23.2 & 0.96 & 1.04 & 0.91$^{*}$ & 0.17$^{*}$ & 0.19$^{*}$ \\
Six-link abs. N1 & 19.9 & 18.8 & \textbf{17.2} & 17.4 & 19.0 & 18.7 & 23.7 & 0.95$^{*}$ & 1.05 & 0.92 & 0.74$^{*}$ & 0.81$^{*}$ \\
Pelican S0 & 0.297 & \textbf{0.119} & 0.123 & 0.126 & 0.124 & 0.124 & 0.945 & 1.03$^{*}$ & 1.03$^{*}$ & 0.42$^{*}$ & 0.13$^{*}$ & 0.13$^{*}$ \\
Pelican T0 & \textbf{0.098} & 0.111 & 0.110 & 0.110 & 0.109 & 0.109 & 0.132 & 0.99 & 0.99$^{*}$ & 1.11$^{*}$ & 0.83$^{*}$ & 0.83$^{*}$ \\
Pelican G0 & \textbf{0.063} & 0.067 & \textbf{0.063} & \textbf{0.063} & 0.065 & 0.065 & 0.083 & 0.95$^{*}$ & 0.99 & 1.02 & 0.75$^{*}$ & 0.78$^{*}$ \\
PUMA 560 S0 & 0.106 & 0.133 & \textbf{0.074} & 0.075 & 0.091 & 0.091 & 0.653 & 0.57$^{*}$ & 0.71$^{*}$ & 0.68$^{*}$ & 0.11$^{*}$ & 0.14$^{*}$ \\
PUMA 560 T0 & \textbf{0.062} & 0.068 & 0.067 & 0.067 & 0.068 & 0.068 & 0.167 & 0.997 & 0.999 & 1.10$^{*}$ & 0.40$^{*}$ & 0.41$^{*}$ \\
PUMA 560 G0 & 0.043 & 0.043 & \textbf{0.037} & \textbf{0.037} & 0.044 & 0.044 & 0.179 & 0.85$^{*}$ & 1.02 & 0.87$^{*}$ & 0.21$^{*}$ & 0.24$^{*}$ \\
Delta S0 & 0.088 & 0.089 & 0.024 & \textbf{0.023} & 0.091 & 0.091 & 0.342 & 0.26$^{*}$ & 1.02$^{*}$ & 0.27$^{*}$ & 0.068$^{*}$ & 0.26$^{*}$ \\
Delta T0 & \textbf{0.014} & 0.016 & 0.016 & 0.016 & 0.016 & 0.016 & 0.026 & 1.0001 & 0.9996 & 1.20$^{*}$ & 0.61$^{*}$ & 0.61$^{*}$ \\
Delta 2 ms S0 & 0.337 & 0.328 & \textbf{0.083} & \textbf{0.083} & 0.357 & 0.354 & 0.631 & 0.25$^{*}$ & 1.09$^{*}$ & 0.25$^{*}$ & 0.13$^{*}$ & 0.57$^{*}$ \\
Delta 2 ms T0 & \textbf{0.038} & 0.045 & 0.045 & 0.045 & 0.045 & 0.045 & 0.084 & 0.9995$^{*}$ & 0.9997 & 1.18$^{*}$ & 0.52$^{*}$ & 0.52$^{*}$ \\
\multicolumn{13}{@{}l}{\it Task families} \\
Six-link N1 & 59.0 & 62.6 & 41.6 & \textbf{39.2} & 48.9 & 41.9 & 71.4 & 0.69 & 0.84 & 0.73 & 0.55$^{*}$ & 0.70 \\
Six-link abs. N1 & 12.7 & 11.9 & \textbf{11.2} & 11.3 & 12.0 & 12.0 & 13.8 & 0.95$^{*}$ & 1.004 & 0.88$^{*}$ & 0.80$^{*}$ & 0.83$^{*}$ \\
Pelican S0 & 0.302 & \textbf{0.097} & 0.102 & 0.101 & 0.099 & 0.098 & 0.911 & 1.07$^{*}$ & 1.02$^{*}$ & 0.34$^{*}$ & 0.11$^{*}$ & 0.11$^{*}$ \\
Pelican T0 & \textbf{0.091} & 0.102 & 0.101 & 0.101 & 0.10 & 0.10 & 0.145 & 0.98$^{*}$ & 0.97$^{*}$ & 1.08$^{*}$ & 0.67$^{*}$ & 0.66$^{*}$ \\
PUMA 560 S0 & 0.114 & 0.119 & 0.069 & \textbf{0.068} & 0.069 & \textbf{0.068} & 0.653 & 0.57$^{*}$ & 0.58$^{*}$ & 0.60$^{*}$ & 0.10$^{*}$ & 0.11$^{*}$ \\
PUMA 560 T0 & \textbf{0.061} & 0.066 & 0.065 & 0.066 & 0.065 & 0.066 & 0.168 & 0.99$^{*}$ & 0.99 & 1.08$^{*}$ & 0.39$^{*}$ & 0.39$^{*}$ \\
Delta S0 & 0.085 & 0.087 & \textbf{0.020} & \textbf{0.020} & 0.088 & 0.088 & 0.215 & 0.23$^{*}$ & 1.01$^{*}$ & 0.24$^{*}$ & 0.095$^{*}$ & 0.41$^{*}$ \\
Delta T0 & \textbf{0.013} & 0.016 & 0.016 & 0.016 & 0.016 & 0.016 & 0.017 & 1.0001 & 1.001 & 1.19$^{*}$ & 0.91$^{*}$ & 0.91$^{*}$ \\
\bottomrule
\end{tabular}
\end{table*}
\space
\begin{table*}[t]\centering\footnotesize
\caption{The changing payload and the drifting friction: position error (mrad) and ratios, as in Table~\ref{tab:pB_rep}.  The payload changes from trip to trip, and the friction drifts slowly across the trips, and no controller is told of either.}
\label{tab:pB_paydrift}
\setlength{\tabcolsep}{4pt}
\begin{tabular}{@{}lrrrrrrrrrrrr@{}}
\toprule
& \multicolumn{7}{c}{Position error (mrad)} & \multicolumn{5}{c}{Ratios} \\
\cmidrule(lr){2-8}\cmidrule(lr){9-13}
Condition & LSTR & ELSTR & E+ref & H+ref & E+rc & H+rc & ILC & ref/E & rc/E & ref/L & ref/ILC & rc/ILC \\
\midrule
\multicolumn{13}{@{}l}{\it Changing payload} \\
Six-link N1 & 51.5 & 55.1 & \textbf{27.6} & 27.7 & 36.5 & 31.5 & 68.0 & 0.52$^{*}$ & 0.66 & 0.58$^{*}$ & 0.39$^{*}$ & 0.51 \\
Six-link abs. N1 & 8.17 & 9.37 & 7.72 & \textbf{7.63} & 8.06 & 7.95 & 22.9 & 0.84$^{*}$ & 0.87$^{*}$ & 0.96$^{*}$ & 0.35$^{*}$ & 0.35$^{*}$ \\
Pelican S0 & \textbf{0.360} & 0.478 & 0.522 & 0.496 & 0.479 & 0.486 & 1.53 & 1.09 & 1.04 & 1.11 & 0.30$^{*}$ & 0.27$^{*}$ \\
Pelican T0 & \textbf{0.203} & 0.209 & 0.225 & 0.233 & 0.214 & 0.216 & 1.24 & 1.04$^{*}$ & 1.01 & 1.06 & 0.22$^{*}$ & 0.21$^{*}$ \\
PUMA 560 S0 & 0.114 & 0.143 & \textbf{0.095} & \textbf{0.095} & 0.102 & 0.102 & 2.92 & 0.67$^{*}$ & 0.72$^{*}$ & 0.84$^{*}$ & 0.033$^{*}$ & 0.034$^{*}$ \\
PUMA 560 T0 & \textbf{0.067} & 0.077 & 0.077 & 0.077 & 0.079 & 0.080 & 3.06 & 0.999 & 1.02$^{*}$ & 1.14$^{*}$ & 0.025$^{*}$ & 0.025$^{*}$ \\
Delta S0 & 0.099 & 0.103 & 0.020 & \textbf{0.019} & 0.103 & 0.103 & 0.246 & 0.19$^{*}$ & 0.99 & 0.20$^{*}$ & 0.080$^{*}$ & 0.42$^{*}$ \\
Delta T0 & \textbf{0.013} & 0.016 & 0.016 & 0.016 & 0.016 & 0.016 & 0.018 & 1.0004 & 1.0004 & 1.19$^{*}$ & 0.87$^{*}$ & 0.87$^{*}$ \\
\multicolumn{13}{@{}l}{\it Drifting friction} \\
Six-link N1 & 51.1 & 56.0 & 44.2 & 32.4 & 43.1 & \textbf{29.6} & 65.6 & 0.70 & 0.81 & 0.77 & 0.64 & 0.68 \\
Six-link abs. N1 & 14.4 & 12.5 & 9.29 & \textbf{9.23} & 9.67 & 9.56 & 39.3 & 0.76$^{*}$ & 0.78$^{*}$ & 0.67$^{*}$ & 0.24$^{*}$ & 0.25$^{*}$ \\
Pelican S0 & 0.665 & \textbf{0.164} & 0.177 & 0.176 & 0.171 & 0.171 & 1.17 & 1.05$^{*}$ & 1.03 & 0.24$^{*}$ & 0.15$^{*}$ & 0.15$^{*}$ \\
Pelican T0 & \textbf{0.095} & 0.112 & 0.107 & 0.107 & 0.110 & 0.109 & 0.522 & 0.96$^{*}$ & 0.98$^{*}$ & 1.13$^{*}$ & 0.21$^{*}$ & 0.21$^{*}$ \\
PUMA 560 S0 & 0.134 & 0.127 & \textbf{0.072} & 0.074 & 0.082 & 0.081 & 1.47 & 0.61$^{*}$ & 0.65$^{*}$ & 0.54$^{*}$ & 0.050$^{*}$ & 0.055$^{*}$ \\
PUMA 560 T0 & 0.071 & \textbf{0.069} & \textbf{0.069} & \textbf{0.069} & 0.070 & \textbf{0.069} & 1.03 & 0.99 & 1.01 & 0.97 & 0.066$^{*}$ & 0.066$^{*}$ \\
Delta S0 & 0.110 & 0.102 & \textbf{0.019} & \textbf{0.019} & 0.101 & 0.101 & 0.249 & 0.19$^{*}$ & 0.99 & 0.17$^{*}$ & 0.076$^{*}$ & 0.41$^{*}$ \\
Delta T0 & \textbf{0.014} & 0.016 & 0.016 & 0.016 & 0.016 & 0.016 & 0.018 & 1.0002 & 1.0004 & 1.12$^{*}$ & 0.87$^{*}$ & 0.87$^{*}$ \\
\bottomrule
\end{tabular}
\end{table*}
\space
\begin{table*}[t]\centering\footnotesize
\caption{The changing tempo, the size of the change, and the muscle joint under changing trips: position error (mrad) and ratios, as in Table~\ref{tab:pB_rep}.  Under the tempo the robot runs the same path at a speed that changes along it from trip to trip.  The size of the change concerns the changing trips of the Delta robot at 2 ms with a velocity sensor and of the muscle joint.  It sets their change to 5, 10, and 40\%, instead of the 20\% of the other tables.}
\label{tab:pB_tempo}
\setlength{\tabcolsep}{4pt}
\begin{tabular}{@{}lrrrrrrrrrrrr@{}}
\toprule
& \multicolumn{7}{c}{Position error (mrad)} & \multicolumn{5}{c}{Ratios} \\
\cmidrule(lr){2-8}\cmidrule(lr){9-13}
Condition & LSTR & ELSTR & E+ref & H+ref & E+rc & H+rc & ILC & ref/E & rc/E & ref/L & ref/ILC & rc/ILC \\
\midrule
\multicolumn{13}{@{}l}{\it Changing tempo} \\
Six-link N1 & 51.9 & 48.9 & 42.6 & \textbf{32.9} & 40.6 & 36.5 & 72.1 & 0.83 & 0.80 & 0.76 & 0.59$^{*}$ & 0.55 \\
Six-link abs. N1 & 15.7 & 14.8 & 12.6 & \textbf{12.3} & 14.9 & 13.8 & 150 & 0.89$^{*}$ & 0.97 & 0.80 & 0.097$^{*}$ & 0.11$^{*}$ \\
Pelican S0 & 0.500 & 0.460 & 0.455 & 0.482 & 0.471 & \textbf{0.448} & 1.94 & 1.09$^{*}$ & 1.02 & 0.95 & 0.26$^{*}$ & 0.24$^{*}$ \\
Pelican T0 & \textbf{0.104} & 0.121 & 0.121 & 0.122 & 0.120 & 0.120 & 1.62 & 1.003 & 0.99 & 1.19$^{*}$ & 0.077$^{*}$ & 0.082$^{*}$ \\
PUMA 560 S0 & \textbf{0.375} & 0.451 & 0.523 & 0.489 & 0.415 & 0.390 & 5.27 & 1.04 & 1.02 & 1.32$^{*}$ & 0.095$^{*}$ & 0.084$^{*}$ \\
PUMA 560 T0 & 0.373 & \textbf{0.355} & 0.410 & 0.413 & 0.508 & 0.536 & 2.80 & 1.39$^{*}$ & 1.58$^{*}$ & 1.49$^{*}$ & 0.16$^{*}$ & 0.18$^{*}$ \\
Delta S0 & 0.096 & 0.098 & \textbf{0.049} & \textbf{0.049} & 0.101 & 0.101 & 0.433 & 0.49$^{*}$ & 1.03$^{*}$ & 0.50$^{*}$ & 0.10$^{*}$ & 0.23$^{*}$ \\
Delta T0 & \textbf{0.013} & 0.016 & 0.016 & 0.016 & 0.016 & 0.016 & 0.026 & 1.0005 & 1.0001 & 1.19$^{*}$ & 0.65$^{*}$ & 0.65$^{*}$ \\
\multicolumn{13}{@{}l}{\it Size of the change} \\
Delta 2 ms T0, 5\% & \textbf{0.037} & 0.044 & 0.044 & 0.044 & 0.044 & 0.044 & 0.047 & 0.9997$^{*}$ & 0.9996 & 1.17$^{*}$ & 0.92$^{*}$ & 0.92$^{*}$ \\
Delta 2 ms T0, 10\% & \textbf{0.038} & 0.044 & 0.044 & 0.044 & 0.044 & 0.044 & 0.059 & 0.9997 & 0.9997 & 1.17$^{*}$ & 0.73$^{*}$ & 0.73$^{*}$ \\
Delta 2 ms T0, 40\% & \textbf{0.039} & 0.046 & 0.046 & 0.046 & 0.046 & 0.046 & 0.141 & 0.9998 & 0.9996 & 1.19$^{*}$ & 0.32$^{*}$ & 0.33$^{*}$ \\
Muscle S0, 5\% & 6.20 & 6.83 & 3.78 & 3.87 & 3.76 & 3.81 & \textbf{0.967} & 0.55$^{*}$ & 0.54$^{*}$ & 0.61$^{*}$ & 3.99$^{*}$ & 3.83$^{*}$ \\
Muscle S0, 10\% & 6.27 & 6.67 & 3.95 & 3.91 & 3.57 & 3.78 & \textbf{1.07} & 0.60$^{*}$ & 0.54$^{*}$ & 0.63$^{*}$ & 3.73$^{*}$ & 3.37$^{*}$ \\
Muscle S0, 40\% & 5.90 & 6.11 & 3.66 & 3.67 & 3.49 & 3.59 & \textbf{2.26} & 0.62$^{*}$ & 0.59$^{*}$ & 0.62$^{*}$ & 1.68$^{*}$ & 1.69$^{*}$ \\
\multicolumn{13}{@{}l}{\it Muscle joint, changing trips} \\
Muscle S0 & 6.15 & 6.75 & 3.80 & 3.85 & 3.71 & 3.60 & \textbf{1.38} & 0.57$^{*}$ & 0.56$^{*}$ & 0.64$^{*}$ & 2.73$^{*}$ & 2.69$^{*}$ \\
Muscle T0 & \textbf{0.287} & 0.316 & 0.318 & 0.318 & 0.325 & 0.326 & 1.06 & 1.002 & 1.02 & 1.10$^{*}$ & 0.30$^{*}$ & 0.31$^{*}$ \\
\bottomrule
\end{tabular}
\end{table*}
\space
\begin{table*}[t]\centering\footnotesize
\caption{The further members by group, run after the others with the gains of the ELSTR+ref and the ELSTR+rc of each condition.  They are the LSTR with the learned reference offset (L+ref), the warm STR with the same offset (W+ref), and the LSTR with the correction (L+rc).  The warm STR is the STR that carries its model from trip to trip.  W/L/T and the ratios as in Table~\ref{tab:pB_summary}, with Holm\textquotesingle s correction over the conditions of each test set.  The warm STR itself ran only on the 48 conditions of~\cite{r-m:beigi-2026-2}, so W+ref vs.\ warm has fewer conditions.  ILC: the strongest classical ILC of the condition.}
\label{tab:pB_members}
\setlength{\tabcolsep}{3pt}
\begin{tabular}{@{}lrrrrrrrrrrrrr@{}}
\toprule
 & & \multicolumn{2}{c}{L+ref vs.\ LSTR} & \multicolumn{2}{c}{L+rc vs.\ LSTR} & \multicolumn{2}{c}{L+ref vs.\ E+ref} & \multicolumn{2}{c}{L+ref vs.\ ILC} & \multicolumn{2}{c}{W+ref vs.\ warm} & \multicolumn{2}{c}{W+ref vs.\ E+ref} \\
\cmidrule(lr){3-4}\cmidrule(lr){5-6}\cmidrule(lr){7-8}\cmidrule(lr){9-10}\cmidrule(lr){11-12}\cmidrule(lr){13-14}
Group & Cond. & W/L/T & ratio & W/L/T & ratio & W/L/T & ratio & W/L/T & ratio & W/L/T & ratio & W/L/T & ratio \\
\midrule
Nominal task & 16 & 14/0/2 & 0.86 & 7/5/4 & 0.98 & 13/2/1 & 0.92 & 13/2/1 & 0.51 & 8/1/1 & 0.82 & 2/14/0 & 1.41 \\
Changing trips & 14 & 6/0/8 & 0.89 & 1/4/9 & 1.004 & 7/2/5 & 0.93 & 13/0/1 & 0.40 & 11/2/1 & 0.86 & 2/9/3 & 1.14 \\
Task families & 8 & 6/0/2 & 0.91 & 2/2/4 & 0.9998 & 4/4/0 & 0.99 & 7/0/1 & 0.48 & 6/0/2 & 0.82 & 1/7/0 & 1.46 \\
Changing payload & 8 & 3/0/5 & 0.93 & 1/1/6 & 0.99 & 4/0/4 & 0.93 & 7/0/1 & 0.21 & 6/1/1 & 0.82 & 3/3/2 & 1.05 \\
Drifting friction & 8 & 6/0/2 & 0.74 & 7/0/1 & 0.94 & 4/3/1 & 0.96 & 7/0/1 & 0.22 & 6/1/1 & 0.83 & 0/7/1 & 1.84 \\
Changing tempo & 8 & 4/1/3 & 0.95 & 2/3/3 & 0.99 & 4/0/4 & 0.94 & 7/0/1 & 0.12 & -- & -- & 1/3/4 & 1.18 \\
Size of the change & 6 & 3/0/3 & 0.79 & 3/1/2 & 0.78 & 6/0/0 & 0.87 & 3/3/0 & 1.14 & -- & -- & 2/0/4 & 0.95 \\
Muscle joint, trips & 2 & 2/0/0 & 0.77 & 1/0/1 & 0.79 & 2/0/0 & 0.91 & 1/1/0 & 1.39 & -- & -- & 0/1/1 & 1.04 \\
\midrule
All & 70 & 44/1/25 & 0.90 & 24/16/30 & 0.99 & 44/11/15 & 0.92 & 58/6/6 & 0.32 & 37/5/6 & 0.84 & 11/44/15 & 1.20 \\
\bottomrule
\end{tabular}
\end{table*}
\space

{\it Controllers:} Table~\ref{tab:pB_designators} lists every controller of the results, with its designator and its components.  %

Figures~\ref{fig:curves_rep} and~\ref{fig:curves_vary} show the learning of the layers on a selection of the conditions.  Table~\ref{tab:pB_summary} counts every condition by group, and Tables~\ref{tab:pB_rep} to~\ref{tab:pB_tempo} list the conditions themselves.  Appendix~\ref{app:setup} provides the median error of every member in every condition (Tables~\ref{tab:pB_allmed_a} and~\ref{tab:pB_allmed_b}) and the first repetitions of every condition whose task changes (Table~\ref{tab:pB_trans}).

{\it The tasks repeated exactly:} The ELSTR+ref tracked better than the ELSTR alone in 12 of the 16 repeated tasks and worse in none, by a median ratio of 0.87.  %
Its error fell furthest below that of the ELSTR where the velocity is differenced or the chain is idealized.  It fell to 0.18 of that error on the Delta robot with differenced velocities at both sample periods.  It fell to 0.51 on the PUMA 560, 0.56 on the muscle joint, and 0.59 on the serial six-link chain at N0 (Table~\ref{tab:pB_rep}).  %
With a velocity sensor or gyros the ELSTR+ref tracked at most 16\% better on these tasks.  On the Pelican with differenced velocities it tracked no better than the ELSTR alone, since the ELSTR\textquotesingle s own law had already removed the sampling term there (Section~\ref{sec:repeat}).  %
The ELSTR+rc tracked better than the ELSTR alone in 8 of the 16 repeated tasks and worse in 3.  Its largest gains were on the muscle joint, the serial six-link chain at N0, and the PUMA 560 with differenced velocities, at 0.53, 0.54, and 0.60 of the error of the ELSTR.  It tracked worse on the Delta robot with differenced velocities, by 2\% at 1 ms and 11\% at 2 ms, and on the PUMA 560 with gyros, by 0.3\%.  %
A count by the smallest median among the controllers run first describes the tables and is not a test.  By that count the LSTR had the smallest error in 5 of the 16, and the members with a learning layer in 9 (Table~\ref{tab:pB_allmed_a}).  The LSTR has no lag along the trajectory.  It had the smallest error with a velocity sensor on the Pelican, the PUMA 560, and the Delta robot at both sample periods, and on the absolute six-link chain at N0.  %
Classical ILC had the smallest error on the muscle joint with both kinds of sensing.  With differenced velocities its error was a quarter of that of the ELSTR+ref, and with a velocity sensor the ELSTR+ref had 1.35 times its error.  Classical ILC also tracked better than the ELSTR+ref, by 4\%, on the Delta robot at 2 ms with a velocity sensor, where the LSTR had the smallest error.  %

{\it Changing trips and task families:} On the changing trips and the task families the ELSTR+ref still tracked better than the ELSTR alone in 14 of the 22 conditions and worse in 2.  The margin was smaller than on the repeated tasks, with the median ratios 0.95 on the changing trips and 0.97 in the task families, against 0.87 on the repeated tasks (Tables~\ref{tab:pB_rep} and~\ref{tab:pB_trips}).  %
Where it removed much on the repeated task it removed much here too.  It left 0.25 of the error of the ELSTR on the Delta robot at 2 ms with differenced velocities, 0.26 at 1 ms, and 0.57 on the PUMA 560.  The repeatable part of the error of these setups is thus mostly the part common to all trips.  %
The two conditions where it tracked worse are on the Pelican with differenced velocities, by 3\% and 7\%.  %
The best of the ELSTR and the H-ELSTR with a learning layer tracked better than the strongest classical ILC in all 22.  %

{\it Changing payload and drifting friction:} Under the payload and the drift the ELSTR+ref tracked better than the ELSTR alone in 8 of the 16 conditions and worse in 2, with the median ratios 0.92 and 0.86.  It again gained most where the velocity is differenced, at 0.19 of the error of the ELSTR on the Delta robot and 0.67 and 0.61 on the PUMA 560 (Table~\ref{tab:pB_paydrift}).  %
The drift is correlated from trip to trip, the kind of change that Section~\ref{sec:trips} expects the learning layers to follow.  On the serial six-link chain the H-ELSTR with the correction had the smallest error of all, 29.6 mrad against 56.0 for the ELSTR alone.  %
The best of the ELSTR and the H-ELSTR with a learning layer tracked better than the strongest classical ILC in all 16.  %

{\it A changing tempo:} The tempo moves every feature of the motion along the trajectory from trip to trip.  Few features therefore fall at the same sample in two trips, and Section~\ref{sec:trips} expects the learning layers to gain least here.  E/H+ref/rc tracked better than L/E/H in 3 of the 8 conditions and worse in 4, with the median ratio 1.09.  This is the only group in which the best member with a learning layer tracked worse more often than better (Table~\ref{tab:pB_summary}).  %
On the PUMA 560 with a velocity sensor, the ELSTR+ref left 0.410 mrad and the ELSTR+rc 0.508 mrad, against 0.355 mrad for the ELSTR alone, ratios of 1.39 and 1.58.  In Figure~\ref{fig:curves_vary}, the medians at every repetition of the ELSTR+ref and the ELSTR+rc lie about three times above those of the ELSTR.  The figure and the table differ because the ELSTR had isolated large repetitions near the end.  The median over the seeds of its mean over the final three repetitions was 0.355 mrad.  It is about twice that over repetitions 51 to 57 and five times the 0.07 mrad of its median at every repetition, a larger rise than those of the members with a learning layer.  On the Delta robot with differenced velocities, the ELSTR+ref still had half the error of the ELSTR, 0.049 mrad, since its sampling term repeats at every tempo (Table~\ref{tab:pB_tempo}).  %
On the Pelican with differenced velocities, the ratio of the ELSTR+ref to the ELSTR was 1.09 and significant.  Yet the median of its errors over the seeds, 0.455 mrad, lay below that of the ELSTR, 0.460 mrad.  The ELSTR+ref had the higher error on 17 of the 20 seeds, and the two medians fall on different seeds, so the paired ratio is the measure of the comparison.  %
Classical ILC, which learns the command itself, was beaten by the best of the ELSTR and the H-ELSTR with a learning layer in all 8, by a median ratio of 0.13.  %

{\it The size of the change and the muscle joint:} On the Delta robot at 2 ms with a velocity sensor, the ELSTR+ref and the ELSTR+rc were within 0.1\% of the error of the ELSTR at every size of the change.  The test still found that difference significant for the ELSTR+ref at 5\%.  The LSTR had the smallest error there, while classical ILC fell behind as the change grew.  The error of the ELSTR+ref fell from 0.92 of that of classical ILC at 5\% to 0.32 at 40\%.  %
On the muscle joint with differenced velocities the ratio of the ELSTR+ref to the ELSTR was between 0.55 and 0.62 at every size.  Classical ILC, however, had a lower error than the ELSTR+ref there, by a factor that fell from 4.0 at 5\% to 1.7 at 40\%.  From 5\% to 40\% the error of the ELSTR alone rose from 0.044 to 0.046~mrad on the Delta robot and fell from 6.83 to 6.11~mrad on the muscle joint.  Over the same range that of classical ILC rose from 0.047 to 0.141~mrad on the Delta robot.  These changes are consistent with the conjecture of Section~\ref{sec:floor}.  %
The best of the ELSTR and the H-ELSTR with a learning layer tracked worse than the strongest classical ILC in seven conditions and better in the other 63.  The seven are the three sizes of the change on the muscle joint and four others.  Two are the changing trips and the repeated task of the muscle joint with differenced velocities.  The other two are the repeated tasks of the muscle joint and of the Delta robot at 2 ms with a velocity sensor.  %
On the 22 conditions of the changing trips and the task families, on which~\cite{r-m:beigi-2026-2} ran the task-flexible ILC (Section~\ref{sec:ilc}), the ELSTR+ref tracked better than it in all 22 (not tabulated).  Its median ratio was 0.22.  The ELSTR alone also tracked better than it in all 22, with a median ratio of 0.33, and both did so significantly after Holm\textquotesingle s correction over the 22.  The task-flexible ILC was better than the strongest classical ILC in only 3 of them, all on the Delta robot with a velocity sensor.  %

{\it Over all the conditions:} The ELSTR+ref tracked better than the ELSTR alone in 41 of the 70 conditions, worse in 6, and not significantly differently in 23, with a median ratio of 0.95.  Table~\ref{tab:pB_bf_setup} of Appendix~\ref{app:bf-checks} lists these counts by setup.  Over the final 20 repetitions instead of the final 5\%, the count is 50 better, 14 worse, and 6 not significantly different (Appendix~\ref{app:bf-checks}).  The ELSTR+rc tracked better than the ELSTR alone in 22, worse in 11, and not significantly differently in 37, with a median ratio of 0.999 (Table~\ref{tab:pB_summary}).  %
Of the 41 wins of the ELSTR+ref, 10 had a ratio of 0.95 or above before rounding, and of the 22 of the ELSTR+rc, 6.  %
The gains of the ELSTR+ref were largest with velocities differenced from encoders, with a median ratio of its error to that of the ELSTR of 0.57 over those 25 conditions.  The ratio was 0.80 over the 16 conditions of the idealized chains, and 1.000 over the 29 with velocity sensors or gyros.  %
The best of the ELSTR and the H-ELSTR with a learning layer tracked better than the best of the LSTR, the ELSTR, and the H-ELSTR alone in 36 conditions and worse in 27.  The ELSTR+ref tracked better than the LSTR in 34 conditions and worse in 25.  %
Against the ILC of the condition, the ELSTR alone tracked better in 60 conditions and worse in 7, and E/H+ref/rc in 63 and 7, so most of that advantage is the ELSTR\textquotesingle s own.  On the 54 conditions whose task or plant changes from trip to trip, the ELSTR alone tracked better in 48 and worse in 4, all on the muscle joint.  E/H+ref/rc tracked better in 50 and worse in 4 (Table~\ref{tab:pB_summary}).  %
A count by the smallest median describes the tables and is not a test.  By that count the members with a learning layer had the smallest error of the ten controllers run first in 35 of the 70 conditions.  The ELSTR+ref and the H-ELSTR+ref had it in 15 each, and the LSTR of 1990 in 24 (Tables~\ref{tab:pB_allmed_a} and~\ref{tab:pB_allmed_b}).  Such a count favors a kind with more members, and in many conditions the members differ by a few percent.  %

{\it The first repetitions:} The offset and the correction are zero in repetition 0, $\mathbf{d}_0 = \mathbf{b}_0 = \mathbf{0}$, and learn only from the earlier trips.  Where the task changes, they might therefore raise the error of the first repetitions or of the worst one.  On most of the 54 conditions whose task changes the members with a learning layer did neither, with Holm\textquotesingle s correction over the 54 (Table~\ref{tab:pB_trans}).  The error of the ELSTR+ref summed over the first 20 repetitions was significantly lower than that of the ELSTR alone in 27 conditions and higher in 10, by a median ratio of 0.99.  That of the ELSTR+rc was significantly lower in 21 and higher in 7.  The worst repetition after repetition 0 was significantly higher than that of the ELSTR in none for the ELSTR+ref and in one for the ELSTR+rc, and significantly lower in 13 and 9.  The worst repetition of the H-ELSTR+ref was significantly lower than that of the ELSTR in 17 conditions and higher in 4, by a median ratio of 0.89.  This comparison mixes the hybrid start with the layer (against the H-ELSTR alone, Tables~\ref{tab:pB_bf_htrans_a} and~\ref{tab:pB_bf_htrans_b}).  %
The only repetitions lost (above 0.5~rad) in the 70 conditions were on the six-link chains, nearly all on the serial one.  There the ELSTR+ref and the ELSTR+rc lost more of them than the ELSTR alone.  On the repeated task of the serial chain at N1 they lost 9.9\% and 10.7\% against 1.9\%, and under the drift 12\% and 14\% against 1.5\% (Appendix~\ref{app:bf-checks}).  The H-ELSTR+ref and the H-ELSTR+rc lost at most 2\% in any of the 70.  %

{\it A change of the plant:} The controllers ran 600 repetitions of the repeated task with differenced velocities, with a payload of 30\% of the mass of the last link from repetition 300 onward.  Neither the ELSTR+ref nor the H-ELSTR+ref exhibited a burst (Figure~\ref{fig:plantchange}).  A burst is a worst repetition after the change above ten times that of the STR restarted in every repetition.  The criterion is weak on the PUMA 560, where ten times the worst repetition of the STR, 127~mrad, is 1.27~rad, above the 0.5~rad of a lost repetition.  On the Pelican the worst repetition from repetition 100 onward, which includes the change, was 2.34~mrad with the ELSTR+ref and 2.25~mrad with the H-ELSTR+ref.  It was 1.44~mrad for the STR, 2.39 and 1.85~mrad for the ELSTR and the H-ELSTR alone, and 828~mrad for the LSTR.  The ELSTR+ref and the H-ELSTR+ref, however, stayed above twice their error just before the change for a median of 10.5 repetitions, against 3 for the ELSTR and the H-ELSTR alone.  On the PUMA 560 the ELSTR+ref ended at 0.075~mrad, against 0.168 for the ELSTR alone and 0.287 for the LSTR.  Its worst repetition from repetition 100 onward was 0.36~mrad, against 0.43~mrad for the ELSTR alone, 1.11~mrad for the LSTR, and 127~mrad for the STR.  %

{\it The layers on the LSTR and the warm STR:} The LSTR+ref, the LSTR+rc, and the W+ref ran afterwards on all 70 conditions (Table~\ref{tab:pB_members}).  The LSTR+ref tracked better than the LSTR alone in 44 of them and worse in one, under the tempo, by a median ratio of 0.90.  It tracked better than the ELSTR+ref in 44 and worse in 11, by a median ratio of 0.92.  The LSTR+ref, whose models have no lag along the trajectory, thus ended lower than the ELSTR+ref, as the LSTR does than the ELSTR~\cite{r-m:beigi-2026-2}.  %
A count by the smallest median over all thirteen members is again only a description.  By that count the LSTR+ref had the smallest error in 25 of the 70 conditions, 10 of them among the 16 repeated tasks (Tables~\ref{tab:pB_allmed_a} and~\ref{tab:pB_allmed_b}).  %
It keeps, however, the slow start of the LSTR.  Its error over the first 20 repetitions was higher than that of the ELSTR+ref in 44 of the 54 conditions whose task changes (not tabulated), significantly in 40.  The median ratio was 1.34, and the largest was 11.  Its worst repetition was higher in 47, significantly in 41, by a median ratio of 1.97 and up to 28 times.  In the mean over the 54 of the share of each condition, it lost 0.73\% of the repetitions, all on the six-link chains, against 0.42\% for the ELSTR+ref and 0.07\% for the H-ELSTR+ref.  %
The LSTR+rc gained less over the LSTR, tracking better in 24 conditions and worse in 16.  The warm STR itself ran on 48 conditions.  It did not run under the tempo, the size of the change, and the trips of the muscle joint.  Nor did it run on the repeated tasks with gyros, of the Delta robot at 2 ms, and of the muscle joint.  The W+ref tracked better than the warm STR in 37 of them and worse in 5, but the ELSTR+ref tracked better than the W+ref in 44 of the 70 and worse in 11.  %

\subsection{A Base Commissioned Jointly}
\label{sec:joint}

\begin{table*}[t]\centering\scriptsize
\caption{The base commissioned jointly, on the 25 conditions of the five setups with differenced velocities (S0), by setup.  Old: the base of the other tables, whose damping $\varepsilon$ was commissioned first and whose velocity of the reference was then chosen at that damping.  New: the backward difference of the reference advanced by the lag $\varepsilon/(1 + z_s)$ of the damped law, with $\varepsilon$ searched with it, once per robot on the nominal task.  On it the learning layers were commissioned again by the protocol of Appendix~\ref{app:setup}.  E: the ELSTR alone.  E+ref, E+rc: the ELSTR with the learned reference offset and with the correction.  E+I: the ELSTR of the old base with the integral of the position error along the trip, its gain commissioned once per robot on the nominal task, which learns nothing across the trips.  The error of a seed is the mean of its final 5\% of the $R_f$ repetitions of the other tables, on their seeds.  A ratio X/Y of a condition is the median over its seeds of the per-seed ratio of the error of X to that of Y.  Below 1, X tracked better, and the ratio is printed with more digits where two would round to 1.00.  The ratio of a setup is the median of these ratios over its conditions (Cond.).  W/L/T counts the conditions where X was significantly better, worse, or neither, by the paired signed-rank test on the per-seed errors, with Holm\textquotesingle s correction over the 25 conditions of each column.  Lost: the repetitions up to $R_f$, repetition 0 included, with an error above 0.5~rad, summed over the seeds.  The counts are those of the six members on the new base (the ELSTR, the H-ELSTR, and the four with a learning layer) and of E+I.  On the old base none of the six lost a repetition in these conditions.  Table~\ref{tab:pB_bf_neweps} gives every condition.}
\label{tab:pB_neweps}
\setlength{\tabcolsep}{2.6pt}
\begin{tabular*}{\textwidth}{@{\extracolsep{\fill}}lrcrrrrrrrrrrrr@{}}
\toprule
 & & & \multicolumn{2}{c}{E new vs.\ old} & \multicolumn{2}{c}{E+ref vs.\ E, new} & \multicolumn{2}{c}{E+rc vs.\ E, new} & \multicolumn{2}{c}{E+ref vs.\ E, old} & \multicolumn{2}{c}{E+I vs.\ E, old} & \multicolumn{2}{c}{Lost} \\
\cmidrule(lr){4-5}\cmidrule(lr){6-7}\cmidrule(lr){8-9}\cmidrule(lr){10-11}\cmidrule(lr){12-13}\cmidrule(lr){14-15}
Setup & Cond. & $\varepsilon$, old $\to$ new & W/L/T & ratio & W/L/T & ratio & W/L/T & ratio & W/L/T & ratio & W/L/T & ratio & new & E+I \\
\midrule
Pelican, S0 & 6 & $10^{-4}$ $\to$ $10^{-3}$ & 0/1/5 & 0.997 & 0/4/2 & 1.06 & 1/5/0 & 1.09 & 0/4/2 & 1.06 & 5/1/0 & 0.84 & 0 & 0 \\
PUMA 560, S0 & 6 & 0.1 $\to$ $10^{-4}$ & 5/0/1 & 0.56 & 0/0/6 & 0.99 & 0/1/5 & 1.02 & 5/0/1 & 0.59 & 6/0/0 & 0.61 & 0 & 1 \\
Delta, 1 ms, S0 & 6 & 1 $\to$ 0.01 & 6/0/0 & 0.098 & 4/0/2 & 0.99 & 0/1/5 & 0.9997 & 6/0/0 & 0.21 & 6/0/0 & 0.30 & 0 & 0 \\
Delta, 2 ms, S0 & 2 & 1 $\to$ 0.01 & 2/0/0 & 0.10 & 2/0/0 & 0.96 & 2/0/0 & 0.97 & 2/0/0 & 0.22 & 2/0/0 & 0.52 & 0 & 0 \\
Muscle joint, S0 & 5 & $10^{-3}$ $\to$ 1 & 5/0/0 & 0.74 & 5/0/0 & 0.31 & 5/0/0 & 0.40 & 5/0/0 & 0.57 & 5/0/0 & 0.63 & 165 & 62 \\
\midrule
All & 25 & & 18/1/6 & 0.61 & 11/4/10 & 0.99 & 8/7/10 & 0.999 & 18/4/3 & 0.57 & 24/1/0 & 0.61 & 165 & 63 \\
\bottomrule
\end{tabular*}
\end{table*}
\space

The commissioning of Appendix~\ref{app:setup} chose the damping $\varepsilon$ of the law first.  It chose the velocity of the reference afterwards, the derivative or the backward difference, at that damping.  The two were thus never searched together.  %
After the runs of Section~\ref{sec:results} we searched the damping again, with the velocity of the reference tied to it, on the five setups with differenced velocities.  The search ran once per robot on the nominal task, with the tuning seeds, the grid of $\varepsilon$, and the score of Appendix~\ref{app:setup}.  The new base takes the backward difference of the reference advanced by the lag of the damped law, $\varepsilon/(1 + z_s)$ samples at low frequencies (Section~\ref{sec:rescorr}).  The damping and $z_s$ of each joint come from the law\textquotesingle s own model, so the lead adds no setting.  The damping of the new base was chosen with that lead in place.  On this base the learning layers were commissioned again by the protocol of Appendix~\ref{app:setup}.  A second baseline that does not learn is integral action along the trip.  It adds to the target of Equation~\ref{eq:vdes} the term $(C_I/T_s)\sum_{i \le k} \mathbf{e}_j(i)$, the sum of the position errors of the trip so far.  The term is reset at the start of every trip and is not integrated at a sample where it would push an input further past its limit.  It is clamped at 0.1 of the largest speed of the reference of each joint.  A single gain $C_I$ for all the joints was commissioned once per robot on the nominal task over $\{0.003, 0.01, 0.03, 0.1, 0.3\}$, on the base of the other tables.  Every run used the seeds and the $R_f$ of the other tables.  Table~\ref{tab:pB_neweps} presents the results by setup, and Table~\ref{tab:pB_bf_neweps} of Appendix~\ref{app:bf-checks} every condition.  %

The joint search chose $\varepsilon = 0.01$ instead of 1 on the Delta robot at both sample periods, and $10^{-4}$ instead of 0.1 on the PUMA 560.  It chose $10^{-3}$ instead of $10^{-4}$ on the Pelican, and 1 instead of $10^{-3}$ on the muscle joint.  On the new base, the error of the ELSTR alone was a median of 0.098 and 0.10 of its error on the old base on the Delta robot at 1 and 2~ms.  The median was 0.56 on the PUMA 560.  That error was significantly lower in 13 of these 14 conditions, all but the changing tempo of the PUMA 560.  It changed by $-3$\% to $+4$\% on the Pelican, significantly only on the nominal task, by $+1.5$\%, and fell to a median of 0.74 on the muscle joint.  On the PUMA 560 and the Delta robot, the ELSTR alone on the new base thus tracked better than the ELSTR+ref on the old base in 13 of the 14 conditions (not tabulated).  These wins were significant after Holm\textquotesingle s correction over the 25.  The median ratios were 0.94 on the PUMA 560 and 0.46 and 0.49 on the Delta robot.  %

On the new base the ELSTR+ref differed from the ELSTR alone by a median of $-4$\% to $+6$\% per setup on the Pelican, the PUMA 560, and the Delta robot, and the ELSTR+rc by $-3$\% to $+9$\%.  In the single conditions of these robots where the difference was significant, both differed by $-5$\% to $+16$\% (Table~\ref{tab:pB_bf_neweps}).  The median ratio of the ELSTR+ref to the ELSTR alone was 1.06 on the Pelican, higher in 4 of its 6 conditions, and 0.99 on the PUMA 560, with no significant difference in its 6.  It was 0.99 on the Delta robot at 1~ms, lower in 4 of 6, and 0.96 at 2~ms, lower in both.  On the old base these four ratios were 1.06, 0.59, 0.21, and 0.22.  On the new base, that of the ELSTR+rc was 1.09, 1.02, 0.9997, and 0.97.  The H-ELSTR+ref and the H-ELSTR+rc had median ratios to the H-ELSTR within 0.02 of these (not tabulated).  The ELSTR+ref gained from the new base as well, with a median of 0.93 of its error on the old base on the PUMA 560 and 0.46 and 0.47 on the Delta robot.  On the muscle joint the layers still cut the error of the ELSTR, to a median of 0.31 for the ELSTR+ref and 0.40 for the ELSTR+rc.  Both were lower in all five conditions, and on the old base the two medians were 0.57 and 0.54.  %

The new base lost repetitions on the muscle joint, where the six members on the old base lost none in these 25 conditions.  On one of the 50 seeds of its nominal task the first repetition reached 3.8~rad.  That repetition is the same for every member, since nothing has yet been learned across the trips.  The members lost from 3 to 58 of the 60 repetitions of that seed: the ELSTR 17, the H-ELSTR 3, the ELSTR+ref 40, the H-ELSTR+ref 20, the ELSTR+rc 58, and the H-ELSTR+rc 21.  The ELSTR+rc still had 0.42~rad in the last repetition of that seed.  On one of the 20 seeds of the changing trips of the muscle joint, the first repetition was lost for every member.  %

Integral action along the trip lowered the error of the ELSTR on the old base in 24 of the 25 conditions, by a median ratio of 0.61.  The ratio ranged from 0.28 on the Delta robot to 1.01 on the nominal task of the Pelican, the one condition where it raised the error.  It tracked better than the ELSTR+ref on the five changing tasks of the Pelican, where the ELSTR+ref had 1.20 to 1.52 times its error.  Over the 25 conditions, however, the ELSTR+ref tracked better than it in 16 and worse in 8.  Integral action lost 62 repetitions on 3 of the 50 seeds of the nominal task of the muscle joint, 61 of them on two seeds whose first repetition reached 3.6~rad.  It also lost the first repetition of one seed of the changing payload of the PUMA 560.  %

The 45 other conditions, on the six-link chains and with velocity sensors or gyros, were not rerun.  Their velocity is measured, so the law takes the derivative of the reference, and the choice that the joint search revisits does not arise there.  On the PUMA 560 and the Delta robot with differenced velocities, then, most of what the learning layers removed in Section~\ref{sec:results} is what a joint commissioning of the base removes without learning.  On that base, as on the Pelican, where they had removed nothing, the ELSTR+ref changed the error by a median of $-4$\% to $+6$\% per setup and the ELSTR+rc by $-3$\% to $+9$\%.  On the muscle joint the layers still cut the error of the ELSTR to medians of 0.31 and 0.40.  The other tables keep the base of the protocol of Appendix~\ref{app:setup}, on which every member was commissioned and compared.  %

\section{Discussion}
\label{sec:discussion}

{\it Where the repeatable error is:} The results follow the split of Section~\ref{sec:repeat}.  The ELSTR+ref gained the most over the ELSTR in two settings.  The first is with differenced velocities, where the shortfall of the damped law repeats, with the sampling term on the Delta robot (Table~\ref{tab:pB_split}).  The second is the idealized chains, whose clipped inputs repeat at the same samples.  The ELSTR+ref gained little with a velocity sensor or gyros.  There the LSTR, whose models have no lag along the trajectory, was often the most accurate controller of all.  With the derivative of the reference, the learned reference offset learned the sampling term on the Pelican, and the commissioned backward difference of the reference removes it (Section~\ref{sec:repeat}).  So on that robot with differenced velocities the ELSTR+ref had a median ratio of 1.06 to the ELSTR over its 6 conditions, significantly higher in 4 of them.  %
Section~\ref{sec:joint} narrows this reading.  On the PUMA 560 and the Delta robot with differenced velocities, most of the repeatable error that the ELSTR+ref removed came from the commissioning of the base.  That commissioning chose the velocity of the reference at a damping fixed beforehand.  The damping was then searched again, with the velocity of the reference tied to it.  On that new base, the ELSTR alone tracked better than the ELSTR+ref of the old base in 13 of the 14 conditions of the PUMA 560 and the Delta robot.  On the Pelican, the PUMA 560, and the Delta robot, the ELSTR+ref then changed the error of the ELSTR alone by a median of $-4$\% to $+6$\% per setup.  The ELSTR+rc changed it by $-3$\% to $+9$\%.  On the muscle joint, whose input reaches the motion through the dynamics of the air, the layers still cut that error to 0.31 and 0.40.  %

{\it Which layer:} By the median of their ratios to the ELSTR, the ELSTR+ref had the lower ratio on 10 of the 16 setups and the ELSTR+rc on 4, with 2 ties (Table~\ref{tab:pB_bf_setup}).  No test compared the two directly.  The four of the ELSTR+rc are the serial chain at N0 and the muscle joint with differenced velocities, where it gained more, and the Pelican with differenced velocities and with a velocity sensor.  On the Pelican the two were within 4\%, and with differenced velocities both were above 1.  The ELSTR+rc gained on the six-link chains, whose velocity measurements are idealized, and on the PUMA 560 and the muscle joint with differenced velocities.  On the Pelican and the Delta robot with differenced velocities the ELSTR+rc tracked worse than the ELSTR alone.  On the Pelican it did so by a median of 2\% over its 6 conditions, significantly in 2 of them and not significantly in 4.  On the Delta robot it did so by a median of 2\% at 1~ms and 10\% at 2~ms, significantly in 6 of its 8 conditions and not significantly in 2.  On the Delta robot, whose law takes the derivative of the reference, the correction cannot learn the sampling term, which the learned reference offset learned (Corollary~\ref{cor:gamma}).  %

{\it Which regulator:} At $R_f$ the LSTR+ref tracked better than the ELSTR+ref in 44 of the 70 conditions and worse in 11, as the LSTR does among the members without a learning layer~\cite{r-m:beigi-2026-2}.  This order holds at $R_f$, and a longer run may change it (Figure~\ref{fig:plantchange}).  %
Where the task changes and the first repetitions matter, the ELSTR+ref had a significantly lower error than the LSTR+ref over the first 20 repetitions in 40 of the 54 conditions whose task changes.  Over those 54, in the mean of the share of each condition, the H-ELSTR+ref and the H-ELSTR+rc lost 0.07\% and 0.03\% of the repetitions, against 0.42\% and 0.55\% for the ELSTR+ref and the ELSTR+rc.  Nearly all of these were on the serial chain at N1, with the largest share under the drift.  There the H-ELSTR+ref and the H-ELSTR+rc lost at most 2\%, against 12\% and 14\% for the ELSTR+ref and the ELSTR+rc.  %
The H-ELSTR took either layer with nearly the same result as the ELSTR on the arms, the Delta robot, and the muscle joint.  On the serial six-link chain it had a smaller error, by up to 31\% under the drift with the correction.  The hybrid start changes only the first repetitions, so it mattered where the early repetitions of the chain were poorest.  %

{\it What the layers cost:} Both layers learn across the repetitions, so they aim at the part of the error that the earlier trips predict.  Under a changing tempo, few features fall at the same sample in two trips.  There E/H+ref/rc tracked better than L/E/H in 3 of the 8 conditions and worse in 4, and the ELSTR+rc better than the ELSTR in none.  The ratios to the ELSTR ranged from 0.49 for the ELSTR+ref on the Delta robot with differenced velocities to 1.39 and 1.58 for the ELSTR+ref and the ELSTR+rc on the PUMA 560 with a velocity sensor.  On the serial six-link chain at N1, the ELSTR+ref and the ELSTR+rc lost 10\% and 11\% of the repetitions on the repeated task, against 1.9\% for the ELSTR alone.  Under the drift they lost 12\% and 14\%, against 1.5\%.  The H-ELSTR+ref and the H-ELSTR+rc lost at most 2\%.  Neither layer has a safeguard, such as a bound on the learned term or a freeze after a lost repetition, and this paper does not test one.  %
A fix that does not learn has a cost too.  Integral action along the trip lowered the error of the ELSTR in 24 of the 25 conditions with differenced velocities, by a median ratio of 0.61.  The ELSTR+ref had 1.20 to 1.52 times the error of the ELSTR with integral action on the five changing tasks of the Pelican.  Integral action, however, lost 62 repetitions on 3 of the 50 seeds of the nominal task of the muscle joint, where the ELSTR alone on the old base lost none (Section~\ref{sec:joint}).  %
The gains of the learning layers are commissioned on the identically repeated task, where only the noise limits them.  They may therefore learn too fast for a task that changes, and a gain chosen for the kind of change could do better.  The models of the ELSTR follow the change of the task, and the learning layers remove only what the change leaves repeating.  On the tasks that change, the members with a learning layer therefore kept the advantage of the family over classical ILC in all but the muscle joint with differenced velocities.  There the input reaches the motion only through the dynamics of the air in the muscles, whose lag a command learned for the whole trip may anticipate better than a one-step-ahead law.

{\it The way to hardware:} The robots are simulated.  The learning layers need a learning gain and a cutoff, and the offset also a lead.  These are commissioned once per robot and sensor on the nominal task, as with classical ILC, and the layers need no model of the plant.  The ratio of the ELSTR+ref to the ELSTR was lowest with velocities differenced from encoders and on idealized chains.  With velocity sensors or gyros it was at least 0.84 on the nominal tasks.  On a robot with such sensors the ELSTR+ref is therefore expected to gain about as little.  %
On a robot with differenced velocities, the damping and the velocity of the reference should be commissioned together before the learning layers are (Section~\ref{sec:joint}).  %

\section{Conclusion}
\label{sec:conclusion}

The LSTR of Li, Beigi, et al.\ was presented in 1990 and tested then on a piezoelectric actuator~\cite{r:beigi-cl-conf-1990,r:beigi-thesis-1991,r:beigi-cl-journal-1993}.  The LSTR, its extension the ELSTR, and the ELSTR with its hybrid start, the H-ELSTR, learn local models of the robot from the repetitions.  The ELSTR also learns from the sampling instants.  These controllers therefore follow a task that changes, but part of the error that they leave repeats.  This paper split the velocity error of the ELSTR exactly into the error of its prediction and the shortfall of its law.  An identity of the closed loop, exact with a differenced velocity, then traced the sum of the two to the measured position.  It showed that only the part of that sum that the earlier trips predict, with the sampling term of the reference or the bias of a gyro, leaves a repeatable error of that position.  No proportional position gain removes it at low frequencies.  With the model of its law held over a trip, a change of the plant reaches the position error of the ELSTR only through its prediction error.  The companion paper bounds that error in every trip under its assumptions~\cite{r-m:beigi-2026-2}.  The paper added two learning layers that learn across the repetitions, the learned reference offset and a correction of the law from its own residual.  In a frequency-domain approximation, both learn through the law closed with its position loop, and known results of ILC yield their noise at low frequency in closed form.  In the model of a trip of $N$ samples, on the setups with differenced velocities, the mean offset converges, while the mean correction diverges, asymptotically by at most 3\% per repetition.  Like classical ILC, both carry the departures of earlier trips into the next one.  The correction cannot learn the sampling term or the bias of a gyro, which the learned reference offset can at its fixed point, well inside the passband of its filter.  The convergence of the coupled system, in which the estimators learn from the data that the layers produce, remains open.  %
The simulations covered 70 conditions of six systems, with the comparisons of the ELSTR+ref and the ELSTR+rc with the ELSTR specified before the runs.  In the 54 whose task or plant changes from trip to trip, the ELSTR alone tracked better than the strongest classical ILC in 48 and worse in 4, all on the muscle joint.  In these 54 the worst repetition of the ELSTR+ref was significantly higher than that of the ELSTR in none.  The ELSTR+ref tracked better than the ELSTR alone in 41 of the 70 conditions, worse in 6, and not significantly differently in 23, with a median ratio of 0.95.  The ELSTR+rc tracked better than the ELSTR alone in 22, worse in 11, and not significantly differently in 37, with a median ratio of 0.999.  The best of the ELSTR and the H-ELSTR with a learning layer tracked better than the best of the LSTR, the ELSTR, and the H-ELSTR alone in 36 conditions and worse in 27.  Both bests were chosen after the runs, from four members with a learning layer and three without a learning layer.  %
The median ratio of the ELSTR+ref to the ELSTR was 0.57 with velocities differenced from encoders, 0.80 on the idealized chains, and 1.00 with velocity sensors or gyros.  With differenced velocities it went down to 0.18 on the Delta robot, where it stayed low when the backward difference removed the sampling term.  %
A joint commissioning of the damping and the velocity of the reference was done after these runs.  Without learning, it lowered the error of the ELSTR alone to about a tenth on the Delta robot and about half on the PUMA 560 with differenced velocities.  On that base the layers were commissioned again.  The ELSTR+ref then changed the error by a median of $-4$\% to $+6$\% per setup on the Pelican, the PUMA 560, and the Delta robot, and the ELSTR+rc by $-3$\% to $+9$\%.  On the muscle joint the layers still cut the error to 0.31 and 0.40 of that of the ELSTR, although there every member lost repetitions on one of the 50 seeds of the nominal task.  Integral action along the trip, which does not learn, lowered the error of the ELSTR in 24 of the 25 conditions with differenced velocities.  It lost repetitions, however, on 3 of the 50 seeds of the nominal task of the muscle joint.  %
Under a changing tempo E/H+ref/rc tracked better than L/E/H in 3 of the 8 conditions and worse in 4.  The ratios of the ELSTR+ref to the ELSTR ranged from 0.49 on the Delta robot with differenced velocities to 1.39 on the PUMA 560 with a velocity sensor.  On the serial chain at its higher noise level, the ELSTR+ref and the ELSTR+rc lost 10\% and 11\% of the repetitions on the repeated task, against 1.9\% for the ELSTR alone.  Under a drifting friction they lost 12\% and 14\%, against 1.5\%.  On the muscle joint, classical ILC tracked better than the best of the ELSTR and the H-ELSTR with a learning layer in all five conditions with differenced velocities.  It also did so on the repeated task with a velocity sensor.  %
With a velocity sensor, the LSTR alone tracked better than the ELSTR+ref in 23 of the 25 conditions.  The LSTR+ref, on the LSTR of 1990, tracked better than the ELSTR+ref in 44 conditions and worse in 11, but it kept the slow start of the LSTR.  Where the task changes, the ELSTR+ref had a significantly lower error over the first 20 repetitions than the LSTR+ref in 40 of the 54 conditions, and a significantly lower worst repetition in 41.  %
These results are from simulation, and the next step is a robot.

\appendices
\counterwithin*{table}{section}\counterwithin*{figure}{section}%
\renewcommand{\thetable}{\thesection.\arabic{table}}\renewcommand{\thefigure}{\thesection.\arabic{figure}}
\section{Constants, Setups, and Protocol}
\label{app:setup}

\begin{table*}[t]\centering\footnotesize
\caption{The setups of the nominal tasks: the sample period $T_s$, the samples per repetition $N$, and the weight $\rho$ and the damping $\varepsilon$ of the law.  The table also lists the velocity of the reference where the velocity is differenced (diff.: the backward difference, deriv.: the derivative).  It then lists the commissioned settings of the learned reference offset (learning gain $\phi_d$, lead $\nu_{\mathrm{L}}$ in samples, cutoff $f_c$) and of the correction (learning gain $\phi_b$, cutoff $f_b$).  The last two columns are the final number of repetitions $R_f$ and the number of seeds.  Every task of a robot and sensor takes these settings of the law and the layers.  $R_f$ and the number of seeds are those of the nominal task, and the tasks that change run 20 seeds to their own $R_f$.}
\label{tab:app_setups}
\setlength{\tabcolsep}{4pt}
\begin{tabular}{@{}llrrrrlrrrrrrr@{}}
\toprule
Robot & Sensing & $T_s$ [ms] & $N$ & $\rho$ & $\varepsilon$ & $\dot{\mathbf{q}}_d$ & $\phi_d$ & $\nu_{\mathrm{L}}$ & $f_c$ [Hz] & $\phi_b$ & $f_b$ [Hz] & $R_f$ & Seeds \\
\midrule
Six-link, serial & N0 & 5 & 1190 & 0 & $10^{-3}$ & -- & 0.1 & 1 & 1 & 0.1 & 5 & 60 & 50 \\
 & N1 & 5 & 1190 & 0 & $10^{-3}$ & -- & 0.1 & 1 & 1 & 0.1 & 5 & 60 & 50 \\
Six-link, absolute & N0 & 5 & 770 & 0 & $10^{-4}$ & -- & 0.1 & 0 & 2 & 0.3 & 5 & 120 & 50 \\
 & N1 & 5 & 770 & 0 & $10^{-4}$ & -- & 0.1 & 0 & 2 & 0.3 & 5 & 120 & 50 \\
Pelican & S0 & 5 & 746 & 0.3 & $10^{-4}$ & diff. & 0.2 & 3 & 16 & 0.05 & 2 & 120 & 50 \\
 & T0 & 5 & 746 & 0 & $10^{-3}$ & -- & 0.2 & 1 & 25.6 & 0.1 & 10 & 60 & 50 \\
 & G0 & 5 & 746 & 0 & $10^{-3}$ & -- & 0.1 & 1 & 25.6 & 0.1 & 5 & 60 & 50 \\
PUMA 560 & S0 & 5 & 1106 & 0.3 & 0.1 & diff. & 0.2 & 0 & 10 & 0.025 & 5 & 60 & 50 \\
 & T0 & 5 & 1106 & 0 & 0.01 & -- & 0.1 & 1 & 10 & 0.3 & 5 & 60 & 50 \\
 & G0 & 5 & 1106 & 0 & $10^{-3}$ & -- & 0.1 & 1 & 10 & 0.3 & 5 & 60 & 50 \\
Delta, 1 ms & S0 & 1 & 400 & 0.3 & 1 & deriv. & 0.2 & 1 & 51.2 & 0.05 & 2 & 60 & 20 \\
 & T0 & 1 & 400 & 0 & $10^{-3}$ & -- & 0.05 & 3 & 1.25 & 0.05 & 5 & 60 & 20 \\
Delta, 2 ms & S0 & 2 & 200 & 0.3 & 1 & deriv. & 0.2 & 0 & 51.2 & 0.1 & 1 & 60 & 20 \\
 & T0 & 2 & 200 & 0 & $10^{-3}$ & -- & 0.025 & 1 & 20 & 0.025 & 5 & 60 & 20 \\
Muscle joint & S0 & 10 & 460 & 0.3 & $10^{-3}$ & diff. & 0.2 & 3 & 5 & 0.1 & 2 & 60 & 50 \\
 & T0 & 10 & 460 & 0.3 & $10^{-3}$ & -- & 0.2 & 1 & 2 & 0.6 & 2 & 60 & 50 \\
\bottomrule
\end{tabular}
\end{table*}
\space

{\it The estimators:} Every member starts from the estimate $\hat{\bm{\Theta}}_0$ with $\hat{\mathbf{A}}_1 = \mathbf{I}$ and $\hat{\mathbf{B}}_1 = \mathbf{I}$, the persistence of the velocity with a positive input gain, and every other block zero, and from the covariance $p_0\mathbf{I}$ with $p_0 = 1$.  The forgetting factors are $\bar{\lambda} = \bar{\lambda}_{\mathrm{r}} = 0.98$, and the inflations are $q_t = 10^{-4}$ and $q_r = 10^{-6}$.  The score of the fusion is smoothed with $\alpha = 0.05$, and the weight is kept in $[\pi_{\min}, 1 - \pi_{\min}]$ with $\pi_{\min} = 0.05$.  The variance $\sigma^2$ of the equation error follows from the noise model of the sensors at the sample period of each setup.  It is $3\sigma_v^2$, for the noise of the measured velocity and of the two past velocities in the regressor, plus a term for the noise of the plant.  That term is the mean variance of the change of the velocity that the noise of the plant causes in one sample at the first point of the reference.  Every node of the trip keeps an estimate and the Cholesky factor of its covariance, so the memory of the ELSTR grows with the length of the trip.  Each sample costs one fusion and one update of that size.  %

{\it The law and its gain:} Table~\ref{tab:app_setups} lists the damping $\varepsilon$, the weight $\rho$, and the velocity of the reference of every setup.  The projection keeps each diagonal entry of the inverted $\hat{\mathbf{B}}_1$ at or above 0.2 of its median over repetition 0, and it adds $10^{-6}\|\hat{\mathbf{B}}_1\|\mathbf{I}$ where its reciprocal condition number falls below $10^{-6}$.  At the start of every repetition, the regulator sets the gain of joint $l$ to the mean over the samples of the smaller of two bounds~\cite{r-m:beigi-2026-2}.  The first is the gain of a Kalman filter of a random walk observed in noise, from the variance of the equation error of the previous repetition relative to that of the measured position.  The second keeps the noise that the position term passes into the input, at two standard deviations, within the room that the input of the task left below the limit in the previous repetition.  So the gain of trip $j$ is fixed by $\mathcal{F}^-_{j-1}$.  Where the velocity is differenced, the gain is also capped at the smallest gain whose position loop comes within 0.5\% of the smallest possible spectral radius.  That loop is the position loop of Equation~\ref{eq:pos_rec} closed through the law on the regulator's own learned model of the joint.  The model holds the coefficients of the past velocities and inputs, the share of a change of the target that the law reaches, and that of the weight, each averaged over the previous repetition.  The cap is searched on a grid of 0.0025 in $(0, 1]$, so the gain moves from trip to trip only when the learned model or the other bounds move.  %

{\it The robots and tasks:} The six-link chains have links of 0.4 to 0.15 m, masses of 2 to 0.3 kg, and torque limits of 30 to 5 N\,m, and their tasks last 5.95 s (serial) and 3.85 s (absolute).  The Pelican has two links of 0.26 m, masses of 6.52 and 2.05 kg, torque limits of 15 and 4 N\,m, and encoders of 655360 counts per turn, and its task lasts 3.73 s.  The PUMA 560 moves its first three joints, with torque limits of 97.6, 186.4, and 89.4 N\,m and gear ratios of 62.6, 107.4, and 53.7, over 5.53 s.  The Delta robot has arms of 0.375 m, forearms of 0.95 m, and a gear ratio of 15, and its cycle lasts 0.4 s.  %
The muscle joint uses two muscles of radius 5 mm and length 0.2 m, with a braid angle of 25 degrees, on a pulley of radius 6.875 mm.  Its inertia is 0.012 kg\,m$^2$, its viscous friction 0.307 N\,m\,s/rad, and its Coulomb friction 0.03 N\,m.  Each chamber is isothermal and fed by a regulator with a time constant of 30 ms.  The input is the difference of the two pressure commands, at most 3 bar around a co-contraction of 3 bar, and the stroke lasts 4.6 s.  %
The changing trips scale the amplitude of the stroke by a factor drawn in $[0.8, 1]$.  They move its center by up to 5 degrees, or 2 cm and up to 30 degrees of heading on the Delta robot and 0.05 rad on the muscle joint.  A task family has four variants of one motion.  The payload is drawn in $[0, 30]$\% of the mass of the last link, the friction drifts by up to 50\% with a time constant of 20 trips, and the tempo changes by up to $\pm 20$\%.  %

{\it The sensors:} On the idealized chains, the measured position and velocity carry white noise of standard deviations 0.01 rad and 0.02 rad/s at N0, and 0.05 rad and 0.1 rad/s at N1.  On the other robots the encoders quantize the position, and S0 differences it.  T0 adds a velocity sensor with a white noise of 0.01 rad/s.  G0 measures the velocity of the links with gyros of a noise of 0.0026 rad/s, a bandwidth of 116 Hz, and an initial bias of 0.1 degree/s that drifts as a random walk.  Every input is applied 10\% of a sample late, and the plant receives a noise of 0.5\% of its input limits.  %

{\it Commissioning:} The damping is the best of $\varepsilon \in \{10^{-4}, 10^{-3}, 10^{-2}, 0.1, 1\}$, and the velocity of the reference the better of the two.  Each is scored by the median over the tuning seeds of the mean position error of the ELSTR alone over repetitions 21 to 30 of 30.  The tuning seeds are 101 to 104 on the Pelican, the PUMA 560, the Delta robot, and the muscle joint and 101 to 106 on the six-link chains, apart from the seeds of the evaluation.  %
The learned reference offset is searched over $\phi_d \in \{0.025, 0.05, 0.1, 0.2\}$, $\nu_{\mathrm{L}} \in \{0, 1, 3\}$ samples, and $f_c \in \{1, 2, 5, 10\}$ Hz.  On the Delta robot $f_c \in \{2, 5, 10, 20\}$ Hz, and on the idealized chains $\phi_d$ is halved and $f_c \in \{1, 2, 5\}$ Hz.  The correction is searched over $\phi_b \in \{0.1, 0.3, 0.6\}$ and $f_b \in \{1, 2, 5\}$ Hz.  Each search then runs up to two rounds past the edges of its best setting.  These rounds halve or double the gains and raise the lead by 2.  They divide or multiply the cutoffs by 1.6 for the learned reference offset and by 2 for the correction.  Both are scored as the damping, on the ELSTR that sets its own gain, among the settings that lose no more repetitions than the ELSTR alone.  The H-ELSTR takes the settings of the ELSTR.  Appendix~\ref{app:bf-comm} presents the cap on the learning gain, what the commissioning found, and when it ran.  %

\begin{table}[t]\centering\footnotesize
\caption{The classical ILC of the comparisons, commissioned once per robot and sensor on the identically repeated task.  The table lists the natural frequency $\omega_n$ of its feedback (rad/s), with $\mathbf{K}_P = \omega_n^2\mathbf{M}_d$ and $\mathbf{K}_D = 2\omega_n\mathbf{M}_d$.  It also lists the learning gain $\phi$, the phase lead $\nu_{\mathrm{L}}$ (samples), and the cutoff $f_c$ (Hz) of Equation~\ref{eq:ilc} on the PD and on the PD+ feedback.  The six-link chains have the PD feedback only and keep the settings of N1 at N0.  $^{\ddagger}$: the gains of~\cite{r-m:campa-2004}, $\mathbf{K}_P = \diag(200, 150)$ N\,m/rad and $\mathbf{K}_D = \diag(3, 3)$ N\,m\,s/rad.  In every condition, the tables take the best by its median among several commissionings.  These are the two feedbacks, the ILC commissioned again on the repeated task over 241 settings, the ILC commissioned on the changing task itself, and the bank of one ILC per variant.}
\label{tab:app_ilc}
\setlength{\tabcolsep}{3pt}
\begin{tabular}{@{}llrrrrrrr@{}}
\toprule
 & & & \multicolumn{3}{c}{PD} & \multicolumn{3}{c}{PD+} \\
\cmidrule(lr){4-6}\cmidrule(lr){7-9}
Robot & Sens. & $\omega_n$ & $\phi$ & $\nu_{\mathrm{L}}$ & $f_c$ & $\phi$ & $\nu_{\mathrm{L}}$ & $f_c$ \\
\midrule
Six-link, serial & N0, N1 & 160 & 0.5 & 6 & 10 & -- & -- & -- \\
Six-link, absolute & N0, N1 & 10 & 0.5 & 3 & 40.96 & -- & -- & -- \\
Pelican & S0 & $^{\ddagger}$ & 0.5 & 6 & 10 & 0.25 & 9 & 10 \\
 & T0 & $^{\ddagger}$ & 0.5 & 6 & 10 & 0.25 & 6 & 16 \\
 & G0 & $^{\ddagger}$ & 0.5 & 6 & 10 & 0.25 & 6 & 16 \\
PUMA 560 & S0 & 20 & 0.125 & 1 & 5 & 0.25 & 1 & 40.96 \\
 & T0 & 20 & 0.5 & 3 & 25.6 & 0.5 & 3 & 16 \\
 & G0 & 20 & 0.5 & 3 & 40.96 & 0.5 & 6 & 25.6 \\
Delta, 1 ms & S0 & 280 & 1 & 1 & 10 & 0.5 & 2 & 102.4 \\
 & T0 & 560 & 1 & 5 & 40 & 0.25 & 5 & 64 \\
Delta, 2 ms & S0 & 200 & 0.5 & 1 & 10 & 1 & 2 & 40 \\
 & T0 & 280 & 0.5 & 1 & 102.4 & 0.25 & 1 & 102.4 \\
Muscle joint & S0 & 50 & 0.25 & 2 & 3.91 & 0.25 & 2 & 3.91 \\
 & T0 & 70 & 0.125 & 2 & 6.25 & 0.25 & 2 & 3.91 \\
\bottomrule
\end{tabular}
\end{table}
\space

{\it Classical ILC:} Equation~\ref{eq:ilc} runs on a PD feedback, $\mathbf{K}_P = \omega_n^2\mathbf{M}_d$ and $\mathbf{K}_D = 2\omega_n\mathbf{M}_d$ with $\mathbf{M}_d$ the diagonal of the inertia matrix at the first point of the reference.  On the realistic robots it also runs on the PD+ law of~\cite{r-m:kelly-2005} with the same gains.  On the Pelican both take the gains of~\cite{r-m:campa-2004} (Table~\ref{tab:app_ilc}).  Its learning gain, lead, and cutoff are searched over $\phi \in \{0.25, 0.5, 1\}$, $\nu_{\mathrm{L}} \in \{1, 3, 6\}$ samples, and $f_c \in \{2, 5, 10\}$ Hz.  On the six-link chains the search also covers $\omega_n \in \{10, 20, 40\}$ rad/s, 81 settings in all, against 27 for each feedback on the Pelican and the PUMA 560.  %
On the Delta robot and the muscle joint, the search is over $\phi \in \{0.25, 0.5, 1\}$, $\nu_{\mathrm{L}} \in \{2, 5, 10\}$, and $f_c \in \{10, 20, 40\}$ Hz, with $\omega_n$ of the PD+ feedback tuned first.  Each search is extended past every edge of its best setting, up to three rounds while the best improves.  The gains are halved or doubled, the cutoff divided or multiplied by 1.6, and the lead moved by $-2$ or $+3$ samples, or halved or doubled on the Delta robot and the muscle joint.  %
Each setting is scored by the mean over the tuning seeds of the mean position error of repetitions 21 to 30 of 30 runs of the nominal task.  The tuning seeds are 101 to 106, or 101 to 104 on the Delta robot and the muscle joint.  The regulators and the learning layers are instead scored by the median over the seeds 101 to 104 on the four realistic systems.  On every task that changes, classical ILC is also commissioned on that task itself, over its learning gain, phase lead, and cutoff and a stiffer or softer feedback, 240 settings and the nominal one.  It is also commissioned on the repeated task itself over the same 241 settings.  This holds on the repeated tasks of the Pelican, the PUMA 560, the Delta robot, and the muscle joint, and of the six-link chains at N0.  On the task families, a bank of four ILCs, one per variant and each updated only by the trips of its variant, takes the nominal setting~\cite{r-m:beigi-2026-2}.  %

{\it The stopping rule:} For every controller and seed, the slope of a straight line fitted to the errors of the last $\max(10, 0.05R)$ of $R$ repetitions, relative to their mean, measures how fast it still improves.  A controller still improves when the mean of these slopes over the seeds exceeds 1\% per repetition and three of their standard errors.  $R_f$ is the first of 60, 120, and 240 at which no controller of the condition still improves.  The members run afterwards, the LSTR+ref, the LSTR+rc, and the W+ref, ran to the $R_f$ of the campaign and did not enter the rule.  The rule detects a controller that still improves and not one whose error grows.  Over the last 30 repetitions up to $R_f$, the median error of some member rose by more than 5\% in 30 of the 70 conditions.  It rose by up to 63\% under the changing tempo on the PUMA 560.  In those conditions the error at $R_f$ is that at the end of the run, as for the ELSTR on the PUMA 560 in Figure~\ref{fig:plantchange}.  %

{\it The test sets:} The correction of {\it Holm} runs over each test set of conditions below, for each comparison.  The changing trips form one test set (14 conditions).  The task families form one with the repeated tasks of the six-link chains and of the Pelican, the PUMA 560, and the Delta robot at 1 ms with S0 and T0 (18).  The payload and the drifting friction form one (16), and the tempo one (8).  The muscle joint, with its repeated task, its changing trips, and the size of the change on it and on the Delta robot at 2 ms, forms one (10).  The repeated tasks with gyros and those of the Delta robot at 2 ms form one test set of 4 conditions.  These test sets, of $14 + 18 + 16 + 8 + 10 + 4 = 70$ conditions, are those of every comparison of the final error of the main campaign (Tables~\ref{tab:pB_summary} to~\ref{tab:pB_members}, \ref{tab:pB_bf_setup}, \ref{tab:pB_bf_holm_a}, \ref{tab:pB_bf_holm_b}, and~\ref{tab:pB_bf_window}).  For W+ref vs.\ warm they are cut to the 48 conditions of the warm STR.  Tables~\ref{tab:pB_bf_holm_a} and~\ref{tab:pB_bf_holm_b} list the test set of every condition and the adjusted $p$ of the three main comparisons.  The tests of the first repetitions (Tables~\ref{tab:pB_trans}, \ref{tab:pB_bf_htrans_a}, and~\ref{tab:pB_bf_htrans_b}) take one test set of the 54 conditions whose task changes.  The comparison with the task-flexible ILC takes one of 22, and the rerun of the Delta robot with the backward difference one of 8.  The comparisons of the base commissioned jointly (Tables~\ref{tab:pB_neweps} and~\ref{tab:pB_bf_neweps}) take one test set of their 25 conditions per column.  There the ELSTR+ref against the ELSTR on the old base is thus corrected over another set than in Tables~\ref{tab:pB_summary} to~\ref{tab:pB_members}, with the same verdicts.  %
The test is the signed-rank test of {\it Wilcoxon} on the paired per-seed errors, and the effect is the median of the per-seed ratios, the convention of~\cite{r-m:beigi-2026-2}.  There is no correction across the comparisons of a table, so each column of Tables~\ref{tab:pB_summary} and~\ref{tab:pB_members} is corrected on its own.  The rows have 50 seeds on the repeated tasks of the six-link chains, the Pelican, the PUMA 560, and the muscle joint, and 20 elsewhere.  The power of the test thus differs between the rows of a test set.  %

{\it The smallest of all:} Tables~\ref{tab:pB_allmed_a} and~\ref{tab:pB_allmed_b} list the median error of every member in every condition, the measure of Tables~\ref{tab:pB_rep} to~\ref{tab:pB_tempo}.  The counts of the smallest error in Section~\ref{sec:results} take the smallest of these medians at full precision, over the ten controllers run first or over all thirteen.  They break an exact tie in favor of the first column.  The bold of Tables~\ref{tab:pB_rep} to~\ref{tab:pB_tempo} marks instead every entry equal to the smallest at the printed precision, among the members printed there, so its counts differ.  %

\begin{table*}[t]\centering\scriptsize
\caption{The median error (mrad) of every member over the seeds on the repeated tasks, the changing trips, and the task families (Table~\ref{tab:pB_allmed_b} has the other groups).  The error of a seed is the mean of its final 5\% of the repetitions.  L, E, H: the LSTR, the ELSTR, the H-ELSTR.  STR and Warm: the STR restarted in every trip and the warm STR, which carries its model from trip to trip.  ILC: the strongest classical ILC of the row.  L+ref, L+rc, W+ref: the members run after the others (Table~\ref{tab:pB_members}).  The smallest median of a row over all thirteen columns, at full precision, is in bold, and, where it differs, the smallest over the first ten, the controllers run first, is underlined.  These are the counts of the smallest error of all in Section~\ref{sec:results}.  --: not run on that condition.}
\label{tab:pB_allmed_a}
\setlength{\tabcolsep}{3pt}
\renewcommand{\arraystretch}{1.1}
\begin{tabular}{@{}lrrrrrrrrrrrrr@{}}
\toprule
Condition & L & E & H & E+ref & H+ref & E+rc & H+rc & STR & Warm & ILC & L+ref & L+rc & W+ref \\
\midrule
\multicolumn{14}{@{}l}{\it Nominal task} \\
Six-link N0 & 45.3 & 44.0 & 45.7 & 24.2 & 25.7 & \textbf{23.3} & 24.0 & 99.7 & 43.2 & 42.8 & 27.1 & 96.1 & 35.1 \\
Six-link N1 & 54.7 & 57.2 & 54.8 & 35.5 & \textbf{29.1} & 38.4 & 33.0 & 146 & 78.5 & 69.2 & 35.9 & 49.6 & 189 \\
Six-link abs. N0 & \underline{2.40} & 3.21 & 3.26 & 2.90 & 2.85 & 3.02 & 3.17 & 76.1 & 10.7 & 19.8 & \textbf{2.15} & 3.11 & 9.20 \\
Six-link abs. N1 & 8.18 & 9.30 & 9.24 & \underline{7.75} & 7.75 & 7.92 & 8.02 & 115 & 25.7 & 24.2 & \textbf{7.32} & 7.79 & 17.2 \\
Pelican S0 & 0.115 & 0.048 & 0.048 & \textbf{0.048} & 0.048 & 0.048 & 0.049 & 1.20 & 1.12 & 1.03 & 0.055 & 0.088 & 0.393 \\
Pelican T0 & \underline{0.089} & 0.097 & 0.097 & 0.093 & 0.093 & 0.094 & 0.093 & 0.181 & 0.142 & 0.133 & 0.086 & \textbf{0.086} & 0.129 \\
PUMA 560 S0 & 0.111 & 0.121 & 0.120 & 0.061 & \underline{0.060} & 0.072 & 0.072 & 0.275 & 0.135 & 0.617 & \textbf{0.054} & 0.065 & 0.10 \\
PUMA 560 T0 & \underline{0.058} & 0.065 & 0.065 & 0.064 & 0.064 & 0.064 & 0.064 & 0.090 & 0.080 & 0.117 & \textbf{0.057} & 0.057 & 0.072 \\
Delta S0 & 0.093 & 0.097 & 0.096 & \underline{0.017} & 0.017 & 0.098 & 0.098 & 0.107 & 0.105 & 0.226 & \textbf{0.016} & 0.094 & 0.041 \\
Delta T0 & \underline{0.013} & 0.016 & 0.016 & 0.016 & 0.016 & 0.016 & 0.016 & 0.018 & 0.015 & 0.017 & \textbf{0.013} & 0.013 & 0.015 \\
Pelican G0 & 0.058 & 0.059 & 0.059 & \underline{0.054} & 0.055 & 0.058 & 0.058 & 0.133 & -- & 0.084 & \textbf{0.052} & 0.056 & 0.073 \\
PUMA 560 G0 & 0.039 & 0.039 & 0.039 & 0.033 & \underline{0.033} & 0.039 & 0.039 & 0.053 & -- & 0.122 & \textbf{0.032} & 0.039 & 0.039 \\
Delta 2 ms S0 & 0.362 & 0.354 & 0.353 & \underline{0.064} & 0.065 & 0.392 & 0.384 & 0.412 & -- & 0.525 & \textbf{0.056} & 0.407 & 0.180 \\
Delta 2 ms T0 & \underline{0.037} & 0.044 & 0.044 & 0.044 & 0.043 & 0.043 & 0.044 & 0.076 & -- & 0.042 & \textbf{0.037} & 0.037 & 0.044 \\
Muscle S0 & 6.26 & 6.93 & 6.97 & 3.88 & 3.98 & 3.71 & 3.71 & 6.90 & -- & \textbf{0.936} & 3.57 & 3.39 & 3.60 \\
Muscle T0 & 0.277 & 0.307 & 0.306 & 0.299 & 0.299 & 0.302 & 0.301 & 0.732 & -- & \textbf{0.218} & 0.264 & 0.269 & 0.380 \\
\multicolumn{14}{@{}l}{\it Changing trips} \\
Six-link N0 & 44.4 & 44.5 & 44.0 & 32.6 & 33.8 & \textbf{29.8} & 30.6 & 99.1 & 37.9 & 43.7 & 31.0 & 125 & 35.4 \\
Six-link N1 & 54.0 & 54.7 & 55.5 & 38.4 & 38.3 & 39.4 & \textbf{34.9} & 165 & 103 & 67.9 & 38.5 & 43.2 & 410 \\
Six-link abs. N0 & 4.34 & 4.07 & 4.01 & 3.96 & \textbf{3.91} & 4.26 & 4.16 & 70.9 & 9.00 & 23.2 & 4.18 & 4.85 & 8.04 \\
Six-link abs. N1 & 19.9 & 18.8 & 18.9 & \underline{17.2} & 17.4 & 19.0 & 18.7 & 112 & 24.9 & 23.7 & 18.8 & 20.2 & \textbf{15.8} \\
Pelican S0 & 0.297 & \textbf{0.119} & 0.125 & 0.123 & 0.126 & 0.124 & 0.124 & 1.13 & 1.06 & 0.945 & 0.256 & 0.279 & 0.429 \\
Pelican T0 & \underline{0.098} & 0.111 & 0.110 & 0.110 & 0.110 & 0.109 & 0.109 & 0.172 & 0.138 & 0.132 & 0.098 & \textbf{0.098} & 0.124 \\
Pelican G0 & 0.063 & 0.067 & 0.067 & \underline{0.063} & 0.063 & 0.065 & 0.065 & 0.140 & 0.086 & 0.083 & \textbf{0.057} & 0.061 & 0.073 \\
PUMA 560 S0 & 0.106 & 0.133 & 0.133 & \underline{0.074} & 0.075 & 0.091 & 0.091 & 0.262 & 0.147 & 0.653 & \textbf{0.062} & 0.068 & 0.111 \\
PUMA 560 T0 & \underline{0.062} & 0.068 & 0.068 & 0.067 & 0.067 & 0.068 & 0.068 & 0.089 & 0.078 & 0.167 & \textbf{0.061} & 0.062 & 0.071 \\
PUMA 560 G0 & 0.043 & 0.043 & 0.043 & 0.037 & \underline{0.037} & 0.044 & 0.044 & 0.054 & 0.047 & 0.179 & \textbf{0.035} & 0.043 & 0.038 \\
Delta S0 & 0.088 & 0.089 & 0.089 & 0.024 & \textbf{0.023} & 0.091 & 0.091 & 0.099 & 0.096 & 0.342 & 0.025 & 0.089 & 0.037 \\
Delta T0 & \textbf{0.014} & 0.016 & 0.016 & 0.016 & 0.016 & 0.016 & 0.016 & 0.018 & 0.015 & 0.026 & 0.014 & 0.014 & 0.015 \\
Delta 2 ms S0 & 0.337 & 0.328 & 0.328 & \textbf{0.083} & 0.083 & 0.357 & 0.354 & 0.381 & 0.325 & 0.631 & 0.094 & 0.364 & 0.153 \\
Delta 2 ms T0 & \textbf{0.038} & 0.045 & 0.045 & 0.045 & 0.045 & 0.045 & 0.045 & 0.075 & 0.045 & 0.084 & 0.038 & 0.038 & 0.044 \\
\multicolumn{14}{@{}l}{\it Task families} \\
Six-link N1 & 59.0 & 62.6 & 58.4 & 41.6 & \textbf{39.2} & 48.9 & 41.9 & 159 & 135 & 71.4 & 52.5 & 69.0 & 291 \\
Six-link abs. N1 & 12.7 & 11.9 & 11.9 & \textbf{11.2} & 11.3 & 12.0 & 12.0 & 116 & 23.7 & 13.8 & 12.1 & 13.1 & 14.8 \\
Pelican S0 & 0.302 & \textbf{0.097} & 0.098 & 0.102 & 0.101 & 0.099 & 0.098 & 1.11 & 1.06 & 0.911 & 0.244 & 0.273 & 0.433 \\
Pelican T0 & \underline{0.091} & 0.102 & 0.102 & 0.101 & 0.101 & 0.10 & 0.10 & 0.175 & 0.135 & 0.145 & 0.089 & \textbf{0.089} & 0.121 \\
PUMA 560 S0 & 0.114 & 0.119 & 0.118 & 0.069 & \underline{0.068} & 0.069 & 0.068 & 0.309 & 0.143 & 0.653 & \textbf{0.055} & 0.058 & 0.107 \\
PUMA 560 T0 & \underline{0.061} & 0.066 & 0.066 & 0.065 & 0.066 & 0.065 & 0.066 & 0.088 & 0.078 & 0.168 & \textbf{0.060} & 0.061 & 0.071 \\
Delta S0 & 0.085 & 0.087 & 0.087 & \textbf{0.020} & 0.020 & 0.088 & 0.088 & 0.092 & 0.094 & 0.215 & 0.022 & 0.086 & 0.037 \\
Delta T0 & \textbf{0.013} & 0.016 & 0.016 & 0.016 & 0.016 & 0.016 & 0.016 & 0.018 & 0.015 & 0.017 & 0.013 & 0.014 & 0.015 \\
\bottomrule
\end{tabular}
\end{table*}
\space
\begin{table*}[t]\centering\scriptsize
\caption{The median error (mrad) of every member, as in Table~\ref{tab:pB_allmed_a}, on the changing payload, the drifting friction, the changing tempo, the size of the change, and the muscle joint under changing trips.}
\label{tab:pB_allmed_b}
\setlength{\tabcolsep}{3pt}
\renewcommand{\arraystretch}{1.1}
\begin{tabular}{@{}lrrrrrrrrrrrrr@{}}
\toprule
Condition & L & E & H & E+ref & H+ref & E+rc & H+rc & STR & Warm & ILC & L+ref & L+rc & W+ref \\
\midrule
\multicolumn{14}{@{}l}{\it Changing payload} \\
Six-link N1 & 51.5 & 55.1 & 52.8 & \textbf{27.6} & 27.7 & 36.5 & 31.5 & 146 & 99.2 & 68.0 & 28.7 & 53.8 & 216 \\
Six-link abs. N1 & 8.17 & 9.37 & 9.39 & 7.72 & \textbf{7.63} & 8.06 & 7.95 & 105 & 25.1 & 22.9 & 7.64 & 7.99 & 16.8 \\
Pelican S0 & \textbf{0.360} & 0.478 & 0.489 & 0.522 & 0.496 & 0.479 & 0.486 & 0.639 & 0.702 & 1.53 & 0.392 & 0.383 & 0.411 \\
Pelican T0 & 0.203 & 0.209 & 0.222 & 0.225 & 0.233 & 0.214 & 0.216 & 0.146 & \underline{0.122} & 1.24 & 0.198 & 0.202 & \textbf{0.115} \\
PUMA 560 S0 & 0.114 & 0.143 & 0.148 & 0.095 & \underline{0.095} & 0.102 & 0.102 & 0.332 & 0.133 & 2.92 & \textbf{0.076} & 0.080 & 0.098 \\
PUMA 560 T0 & \underline{0.067} & 0.077 & 0.078 & 0.077 & 0.077 & 0.079 & 0.080 & 0.095 & 0.081 & 3.06 & \textbf{0.067} & 0.068 & 0.073 \\
Delta S0 & 0.099 & 0.103 & 0.103 & 0.020 & \underline{0.019} & 0.103 & 0.103 & 0.106 & 0.105 & 0.246 & \textbf{0.018} & 0.099 & 0.044 \\
Delta T0 & \underline{0.013} & 0.016 & 0.016 & 0.016 & 0.016 & 0.016 & 0.016 & 0.018 & 0.015 & 0.018 & \textbf{0.013} & 0.013 & 0.015 \\
\multicolumn{14}{@{}l}{\it Drifting friction} \\
Six-link N1 & 51.1 & 56.0 & 54.0 & 44.2 & 32.4 & 43.1 & \textbf{29.6} & 154 & 72.7 & 65.6 & 33.0 & 50.7 & 234 \\
Six-link abs. N1 & 14.4 & 12.5 & 12.3 & 9.29 & \textbf{9.23} & 9.67 & 9.56 & 93.5 & 23.7 & 39.3 & 10.8 & 10.9 & 17.6 \\
Pelican S0 & 0.665 & \textbf{0.164} & 0.165 & 0.177 & 0.176 & 0.171 & 0.171 & 1.54 & 1.29 & 1.17 & 0.328 & 0.351 & 0.489 \\
Pelican T0 & \underline{0.095} & 0.112 & 0.111 & 0.107 & 0.107 & 0.110 & 0.109 & 0.219 & 0.147 & 0.522 & \textbf{0.090} & 0.090 & 0.130 \\
PUMA 560 S0 & 0.134 & 0.127 & 0.128 & \underline{0.072} & 0.074 & 0.082 & 0.081 & 0.478 & 0.171 & 1.47 & \textbf{0.067} & 0.078 & 0.133 \\
PUMA 560 T0 & 0.071 & 0.069 & 0.070 & \underline{0.069} & 0.069 & 0.070 & 0.069 & 0.098 & 0.085 & 1.03 & 0.065 & \textbf{0.065} & 0.077 \\
Delta S0 & 0.110 & 0.102 & 0.103 & \textbf{0.019} & 0.019 & 0.101 & 0.101 & 0.112 & 0.115 & 0.249 & 0.021 & 0.107 & 0.041 \\
Delta T0 & \underline{0.014} & 0.016 & 0.016 & 0.016 & 0.016 & 0.016 & 0.016 & 0.018 & 0.016 & 0.018 & 0.014 & \textbf{0.014} & 0.016 \\
\multicolumn{14}{@{}l}{\it Changing tempo} \\
Six-link N1 & 51.9 & 48.9 & 52.1 & 42.6 & \textbf{32.9} & 40.6 & 36.5 & 135 & -- & 72.1 & 36.3 & 46.2 & 252 \\
Six-link abs. N1 & 15.7 & 14.8 & 14.4 & 12.6 & \textbf{12.3} & 14.9 & 13.8 & 102 & -- & 150 & 13.4 & 14.0 & 18.0 \\
Pelican S0 & 0.500 & 0.460 & 0.474 & 0.455 & 0.482 & 0.471 & \textbf{0.448} & 1.18 & -- & 1.94 & 0.462 & 0.486 & 0.565 \\
Pelican T0 & \underline{0.104} & 0.121 & 0.121 & 0.121 & 0.122 & 0.120 & 0.120 & 0.190 & -- & 1.62 & 0.103 & \textbf{0.102} & 0.136 \\
PUMA 560 S0 & \textbf{0.375} & 0.451 & 0.472 & 0.523 & 0.489 & 0.415 & 0.390 & 0.651 & -- & 5.27 & 0.469 & 0.389 & 0.470 \\
PUMA 560 T0 & 0.373 & \textbf{0.355} & 0.383 & 0.410 & 0.413 & 0.508 & 0.536 & 0.369 & -- & 2.80 & 0.410 & 0.457 & 0.422 \\
Delta S0 & 0.096 & 0.098 & 0.098 & 0.049 & \underline{0.049} & 0.101 & 0.101 & 0.106 & -- & 0.433 & \textbf{0.047} & 0.097 & 0.061 \\
Delta T0 & \textbf{0.013} & 0.016 & 0.016 & 0.016 & 0.016 & 0.016 & 0.016 & 0.018 & -- & 0.026 & 0.013 & 0.013 & 0.015 \\
\multicolumn{14}{@{}l}{\it Size of the change} \\
Delta 2 ms T0, 5\% & \underline{0.037} & 0.044 & 0.044 & 0.044 & 0.044 & 0.044 & 0.044 & 0.076 & -- & 0.047 & \textbf{0.037} & 0.038 & 0.044 \\
Delta 2 ms T0, 10\% & \underline{0.038} & 0.044 & 0.044 & 0.044 & 0.044 & 0.044 & 0.044 & 0.076 & -- & 0.059 & \textbf{0.038} & 0.038 & 0.044 \\
Delta 2 ms T0, 40\% & \textbf{0.039} & 0.046 & 0.046 & 0.046 & 0.046 & 0.046 & 0.046 & 0.074 & -- & 0.141 & 0.039 & 0.039 & 0.043 \\
Muscle S0, 5\% & 6.20 & 6.83 & 6.81 & 3.78 & 3.87 & 3.76 & 3.81 & 6.77 & -- & \textbf{0.967} & 3.55 & 3.38 & 3.48 \\
Muscle S0, 10\% & 6.27 & 6.67 & 6.91 & 3.95 & 3.91 & 3.57 & 3.78 & 6.68 & -- & \textbf{1.07} & 3.60 & 3.47 & 3.59 \\
Muscle S0, 40\% & 5.90 & 6.11 & 5.98 & 3.66 & 3.67 & 3.49 & 3.59 & 6.11 & -- & \textbf{2.26} & 3.36 & 3.34 & 3.38 \\
\multicolumn{14}{@{}l}{\it Muscle joint, trips} \\
Muscle S0 & 6.15 & 6.75 & 6.36 & 3.80 & 3.85 & 3.71 & 3.60 & 6.36 & -- & \textbf{1.38} & 3.51 & 3.49 & 3.60 \\
Muscle T0 & \textbf{0.287} & 0.316 & 0.312 & 0.318 & 0.318 & 0.325 & 0.326 & 0.639 & -- & 1.06 & 0.288 & 0.293 & 0.354 \\
\bottomrule
\end{tabular}
\end{table*}
\space
\begin{table*}[!tp]\centering\scriptsize
\caption{The first repetitions on the 54 conditions whose task changes.  ELSTR: the error summed over the first 20 repetitions (early, mrad) and the largest error of any repetition after the first (worst, mrad), each the median over the seeds.  The column lost (\%) is the share of the repetitions up to $R_f$ lost, with an error above 0.5 rad.  For the four members with a learning layer, early and worst are the medians over the seeds of the per-seed ratios to the ELSTR, below 1 where the member is better.  An asterisk marks a ratio where the paired signed-rank test yields $p < 0.05$ after Holm\textquotesingle s correction over the 54 conditions.  For each of these members, lost is the share of its own repetitions.  In bold: for early and worst, the best of the five in a row, the ELSTR where no ratio is below 1, and for lost, the smallest share where the shares differ.}
\label{tab:pB_trans}
\setlength{\tabcolsep}{2.4pt}
\renewcommand{\arraystretch}{0.93}
\begin{tabular}{@{}lrrrrrrrrrrrrrrr@{}}
\toprule
 & \multicolumn{3}{c}{ELSTR} & \multicolumn{3}{c}{E+ref} & \multicolumn{3}{c}{H+ref} & \multicolumn{3}{c}{E+rc} & \multicolumn{3}{c}{H+rc} \\
\cmidrule(lr){2-4}\cmidrule(lr){5-7}\cmidrule(lr){8-10}\cmidrule(lr){11-13}\cmidrule(lr){14-16}
Condition & early & worst & lost & early & worst & lost & early & worst & lost & early & worst & lost & early & worst & lost \\
\midrule
\multicolumn{16}{@{}l}{\it Changing trips} \\
Six-link N0 & 1280 & 157 & \textbf{0.083} & 0.90 & 0.82 & 0.17 & 0.80$^{*}$ & 0.63$^{*}$ & \textbf{0.083} & 0.96 & 0.89 & \textbf{0.083} & \textbf{0.78}$^{*}$ & \textbf{0.56}$^{*}$ & \textbf{0.083} \\
Six-link N1 & 2062 & 167 & 0.33 & 0.97 & 1.05 & 0.79 & 0.80 & 0.79 & 0.25 & 0.95 & 1.04 & 2.3 & \textbf{0.77}$^{*}$ & \textbf{0.63}$^{*}$ & \textbf{0.21} \\
Six-link abs. N0 & \textbf{382} & 37.0 & 0.042 & 1.07 & 1.11 & \textbf{0} & 1.10 & \textbf{0.89} & \textbf{0} & 1.01 & 0.94 & 0.042 & 1.16 & 1.65 & \textbf{0} \\
Six-link abs. N1 & 698 & 66.4 & 0 & 0.998 & 1.15 & 0 & 1.004 & \textbf{0.998} & 0 & \textbf{0.98} & 1.01 & 0 & 1.05 & 1.40$^{*}$ & 0 \\
Pelican S0 & \textbf{7.33} & 1.19 & 0 & 1.06$^{*}$ & 0.95 & 0 & 1.02 & \textbf{0.75}$^{*}$ & 0 & 1.03$^{*}$ & 0.98 & 0 & 1.03 & 0.93 & 0 \\
Pelican T0 & 2.86 & 0.180 & 0 & 0.99 & 1.01 & 0 & \textbf{0.97}$^{*}$ & \textbf{0.95} & 0 & 0.995 & 0.995 & 0 & 0.98$^{*}$ & 0.97 & 0 \\
Pelican G0 & 2.02 & 0.148 & 0 & 0.98$^{*}$ & 0.99 & 0 & \textbf{0.94}$^{*}$ & \textbf{0.89} & 0 & 0.99 & 0.99 & 0 & 0.96 & \textbf{0.89} & 0 \\
PUMA 560 S0 & 2.88 & 0.219 & 0 & 0.78$^{*}$ & \textbf{0.87} & 0 & \textbf{0.74}$^{*}$ & 0.95 & 0 & 0.92$^{*}$ & 0.999 & 0 & 0.89 & 1.06 & 0 \\
PUMA 560 T0 & 1.53 & 0.097 & 0 & 0.995$^{*}$ & 0.995 & 0 & \textbf{0.97}$^{*}$ & \textbf{0.88}$^{*}$ & 0 & 1.0004 & 0.99 & 0 & 0.98$^{*}$ & 0.92$^{*}$ & 0 \\
PUMA 560 G0 & 0.943 & 0.063 & 0 & 0.94$^{*}$ & 0.98$^{*}$ & 0 & \textbf{0.91}$^{*}$ & \textbf{0.84}$^{*}$ & 0 & 1.01$^{*}$ & 1.0001 & 0 & 0.98$^{*}$ & 0.97 & 0 \\
Delta S0 & 1.78 & 0.099 & 0 & \textbf{0.41}$^{*}$ & \textbf{0.72}$^{*}$ & 0 & 0.42$^{*}$ & 0.87$^{*}$ & 0 & 0.98$^{*}$ & 0.99 & 0 & 0.98$^{*}$ & 1.02 & 0 \\
Delta T0 & 0.328 & 0.020 & 0 & 1.0004$^{*}$ & 1.0002 & 0 & \textbf{0.98}$^{*}$ & \textbf{0.93}$^{*}$ & 0 & 1.0003$^{*}$ & 1.0003 & 0 & \textbf{0.98}$^{*}$ & \textbf{0.93}$^{*}$ & 0 \\
Delta 2 ms S0 & 6.71 & 0.381 & 0 & \textbf{0.41}$^{*}$ & \textbf{0.75}$^{*}$ & 0 & 0.42$^{*}$ & 0.81$^{*}$ & 0 & 0.99$^{*}$ & 0.997 & 0 & 0.98 & 1.01 & 0 \\
Delta 2 ms T0 & 0.920 & 0.054 & 0 & \textbf{0.999}$^{*}$ & \textbf{0.999} & 0 & 1.03$^{*}$ & 1.27$^{*}$ & 0 & 0.9999 & 1.001 & 0 & 1.03$^{*}$ & 1.25$^{*}$ & 0 \\
\multicolumn{16}{@{}l}{\it Task families} \\
Six-link N1 & 1795 & 183 & 1.1 & 0.90 & 0.99 & 5.1 & 0.79$^{*}$ & 0.83 & \textbf{0.25} & 0.96 & 1.03 & 2.7 & \textbf{0.77}$^{*}$ & \textbf{0.72} & \textbf{0.25} \\
Six-link abs. N1 & 642 & 64.4 & 0 & 0.99 & 1.04 & 0 & \textbf{0.95} & \textbf{0.85} & 0 & 0.96$^{*}$ & 0.95 & 0 & 1.03 & 1.51 & 0 \\
Pelican S0 & \textbf{6.71} & 1.12 & 0 & 1.06$^{*}$ & 0.95 & 0 & 1.05 & \textbf{0.79}$^{*}$ & 0 & 1.02$^{*}$ & 0.98 & 0 & 1.03$^{*}$ & 0.92 & 0 \\
Pelican T0 & 2.75 & 0.180 & 0 & 0.99 & 0.99 & 0 & \textbf{0.98}$^{*}$ & \textbf{0.95} & 0 & 0.99$^{*}$ & 0.99$^{*}$ & 0 & 0.99 & \textbf{0.95} & 0 \\
PUMA 560 S0 & 2.83 & 0.232 & 0 & \textbf{0.77}$^{*}$ & \textbf{0.89} & 0 & 0.80$^{*}$ & 1.30 & 0 & 0.92$^{*}$ & 0.98 & 0 & 0.93 & 1.23 & 0 \\
PUMA 560 T0 & 1.51 & 0.096 & 0 & 0.99$^{*}$ & 0.999 & 0 & \textbf{0.98}$^{*}$ & \textbf{0.90}$^{*}$ & 0 & 0.998 & 0.98$^{*}$ & 0 & \textbf{0.98}$^{*}$ & \textbf{0.90}$^{*}$ & 0 \\
Delta S0 & 1.70 & 0.097 & 0 & \textbf{0.39}$^{*}$ & \textbf{0.75}$^{*}$ & 0 & 0.41$^{*}$ & 0.85$^{*}$ & 0 & 0.98$^{*}$ & 0.98$^{*}$ & 0 & 0.98$^{*}$ & 1.02 & 0 \\
Delta T0 & 0.326 & 0.020 & 0 & 1.0002$^{*}$ & 0.999 & 0 & \textbf{0.99}$^{*}$ & \textbf{0.96}$^{*}$ & 0 & 1.0003 & 1.0001 & 0 & \textbf{0.99}$^{*}$ & \textbf{0.96}$^{*}$ & 0 \\
\multicolumn{16}{@{}l}{\it Changing payload} \\
Six-link N1 & 1759 & 154 & 0.33 & 0.93 & 1.01 & 1.0 & 0.71$^{*}$ & 0.94 & 0.33 & 0.9997 & 1.03 & 2.7 & \textbf{0.60}$^{*}$ & \textbf{0.80} & \textbf{0.25} \\
Six-link abs. N1 & 587 & 62.6 & 0 & 0.94$^{*}$ & 1.01 & 0 & 0.93$^{*}$ & \textbf{0.88} & 0 & \textbf{0.89}$^{*}$ & 0.90 & 0 & 0.91 & 1.40 & 0 \\
Pelican S0 & 11.7 & 2.02 & 0 & 1.05$^{*}$ & 0.92 & 0 & 0.96$^{*}$ & \textbf{0.83} & 0 & 1.03 & 0.96 & 0 & \textbf{0.94}$^{*}$ & \textbf{0.83} & 0 \\
Pelican T0 & 5.48 & \textbf{0.718} & 0 & 1.02$^{*}$ & 1.02 & 0 & 0.99 & 1.04 & 0 & 1.003 & 1.003 & 0 & \textbf{0.97} & 1.003 & 0 \\
PUMA 560 S0 & 3.27 & 0.258 & 0 & \textbf{0.85} & \textbf{0.87} & 0 & 0.91 & 0.94 & 0 & 0.94 & 0.97 & 0 & 1.03 & 1.10 & 0 \\
PUMA 560 T0 & 1.65 & \textbf{0.101} & 0 & \textbf{0.99}$^{*}$ & 1.005 & 0 & \textbf{0.99} & 1.02 & 0 & 1.0000 & 1.05$^{*}$ & 0 & 1.001 & 1.04$^{*}$ & 0 \\
Delta S0 & 2.01 & 0.108 & 0 & \textbf{0.34}$^{*}$ & \textbf{0.76}$^{*}$ & 0 & 0.35$^{*}$ & 0.84$^{*}$ & 0 & 0.97$^{*}$ & 0.98$^{*}$ & 0 & 0.97$^{*}$ & 0.99 & 0 \\
Delta T0 & \textbf{0.319} & 0.017 & 0 & 1.0003 & 1.0003 & 0 & 1.001 & 1.01 & 0 & 1.0003$^{*}$ & \textbf{0.999} & 0 & 1.001 & 1.01 & 0 \\
\multicolumn{16}{@{}l}{\it Drifting friction} \\
Six-link N1 & 1739 & 168 & 1.5 & 0.92 & 0.98 & 12.4 & \textbf{0.70}$^{*}$ & \textbf{0.69} & 2.0 & 0.97 & 1.01 & 14.2 & \textbf{0.70}$^{*}$ & 0.86 & \textbf{0.33} \\
Six-link abs. N1 & 619 & 57.5 & 0 & 0.96$^{*}$ & 1.13 & 0 & 0.94 & 1.02 & 0 & \textbf{0.89}$^{*}$ & \textbf{0.98} & 0 & 0.99 & 1.85$^{*}$ & 0 \\
Pelican S0 & \textbf{7.98} & 1.05 & 0 & 1.04$^{*}$ & \textbf{0.87} & 0 & 1.04$^{*}$ & 0.89 & 0 & 1.01 & 0.96 & 0 & 1.08$^{*}$ & 1.14 & 0 \\
Pelican T0 & 2.87 & 0.179 & 0 & \textbf{0.98}$^{*}$ & \textbf{0.99} & 0 & \textbf{0.98}$^{*}$ & \textbf{0.99} & 0 & 0.99$^{*}$ & \textbf{0.99} & 0 & 0.996 & \textbf{0.99} & 0 \\
PUMA 560 S0 & 3.17 & 0.241 & 0 & \textbf{0.77}$^{*}$ & 0.88 & 0 & 0.78 & \textbf{0.86} & 0 & 0.92$^{*}$ & 0.97 & 0 & 0.99 & 1.49$^{*}$ & 0 \\
PUMA 560 T0 & 1.53 & 0.088 & 0 & \textbf{0.99}$^{*}$ & \textbf{0.99} & 0 & \textbf{0.99} & 1.03 & 0 & \textbf{0.99}$^{*}$ & 1.02 & 0 & \textbf{0.99}$^{*}$ & 1.04 & 0 \\
Delta S0 & 2.05 & 0.113 & 0 & \textbf{0.34}$^{*}$ & \textbf{0.73}$^{*}$ & 0 & 0.35$^{*}$ & 0.80$^{*}$ & 0 & 0.97$^{*}$ & 0.96$^{*}$ & 0 & 0.96$^{*}$ & 0.96 & 0 \\
Delta T0 & 0.322 & 0.018 & 0 & 1.0003 & 1.001 & 0 & \textbf{0.999} & 1.004 & 0 & 1.0000 & \textbf{0.9996} & 0 & \textbf{0.999} & 1.004 & 0 \\
\multicolumn{16}{@{}l}{\it Changing tempo} \\
Six-link N1 & 1503 & 153 & 3.9 & 0.92 & 0.96 & 3.1 & \textbf{0.79}$^{*}$ & 0.95 & 1.1 & 0.97 & 0.99 & 7.8 & 0.80$^{*}$ & \textbf{0.73} & \textbf{0.33} \\
Six-link abs. N1 & 686 & 68.9 & \textbf{0} & 0.99 & 1.15 & \textbf{0} & \textbf{0.94} & \textbf{0.86} & \textbf{0} & 0.95$^{*}$ & 0.93 & \textbf{0} & 0.99 & 1.29 & 0.083 \\
Pelican S0 & 13.6 & 1.86 & 0 & 1.06 & 0.99 & 0 & 0.99 & \textbf{0.73} & 0 & 1.01 & 0.97 & 0 & \textbf{0.95}$^{*}$ & 0.76$^{*}$ & 0 \\
Pelican T0 & 3.25 & 0.272 & 0 & 1.01$^{*}$ & 0.996 & 0 & \textbf{0.97}$^{*}$ & 0.87 & 0 & 0.999 & 0.99 & 0 & \textbf{0.97}$^{*}$ & \textbf{0.84} & 0 \\
PUMA 560 S0 & 6.31 & 2.09 & 0 & 1.18 & 1.03 & 0 & 1.06 & \textbf{0.93} & 0 & \textbf{0.92} & 0.99 & 0 & 0.99 & 0.94 & 0 \\
PUMA 560 T0 & \textbf{4.58} & 1.94 & 0 & 1.16$^{*}$ & 0.996 & 0 & 1.15 & \textbf{0.99} & 0 & 1.35$^{*}$ & 1.03 & 0 & 1.29$^{*}$ & 1.03 & 0 \\
Delta S0 & 2.03 & 0.111 & 0 & \textbf{0.52}$^{*}$ & \textbf{0.84}$^{*}$ & 0 & 0.53$^{*}$ & 0.87$^{*}$ & 0 & 0.97$^{*}$ & 0.99 & 0 & 0.97$^{*}$ & 0.99 & 0 \\
Delta T0 & 0.334 & 0.020 & 0 & 1.0004$^{*}$ & 1.0004 & 0 & \textbf{0.99}$^{*}$ & \textbf{0.99} & 0 & 1.0002$^{*}$ & 1.0001 & 0 & \textbf{0.99}$^{*}$ & 0.997 & 0 \\
\multicolumn{16}{@{}l}{\it Size of the change} \\
Delta 2 ms T0, 5\% & 0.905 & 0.053 & 0 & \textbf{0.999}$^{*}$ & \textbf{0.998}$^{*}$ & 0 & 1.03$^{*}$ & 1.36$^{*}$ & 0 & 0.9998 & 1.001 & 0 & 1.03$^{*}$ & 1.28$^{*}$ & 0 \\
Delta 2 ms T0, 10\% & 0.908 & 0.053 & 0 & \textbf{0.999}$^{*}$ & \textbf{0.999}$^{*}$ & 0 & 1.03$^{*}$ & 1.30$^{*}$ & 0 & 0.9998 & 1.001 & 0 & 1.03$^{*}$ & 1.27$^{*}$ & 0 \\
Delta 2 ms T0, 40\% & 0.942 & 0.057 & 0 & \textbf{0.9997}$^{*}$ & \textbf{0.999} & 0 & 1.02 & 1.22$^{*}$ & 0 & 1.0000 & 1.0004 & 0 & 1.02 & 1.21$^{*}$ & 0 \\
Muscle S0, 5\% & 134 & 8.79 & 0 & 0.67$^{*}$ & 0.74$^{*}$ & 0 & \textbf{0.66}$^{*}$ & 0.78$^{*}$ & 0 & 0.68$^{*}$ & \textbf{0.72}$^{*}$ & 0 & 0.69$^{*}$ & 0.73$^{*}$ & 0 \\
Muscle S0, 10\% & 135 & 8.52 & 0 & \textbf{0.67}$^{*}$ & 0.79 & 0 & \textbf{0.67}$^{*}$ & 0.80 & 0 & 0.69$^{*}$ & 0.78 & 0 & 0.68$^{*}$ & \textbf{0.77}$^{*}$ & 0 \\
Muscle S0, 40\% & 125 & 8.10 & 0 & \textbf{0.67}$^{*}$ & 0.76$^{*}$ & 0 & 0.68$^{*}$ & 0.78$^{*}$ & 0 & 0.69$^{*}$ & \textbf{0.74}$^{*}$ & 0 & 0.70$^{*}$ & 0.78$^{*}$ & 0 \\
\multicolumn{16}{@{}l}{\it Muscle joint, trips} \\
Muscle S0 & 129 & 8.50 & 0 & \textbf{0.66}$^{*}$ & 0.74$^{*}$ & 0 & 0.67$^{*}$ & 0.73$^{*}$ & 0 & 0.69$^{*}$ & 0.73$^{*}$ & 0 & 0.69$^{*}$ & \textbf{0.72}$^{*}$ & 0 \\
Muscle T0 & 7.57 & 0.594 & 0 & 0.94$^{*}$ & 0.88$^{*}$ & 0 & 0.96$^{*}$ & 0.92 & 0 & \textbf{0.93}$^{*}$ & \textbf{0.77}$^{*}$ & 0 & \textbf{0.93}$^{*}$ & 0.78 & 0 \\
\bottomrule
\end{tabular}
\end{table*}
\space

\section{Proof of Proposition~\ref{prop:plant_p}}
\label{app:plant_p}

(a) In the S setup Equation~\ref{eq:pos_rec} holds exactly for any plant.  The shortfall $\mathbf{s}_j(k+1)$ of Equation~\ref{eq:ps} is the prediction of the model of the law, with the applied input, less the target.  By hypothesis, the input is not clipped.  Take the model of each node, after its projection, as given.  The input of Equation~\ref{eq:law} and the prediction are therefore affine in $\mathbf{v}_{\mathrm{des},j}(k+1)$, in the past measured velocities and inputs of the regressor, and in the constant term.  The model of the node, the damping, and the weight fix their coefficients.  The measured velocity is $\hat{\mathbf{v}}_j(k+1) = \hat{\mathbf{v}}_{p,j}(k+1) + \mathbf{p}_j(k+1)$ by Equation~\ref{eq:ps}, and the target is affine in $\mathbf{e}_j(k)$ by Equation~\ref{eq:vdes}.  So, along the models that the law used, the position error, the measured velocities, and the inputs obey a linear recursion.  The models and the gains fix its coefficients node by node.  The reference, the sampling term, the constant terms of the models, and $\mathbf{p}_j$ drive it, and the plant enters the recursion only through $\mathbf{p}_j$.  By linearity the error is the sum of two responses.  The first is the response to the reference, the sampling term, and the constant terms from the start of the trip with $\mathbf{p}_j = \mathbf{0}$.  The second is the response to $\mathbf{p}_j$ from rest with those set to zero.  The models, the gains, and the start are the same in both, and $\mathbf{p}_j = \mathbf{0}$ makes every prediction exact, so the first part is $\mathbf{e}_{\mathrm{m},j}$.  With the model and the gains held over the trip the coefficients are constant.

(b) For one joint, $\bm{\Xi} = \hat{b}_1^2$, $\mathbf{R} = \varepsilon\hat{b}_1^2$, and $\mathbf{W} = \rho\hat{b}_1^2$, so Equation~\ref{eq:law} yields $\hat{b}_1(1 + \varepsilon + \rho)u(k) = v_{\mathrm{des}}(k+1) - \hat{v}(k) - \hat{b}_2u(k-1) - \hat{h} + \rho\hat{b}_1u(k-1)$, and the model predicts $\hat{v}_p(k+1) = \hat{v}(k) + \hat{b}_1u(k) + \hat{b}_2u(k-1) + \hat{h}$, for $k \ge 1$.  With the transforms written as capitals, $\sum_{k \ge 1}x(k+1)z^{-k} = zX - x(1)$ and $\sum_{k \ge 1}x(k-1)z^{-k} = [X + x(0)]/z$.  The start yields $v_{\mathrm{bd}}(1) = \gamma(1) = p(1) = 0$, and $zV_{\mathrm{des}}$ stands for the transform of $v_{\mathrm{des}}(k+1)$, since $v_{\mathrm{des}}(1)$ is never used.  The law and the prediction then yield
\begin{gather*}
\hat{b}_1D_u(z)U = z\Big[zV_{\mathrm{des}} - \hat{V} - \frac{\hat{h}}{z - 1}\Big] - \hat{b}_1(\hat{z}_s - \rho)\,u(0), \\
(z - 1)\hat{V} = \hat{b}_1\Big(1 + \frac{\hat{z}_s}{z}\Big)U + \frac{\hat{b}_1\hat{z}_s}{z}\,u(0) + \frac{\hat{h}}{z - 1} + zP + \hat{v}(1).
\end{gather*}
Eliminating $U$, and using $D_u(z) - z - \hat{z}_s = (\varepsilon + \rho)z - \rho$, yields
\begin{multline*}
D_T(z)\hat{V} = zD_u(z)P + z(z + \hat{z}_s)V_{\mathrm{des}} + [(\varepsilon + \rho)z - \rho]\frac{\hat{h}}{z - 1} \\
+ D_u(z)\,\hat{v}(1) + \hat{b}_1[(\varepsilon + \rho)\hat{z}_s + \rho]\,u(0).
\end{multline*}
The position loop yields $(z - 1)E = T_sz(V_{\mathrm{bd}} - \hat{V}) + T_s\hat{v}(1) + e(1)$ and $zV_{\mathrm{des}} = z(V_{\mathrm{bd}} + \Gamma) + cE/T_s$.  Eliminating $\hat{V}$ and $V_{\mathrm{des}}$, and using $D_T(z) - z(z + \hat{z}_s) = (z - 1)[(\varepsilon + \rho)z - \rho]$ and $D_T(z) - zD_u(z) = -[(\varepsilon + \rho)z - \rho]$, yields
\begin{multline*}
\Phi_c(z)E = T_sz[(\varepsilon + \rho)z - \rho]\Big[(z - 1)V_{\mathrm{bd}} - \frac{\hat{h}}{z - 1}\Big] \\
- T_sz^2(z + \hat{z}_s)\Gamma - T_sz^2D_u(z)P + D_T(z)\,e(1) \\
- T_s[(\varepsilon + \rho)z - \rho]\,\hat{v}(1) - T_s\hat{b}_1[(\varepsilon + \rho)\hat{z}_s + \rho]\,z\,u(0),
\end{multline*}
which is Equation~\ref{eq:hp} and the form of $E_{\mathrm{m},j}$.  Neither $\hat{b}_1$ nor $\hat{h}$ enters $H_p$, and solving for $U$ and $\hat{V}$ yields the same denominator $\Phi_c$.  If the roots of $\Phi_c$ lie inside the unit circle, $h_p$ is summable, and $e_j(k) - e_{\mathrm{m},j}(k) = \sum_{i=1}^{k} h_p(k - i)\,p_j(i)$, so $|e_j(k) - e_{\mathrm{m},j}(k)| \le \|h_p\|_1\max_{i \le k}|p_j(i)|$ for every $k \ge 1$.  Since $h_p(0) = -T_s$, $p_j(k)$ acts on $e_j(k)$ in the same sample.  At $z = 1$, $D_u(1) = 1 + \varepsilon + \hat{z}_s$ and $\Phi_c(1) = c\,(1 + \hat{z}_s)$, which yields the static gain.

Corollary~\ref{cor:robust} follows.  With the model decoupled at joint $l$, the rows $l$ of $\bm{\Xi}$, $\mathbf{R}$, and $\mathbf{W}$ are $\hat{b}_1^2$, $\varepsilon\tr\bm{\Xi}/n$, and $\rho\hat{b}_1^2$ on the diagonal and zero elsewhere.  Joint $l$ thus obeys part (b) with $\varepsilon_l$ in place of $\varepsilon$.  With the projection inactive, the model of Equation~\ref{eq:ps} is the unprojected model of Theorem~2b of~\cite{r-m:beigi-2026-2}, so $|p_j(i)| \le \|\mathbf{p}_j(i)\| \le \eta_j$ for $i > N_0$.  Split the sum of part (b) at $N_0$.  The samples $i > N_0$ contribute at most $\|h_p\|_1\eta_j$, and the samples $i \le N_0$ contribute the last term of Equation~\ref{eq:robust}, whose weights $|h_p(k - i)|$ decay with the roots of $\Phi_c$ as $k$ grows.

\section{The Learning Layers as Commissioned}
\label{app:bf-comm}

This appendix adds to the commissioning of the two learning layers in Appendix~\ref{app:setup} what the commissioning found and when it ran.
The extension past the edges of a grid may take the phase lead and the cutoff past them and the learning gain below the grid.  The learning gain, however, stays at most the largest of its grid.  This cap is 0.2 for the learned reference offset on the Pelican, the PUMA 560, the Delta robot, and the muscle joint, 0.1 on the six-link chains, and 0.6 for the correction.  %
On the PUMA 560 with differenced velocities, the learning gain had been extended past its grid, to 0.8.  It had then made the ELSTR+ref end above 0.5~rad on one seed each of the repeated task, the changing trips, and the changing tempo.  The four tuning seeds had not shown this.  %
Held at 0.2, the medians of the ELSTR+ref changed there by $-13$\% to $+2$\% against those at 0.8.  Of the 13 setups commissioned at the time, the cap of the learning gain changed the setting of that one only.  %
With the cap of the learning gain, no seed of the ELSTR+ref or the H-ELSTR+ref ended above 0.5~rad on the Pelican, the PUMA 560, the Delta robot, or the muscle joint.  %
Measured by the error of the final 5\% of the repetitions, not by single lost repetitions, the members with a learning layer ended above 0.5~rad only on the six-link chains.  The ELSTR+ref did so on 6 seeds in three conditions of the serial chain at N1.  The ELSTR+rc did so on 13 seeds in six conditions, five of them of that chain at N1.  The H-ELSTR+ref and the H-ELSTR+rc did so on no seed.  %

The two layers were commissioned on 8 and 9 November 2026 on 13 of the 16 setups.  The commissioning ran on the ELSTR with the weight $\mathbf{W} = \rho\bm{\Xi}$ of Equation~\ref{eq:law} and the cap of its position gain from the position loop (Appendix~\ref{app:setup}).  The six-link chains at N0 take the settings commissioned at N1, and the settings were kept since, except on the muscle joint with a velocity sensor, as described at the end of this paragraph.  %
That was before the law could take the backward difference of the reference (Section~\ref{sec:repeat}).  The law now takes it on the Pelican, the PUMA 560, and the muscle joint with differenced velocities (Table~\ref{tab:app_setups}).  There the settings of the layers were commissioned on the regulator before that change.  %
Consider the score of that commissioning over repetitions 21 to 30 on the tuning seeds, where the velocity is differenced.  In it the ELSTR alone had 2.3 to 9.2 times the error of the ELSTR+ref on the Pelican, the PUMA 560, and the Delta robot at both sample periods.  The cutoffs of the learned reference offset there were 10 to 51.2~Hz.  On the muscle joint the ELSTR alone had 1.8 times that error, with a cutoff of 5~Hz.  %
The ELSTR+rc differed there from the ELSTR alone by $-4$\% to $+7$\%.  Its learning gains were 0.025 and 0.05, below its grid, and 0.1 on the Delta robot at 2~ms, as the noise of its residual leads one to expect (Section~\ref{sec:rescorr}).  On the muscle joint, with 0.1, it had 0.58 of the error of the ELSTR.  %
On the Pelican the law with the backward difference of the reference has since removed most of what the learned reference offset learned there (Section~\ref{sec:repeat}).
The muscle joint with a velocity sensor had kept the settings of 18 October 2026, and its layers were commissioned again on the current law on 22 November 2026, in the same way.
Its learned reference offset moved from the learning gain 0.1, the lead 3, and the cutoff 2~Hz to 0.2, 1, and 2~Hz.  Its correction kept 0.6 and 2~Hz, and its median errors at $R_f$ were the same to three significant digits.  %

\section{Further Checks of the Learning Layers}
\label{app:bf-checks}

This appendix checks three choices behind the counts of Section~\ref{sec:results}, on the stored results and one rerun of the runs of Table~\ref{tab:pB_split}.  They are the pooling of the 70 conditions, the window of the final error, and the comparison of the H-ELSTR with a layer with the ELSTR.  It also lists the test set of every condition and the iteration matrices of the two layers that Section~\ref{sec:rescorr} summarizes.  It treats the changing tempo on the PUMA 560 as a case of the trade-off of Section~\ref{sec:trips}.  It then reports the correlation of successive trips and the uncertainty of the lost repetitions, and every condition of the base commissioned jointly of Section~\ref{sec:joint}.  %

\begin{table*}[!t]\centering\scriptsize
\caption{The iteration matrices of the two learning layers on a trip of $N$ samples, with the reference at the samples 1 to $N + 1$, on the five setups with differenced velocities.  They use the model of one joint of Equation~\ref{eq:tg}, with the sampling zero, an exact model in the law, the damping and the weight of the setup, and no clip.  The zero-phase filters are those of the code, as matrices with their ends, and the settings are those of Table~\ref{tab:app_setups}.  About its fixed point, the mean correction iterates $\mathbf{b} \mapsto (\mathbf{I} - \phi_b \mathbf{Q}_b \mathbf{G}_c)\mathbf{b}$.  The mean learned reference offset iterates $\mathbf{d} \mapsto \mathbf{Q}(\mathbf{I} - \phi_d \mathbf{S}_{\nu}\mathbf{G}_{d,c})\mathbf{d}$, with the shift $\mathbf{S}_{\nu}$ by the lead holding the last value and $\mathbf{d}(1)$ reset to 0.  Both act on the $N$ samples that enter the trip.  Here $\mathbf{Q}$, $\mathbf{Q}_b$, $\mathbf{G}_c$, and $\mathbf{G}_{d,c}$ are the $N \times N$ matrices of $Q$, $Q_b$, and of $G$ and $G_d$ at the gain $c$.  $r$: the spectral radius, the largest modulus of an Eigenvalue.  $\mathbf{A}$: the iteration matrix of a layer, which maps the departure of its mean from its fixed point in one trip to that in the next.  $\|\mathbf{A}^k\|$: the induced 2-norm of $k$ iterations, the largest factor by which $k$ trips can enlarge the departure from the fixed point, so below 1 it shrinks.  $R_f$: the repetitions of the repeated task of the setup.  Each entry is the largest over the gains $c$ of its row, 0.30 to 0.80 in steps of 0.05.  The second row of a setup takes the range of the gains held over the last 20 repetitions of the ten seeds of Table~\ref{tab:pB_split}, not stored for the Delta robot at 2~ms and the muscle joint.}
\label{tab:pB_bf_iter}
\setlength{\tabcolsep}{3pt}
\begin{tabular}{@{}lrrlrrrrrrr@{}}
\toprule
 & & & & \multicolumn{4}{c}{Correction (+rc)} & \multicolumn{3}{c}{Learned reference offset (+ref)} \\
\cmidrule(lr){5-8}\cmidrule(l){9-11}
Setup & $N$ & $R_f$ & $c$ & $r$ & $\|\mathbf{A}\|$ & $\|\mathbf{A}^{R_f}\|$ & $\|\mathbf{A}^{1000}\|$ & $r$ & $\|\mathbf{A}\|$ & $\|\mathbf{A}^{R_f}\|$ \\
\midrule
Pelican & 746 & 120 & 0.30--0.80 & 1.0070 & 1.037 & 11.4 & $8.2{\cdot}10^{3}$ & 0.811 & 1.144 & $7.5{\cdot}10^{-11}$ \\
 &  &  & 0.3975 & 1.0069 & 1.032 & 9.65 & $6.7{\cdot}10^{3}$ & 0.810 & 1.109 & $7.5{\cdot}10^{-11}$ \\
PUMA 560 & 1106 & 60 & 0.30--0.80 & $1 + 3.7{\cdot}10^{-4}$ & 1.010 & 1.61 & 12.7 & 0.800 & 1.279 & $2.5{\cdot}10^{-6}$ \\
 &  &  & 0.403--0.422 & $1 + 6.4{\cdot}10^{-6}$ & 1.007 & 1.40 & 8.11 & 0.800 & 1.258 & $2.5{\cdot}10^{-6}$ \\
Delta 1 ms & 400 & 60 & 0.30--0.80 & 1.0149 & 1.088 & 11.7 & $1.7{\cdot}10^{7}$ & 0.794 & 1.166 & $1.5{\cdot}10^{-6}$ \\
 &  &  & 0.342--0.381 & 1.0147 & 1.073 & 10.7 & $1.4{\cdot}10^{7}$ & 0.794 & 1.154 & $1.5{\cdot}10^{-6}$ \\
Delta 2 ms & 200 & 60 & 0.30--0.80 & 1.0300 & 1.198 & 32.7 & $4.2{\cdot}10^{13}$ & 0.811 & 0.990 & $6.1{\cdot}10^{-6}$ \\
Muscle & 460 & 60 & 0.30--0.80 & 1.0011 & 1.039 & 3.90 & 102 & 0.786 & 1.260 & $2.0{\cdot}10^{-6}$ \\
\bottomrule
\end{tabular}
\end{table*}
\space
\begin{table*}[!t]\centering\scriptsize
\caption{The comparisons of Table~\ref{tab:pB_summary} by setup, the robot with its sensing and its sample period, over the 70 conditions of Section~\ref{sec:results}.  The error of a seed is the mean of its final 5\% of the repetitions.  A ratio X/Y of a condition is the median over its seeds of the per-seed ratio of the error of X to that of Y, so below 1 X tracked better.  The ratio of a setup is the median of these ratios over its conditions.  W/L/T counts the conditions where X was significantly better, worse, or neither, by the paired signed-rank test on the per-seed errors.  The test is corrected by Holm\textquotesingle s method over the test set of the condition (Tables~\ref{tab:pB_bf_holm_a} and~\ref{tab:pB_bf_holm_b}), as in Section~\ref{sec:results}, and not again per setup.  Designators as in Table~\ref{tab:pB_designators}.  The two best members, L/E/H and E/H+ref/rc, are chosen after the runs, by their median on the same seeds, which favors them.  N0, N1: the noise levels of the idealized chains.  S0, T0, G0: a velocity differenced from the encoder, a velocity sensor, and gyros.}
\label{tab:pB_bf_setup}
\setlength{\tabcolsep}{2.2pt}
\begin{tabular}{@{}lrrrrrrrrrrrrr@{}}
\toprule
 & & \multicolumn{2}{c}{E+ref vs.\ E} & \multicolumn{2}{c}{E+rc vs.\ E} & \multicolumn{2}{c}{E+ref vs.\ L} & \multicolumn{2}{c}{E/H+ref/rc vs.\ L/E/H} & \multicolumn{2}{c}{E vs.\ ILC} & \multicolumn{2}{c}{E/H+ref/rc vs.\ ILC} \\
\cmidrule(lr){3-4}\cmidrule(lr){5-6}\cmidrule(lr){7-8}\cmidrule(lr){9-10}\cmidrule(lr){11-12}\cmidrule(lr){13-14}
Setup & Cond. & W/L/T & ratio & W/L/T & ratio & W/L/T & ratio & W/L/T & ratio & W/L/T & ratio & W/L/T & ratio \\
\midrule
Six-link, N0 & 2 & 2/0/0 & 0.67 & 2/0/0 & 0.63 & 2/0/0 & 0.63 & 2/0/0 & 0.61 & 0/0/2 & 0.999 & 2/0/0 & 0.61 \\
Six-link, N1 & 6 & 2/0/4 & 0.69 & 0/0/6 & 0.76 & 2/0/4 & 0.73 & 6/0/0 & 0.59 & 5/0/1 & 0.85 & 6/0/0 & 0.46 \\
Six-link abs., N0 & 2 & 1/0/1 & 0.93 & 1/0/1 & 0.99 & 1/1/0 & 1.05 & 0/1/1 & 1.08 & 2/0/0 & 0.17 & 2/0/0 & 0.16 \\
Six-link abs., N1 & 6 & 6/0/0 & 0.87 & 3/0/3 & 0.92 & 4/0/2 & 0.90 & 6/0/0 & 0.94 & 6/0/0 & 0.39 & 6/0/0 & 0.33 \\
Pelican, S0 & 6 & 0/4/2 & 1.06 & 0/2/4 & 1.02 & 4/0/2 & 0.42 & 1/2/3 & 1.02 & 6/0/0 & 0.13 & 6/0/0 & 0.14 \\
Pelican, T0 & 6 & 3/1/2 & 0.99 & 4/0/2 & 0.98 & 0/5/1 & 1.10 & 0/5/1 & 1.09 & 6/0/0 & 0.45 & 6/0/0 & 0.43 \\
Pelican, G0 & 2 & 2/0/0 & 0.94 & 1/0/1 & 0.98 & 1/0/1 & 0.98 & 1/0/1 & 0.98 & 2/0/0 & 0.75 & 2/0/0 & 0.70 \\
PUMA 560, S0 & 6 & 5/0/1 & 0.59 & 5/0/1 & 0.68 & 5/1/0 & 0.64 & 5/1/0 & 0.65 & 6/0/0 & 0.13 & 6/0/0 & 0.092 \\
PUMA 560, T0 & 6 & 2/1/3 & 0.99 & 1/2/3 & 1.003 & 0/5/1 & 1.10 & 0/5/1 & 1.10 & 6/0/0 & 0.25 & 6/0/0 & 0.27 \\
PUMA 560, G0 & 2 & 2/0/0 & 0.85 & 0/1/1 & 1.01 & 2/0/0 & 0.86 & 2/0/0 & 0.85 & 2/0/0 & 0.28 & 2/0/0 & 0.24 \\
Delta 1 ms, S0 & 6 & 6/0/0 & 0.21 & 0/4/2 & 1.02 & 6/0/0 & 0.22 & 6/0/0 & 0.22 & 6/0/0 & 0.41 & 6/0/0 & 0.077 \\
Delta 1 ms, T0 & 6 & 0/0/6 & 1.0002 & 0/0/6 & 1.0002 & 0/6/0 & 1.19 & 0/6/0 & 1.19 & 6/0/0 & 0.87 & 6/0/0 & 0.87 \\
Delta 2 ms, S0 & 2 & 2/0/0 & 0.22 & 0/2/0 & 1.10 & 2/0/0 & 0.21 & 2/0/0 & 0.22 & 2/0/0 & 0.60 & 2/0/0 & 0.13 \\
Delta 2 ms, T0 & 5 & 2/0/3 & 0.9997 & 0/0/5 & 0.9997 & 0/5/0 & 1.17 & 0/5/0 & 1.17 & 4/1/0 & 0.73 & 4/1/0 & 0.73 \\
Muscle, S0 & 5 & 5/0/0 & 0.57 & 5/0/0 & 0.54 & 5/0/0 & 0.62 & 5/0/0 & 0.59 & 0/5/0 & 6.27 & 0/5/0 & 3.37 \\
Muscle, T0 & 2 & 1/0/1 & 0.99 & 0/0/2 & 1.01 & 0/2/0 & 1.09 & 0/2/0 & 1.08 & 1/1/0 & 0.85 & 1/1/0 & 0.82 \\
\midrule
All & 70 & 41/6/23 & 0.95 & 22/11/37 & 0.999 & 34/25/11 & 0.89 & 36/27/7 & 0.96 & 60/7/3 & 0.42 & 63/7/0 & 0.33 \\
\bottomrule
\end{tabular}
\end{table*}
\space
\begin{table}[!t]\centering\scriptsize
\caption{The first repetitions of the H-ELSTR with a learning layer against the H-ELSTR alone, on the 54 conditions whose task changes, first part (the second is Table~\ref{tab:pB_bf_htrans_b}).  H-ELSTR: its error summed over the first 20 repetitions (early) and the largest error of any repetition after the first (worst), each the median over the seeds, in mrad.  H+ref/H: the median over the seeds of the per-seed ratio of the early error, or the worst repetition, of the H-ELSTR+ref to that of the H-ELSTR.  Below 1 the H-ELSTR+ref is better.  H+rc/H: the same for the H-ELSTR+rc.  An asterisk marks $p < 0.05$ in the paired signed-rank test after Holm\textquotesingle s correction over the 54 conditions, one test set per column.  The members with a learning layer are those of Table~\ref{tab:pB_trans}, and the H-ELSTR is that of the campaign, on the same seeds.}
\label{tab:pB_bf_htrans_a}
\setlength{\tabcolsep}{3pt}
\begin{tabular}{@{}lrrrrrr@{}}
\toprule
 & \multicolumn{2}{c}{H-ELSTR (mrad)} & \multicolumn{2}{c}{H+ref/H} & \multicolumn{2}{c}{H+rc/H} \\
\cmidrule(lr){2-3}\cmidrule(lr){4-5}\cmidrule(l){6-7}
Condition & early & worst & early & worst & early & worst \\
\midrule
\multicolumn{7}{@{}l}{\it Changing trips} \\
Six-link N0 & 1151 & 91.9 & 0.90$^{*}$ & 0.87 & 0.90$^{*}$ & 0.88 \\
Six-link N1 & 1579 & 131 & 0.96 & 1.05 & 0.96 & 0.89 \\
Six-link abs. N0 & 419 & 62.1 & 1.01 & 0.64$^{*}$ & 1.04 & 1.01 \\
Six-link abs. N1 & 753 & 102 & 0.92$^{*}$ & 0.59$^{*}$ & 1.01 & 1.17 \\
Pelican S0 & 7.31 & 1.11 & 1.02 & 0.81$^{*}$ & 1.02$^{*}$ & 0.99 \\
Pelican T0 & 2.81 & 0.179 & 0.98$^{*}$ & 0.95 & 0.99$^{*}$ & 0.98 \\
Pelican G0 & 1.96 & 0.138 & 0.96$^{*}$ & 0.97 & 0.99 & 0.996 \\
PUMA 560 S0 & 2.80 & 0.274 & 0.78$^{*}$ & 0.87 & 0.92$^{*}$ & 0.94 \\
PUMA 560 T0 & 1.51 & 0.091 & 0.99$^{*}$ & 0.98 & 0.997 & 0.98 \\
PUMA 560 G0 & 0.929 & 0.058 & 0.93$^{*}$ & 0.94$^{*}$ & 1.01$^{*}$ & 1.04 \\
Delta S0 & 1.78 & 0.103 & 0.41$^{*}$ & 0.81$^{*}$ & 0.97$^{*}$ & 0.97$^{*}$ \\
Delta T0 & 0.323 & 0.019 & 1.0005$^{*}$ & 1.0000 & 1.0001 & 1.0004 \\
Delta 2 ms S0 & 6.68 & 0.387 & 0.42$^{*}$ & 0.81$^{*}$ & 0.99$^{*}$ & 1.003 \\
Delta 2 ms T0 & 0.949 & 0.071 & 0.999 & 0.997 & 1.0000 & 0.996 \\
\multicolumn{7}{@{}l}{\it Task families} \\
Six-link N1 & 1573 & 130 & 0.88 & 0.97 & 0.89 & 1.03 \\
Six-link abs. N1 & 693 & 94.7 & 0.89$^{*}$ & 0.52$^{*}$ & 0.94 & 0.75 \\
Pelican S0 & 6.68 & 1.08 & 1.03$^{*}$ & 0.81$^{*}$ & 1.03$^{*}$ & 0.95$^{*}$ \\
Pelican T0 & 2.73 & 0.171 & 0.99$^{*}$ & 0.999 & 0.99$^{*}$ & 0.99 \\
PUMA 560 S0 & 2.84 & 0.261 & 0.82$^{*}$ & 1.11 & 0.92 & 1.16 \\
PUMA 560 T0 & 1.48 & 0.090 & 0.99$^{*}$ & 0.99 & 0.99$^{*}$ & 0.996 \\
Delta S0 & 1.71 & 0.101 & 0.40$^{*}$ & 0.83$^{*}$ & 0.98$^{*}$ & 0.99 \\
Delta T0 & 0.320 & 0.018 & 1.0004 & 0.9997 & 1.0001 & 1.0001 \\
\multicolumn{7}{@{}l}{\it Changing payload} \\
Six-link N1 & 1480 & 139 & 0.93 & 1.09 & 0.85 & 1.03 \\
Six-link abs. N1 & 630 & 96.1 & 0.86$^{*}$ & 0.60$^{*}$ & 0.89 & 0.91 \\
Pelican S0 & 10.8 & 1.73 & 1.02 & 0.97 & 1.01 & 0.94 \\
Pelican T0 & 4.93 & 0.657 & 1.02$^{*}$ & 1.08$^{*}$ & 1.001 & 0.997 \\
PUMA 560 S0 & 3.32 & 0.275 & 0.91 & 1.02 & 0.998 & 1.02 \\
PUMA 560 T0 & 1.65 & 0.100 & 0.99$^{*}$ & 1.03 & 0.998 & 1.06 \\
Delta S0 & 2.00 & 0.111 & 0.35$^{*}$ & 0.81$^{*}$ & 0.97$^{*}$ & 0.98 \\
Delta T0 & 0.319 & 0.018 & 1.0003 & 0.999 & 1.0001 & 1.0004 \\
\bottomrule
\end{tabular}
\end{table}
\space
\begin{table}[!t]\centering\scriptsize
\caption{The first repetitions of the H-ELSTR with a learning layer against the H-ELSTR alone, second part, with the columns and the measures of Table~\ref{tab:pB_bf_htrans_a}.}
\label{tab:pB_bf_htrans_b}
\setlength{\tabcolsep}{3pt}
\begin{tabular}{@{}lrrrrrr@{}}
\toprule
 & \multicolumn{2}{c}{H-ELSTR (mrad)} & \multicolumn{2}{c}{H+ref/H} & \multicolumn{2}{c}{H+rc/H} \\
\cmidrule(lr){2-3}\cmidrule(lr){4-5}\cmidrule(l){6-7}
Condition & early & worst & early & worst & early & worst \\
\midrule
\multicolumn{7}{@{}l}{\it Drifting friction} \\
Six-link N1 & 1629 & 121 & 0.88 & 1.12 & 0.88 & 1.15 \\
Six-link abs. N1 & 681 & 117 & 0.85$^{*}$ & 0.49$^{*}$ & 0.91 & 0.84 \\
Pelican S0 & 8.61 & 1.21 & 0.95 & 0.79 & 0.99 & 0.995 \\
Pelican T0 & 2.89 & 0.182 & 0.97$^{*}$ & 0.98 & 0.99$^{*}$ & 0.99$^{*}$ \\
PUMA 560 S0 & 3.36 & 0.358 & 0.76 & 0.70 & 0.91 & 0.95 \\
PUMA 560 T0 & 1.54 & 0.093 & 0.99$^{*}$ & 0.99 & 0.99$^{*}$ & 0.99 \\
Delta S0 & 2.04 & 0.113 & 0.36$^{*}$ & 0.79$^{*}$ & 0.97$^{*}$ & 0.96 \\
Delta T0 & 0.322 & 0.018 & 1.0003 & 1.0000 & 0.9999 & 0.998 \\
\multicolumn{7}{@{}l}{\it Changing tempo} \\
Six-link N1 & 1366 & 130 & 0.86 & 1.07 & 0.88 & 0.90 \\
Six-link abs. N1 & 717 & 103 & 0.92 & 0.62$^{*}$ & 0.98 & 1.09 \\
Pelican S0 & 12.6 & 1.27 & 1.03$^{*}$ & 1.05 & 1.02 & 0.99 \\
Pelican T0 & 3.14 & 0.236 & 1.001 & 0.98 & 0.995$^{*}$ & 0.96 \\
PUMA 560 S0 & 7.19 & 2.03 & 1.11 & 0.92 & 1.001 & 0.99 \\
PUMA 560 T0 & 4.06 & 1.92 & 1.14$^{*}$ & 0.99 & 1.31$^{*}$ & 1.01 \\
Delta S0 & 2.00 & 0.111 & 0.53$^{*}$ & 0.88$^{*}$ & 0.98$^{*}$ & 0.997 \\
Delta T0 & 0.332 & 0.020 & 1.001 & 0.9995 & 1.0001 & 1.0001 \\
\multicolumn{7}{@{}l}{\it Size of the change} \\
Delta 2 ms T0, 5\% & 0.939 & 0.072 & 0.999$^{*}$ & 0.999 & 0.999 & 0.99 \\
Delta 2 ms T0, 10\% & 0.942 & 0.072 & 0.999$^{*}$ & 0.997 & 0.999 & 0.99 \\
Delta 2 ms T0, 40\% & 0.963 & 0.071 & 0.999$^{*}$ & 0.998 & 0.9997 & 0.996 \\
Muscle S0, 5\% & 135 & 8.78 & 0.66$^{*}$ & 0.74$^{*}$ & 0.68$^{*}$ & 0.73$^{*}$ \\
Muscle S0, 10\% & 133 & 8.61 & 0.66$^{*}$ & 0.78 & 0.69$^{*}$ & 0.76$^{*}$ \\
Muscle S0, 40\% & 126 & 8.17 & 0.67$^{*}$ & 0.76$^{*}$ & 0.69$^{*}$ & 0.77$^{*}$ \\
\multicolumn{7}{@{}l}{\it Muscle joint, trips} \\
Muscle S0 & 130 & 8.58 & 0.66$^{*}$ & 0.72$^{*}$ & 0.68$^{*}$ & 0.74$^{*}$ \\
Muscle T0 & 7.65 & 0.668 & 0.94$^{*}$ & 0.84$^{*}$ & 0.91$^{*}$ & 0.69$^{*}$ \\
\bottomrule
\end{tabular}
\end{table}
\space
\begin{table*}[!t]\centering\scriptsize
\caption{The base commissioned jointly, every condition of Table~\ref{tab:pB_neweps}: the median error (mrad) of the ELSTR alone on the old and the new base, and the ratios.  $N_s$: the number of seeds.  The error of a seed is the mean of its final 5\% of the $R_f$ repetitions of the other tables, on their seeds.  A ratio X/Y of a condition is the median over its seeds of the per-seed ratio of the error of X to that of Y.  Below 1, X tracked better, and the ratio is printed with more digits where two would round to 1.00.  An asterisk marks a significant difference ($p < 0.05$) by the paired signed-rank test on the per-seed errors, with Holm\textquotesingle s correction over the 25 conditions of each column.  E+ref/E+I compares the two fixes of the old base, the learning layer and the integral action.  Designators and bases as in Table~\ref{tab:pB_neweps}.  Lost: the repetitions up to $R_f$, repetition 0 included, with an error above 0.5~rad, summed over the seeds.  The counts are those of the six members on the new base and of E+I, with the number of seeds on which they fell.}
\label{tab:pB_bf_neweps}
\setlength{\tabcolsep}{3pt}
\begin{tabular*}{\textwidth}{@{\extracolsep{\fill}}lrrrrrrrrrrrr@{}}
\toprule
 & & & \multicolumn{2}{c}{E (mrad)} & \multicolumn{6}{c}{Ratios} & \multicolumn{2}{c}{Lost} \\
\cmidrule(lr){4-5}\cmidrule(lr){6-11}\cmidrule(lr){12-13}
Condition & $N_s$ & $R_f$ & old & new & E new/old & E+ref/E new & E+rc/E new & E+ref/E old & E+I/E & E+ref/E+I & new & E+I \\
\midrule
\multicolumn{13}{@{}l}{\it Pelican, S0, $\varepsilon$ $10^{-4}$ $\to$ $10^{-3}$} \\
Nominal task & 50 & 120 & 0.048 & 0.049 & 1.02$^{*}$ & 0.997 & 0.98$^{*}$ & 0.996 & 1.01$^{*}$ & 0.99$^{*}$ & 0 & 0 \\
Changing trips & 20 & 60 & 0.119 & 0.120 & 0.99 & 1.05$^{*}$ & 1.08$^{*}$ & 1.03$^{*}$ & 0.78$^{*}$ & 1.35$^{*}$ & 0 & 0 \\
Task families & 20 & 60 & 0.097 & 0.103 & 1.04 & 1.01 & 1.06$^{*}$ & 1.07$^{*}$ & 0.79$^{*}$ & 1.34$^{*}$ & 0 & 0 \\
Changing payload & 20 & 60 & 0.478 & 0.477 & 0.99 & 1.11$^{*}$ & 1.14$^{*}$ & 1.09 & 0.88$^{*}$ & 1.23$^{*}$ & 0 & 0 \\
Drifting friction & 20 & 60 & 0.164 & 0.165 & 0.999 & 1.07$^{*}$ & 1.10$^{*}$ & 1.05$^{*}$ & 0.70$^{*}$ & 1.52$^{*}$ & 0 & 0 \\
Changing tempo & 20 & 60 & 0.460 & 0.466 & 0.97 & 1.14$^{*}$ & 1.16$^{*}$ & 1.09$^{*}$ & 0.90$^{*}$ & 1.20$^{*}$ & 0 & 0 \\
\multicolumn{13}{@{}l}{\it PUMA 560, S0, $\varepsilon$ 0.1 $\to$ $10^{-4}$} \\
Nominal task & 50 & 60 & 0.121 & 0.058 & 0.48$^{*}$ & 0.997 & 0.99 & 0.51$^{*}$ & 0.60$^{*}$ & 0.83$^{*}$ & 0 & 0 \\
Changing trips & 20 & 60 & 0.133 & 0.066 & 0.51$^{*}$ & 0.99 & 1.01 & 0.57$^{*}$ & 0.69$^{*}$ & 0.80$^{*}$ & 0 & 0 \\
Task families & 20 & 120 & 0.119 & 0.064 & 0.54$^{*}$ & 0.996 & 0.99 & 0.57$^{*}$ & 0.63$^{*}$ & 0.91$^{*}$ & 0 & 0 \\
Changing payload & 20 & 60 & 0.143 & 0.088 & 0.61$^{*}$ & 0.99 & 1.05$^{*}$ & 0.67$^{*}$ & 0.58$^{*}$ & 1.16$^{*}$ & 0 & 1 (1) \\
Drifting friction & 20 & 60 & 0.127 & 0.073 & 0.58$^{*}$ & 0.9999 & 1.02 & 0.61$^{*}$ & 0.59$^{*}$ & 0.97 & 0 & 0 \\
Changing tempo & 20 & 60 & 0.451 & 0.433 & 0.81 & 0.97 & 1.55 & 1.04 & 0.84$^{*}$ & 1.32$^{*}$ & 0 & 0 \\
\multicolumn{13}{@{}l}{\it Delta, 1 ms, S0, $\varepsilon$ 1 $\to$ 0.01} \\
Nominal task & 20 & 60 & 0.097 & 0.0089 & 0.093$^{*}$ & 0.99$^{*}$ & 0.997 & 0.18$^{*}$ & 0.30$^{*}$ & 0.59$^{*}$ & 0 & 0 \\
Changing trips & 20 & 60 & 0.089 & 0.0093 & 0.11$^{*}$ & 0.99$^{*}$ & 0.999 & 0.26$^{*}$ & 0.30$^{*}$ & 0.88$^{*}$ & 0 & 0 \\
Task families & 20 & 60 & 0.087 & 0.0089 & 0.10$^{*}$ & 0.99$^{*}$ & 0.999 & 0.23$^{*}$ & 0.30$^{*}$ & 0.77$^{*}$ & 0 & 0 \\
Changing payload & 20 & 60 & 0.103 & 0.0094 & 0.093$^{*}$ & 0.99 & 1.01 & 0.19$^{*}$ & 0.30$^{*}$ & 0.64$^{*}$ & 0 & 0 \\
Drifting friction & 20 & 60 & 0.102 & 0.010 & 0.100$^{*}$ & 1.0004 & 1.01$^{*}$ & 0.19$^{*}$ & 0.28$^{*}$ & 0.66$^{*}$ & 0 & 0 \\
Changing tempo & 20 & 60 & 0.098 & 0.0093 & 0.097$^{*}$ & 0.99$^{*}$ & 0.9999 & 0.49$^{*}$ & 0.31$^{*}$ & 1.60$^{*}$ & 0 & 0 \\
\multicolumn{13}{@{}l}{\it Delta, 2 ms, S0, $\varepsilon$ 1 $\to$ 0.01} \\
Nominal task & 20 & 60 & 0.354 & 0.035 & 0.097$^{*}$ & 0.95$^{*}$ & 0.96$^{*}$ & 0.18$^{*}$ & 0.52$^{*}$ & 0.35$^{*}$ & 0 & 0 \\
Changing trips & 20 & 60 & 0.328 & 0.036 & 0.11$^{*}$ & 0.97$^{*}$ & 0.97$^{*}$ & 0.25$^{*}$ & 0.52$^{*}$ & 0.48$^{*}$ & 0 & 0 \\
\multicolumn{13}{@{}l}{\it Muscle joint, S0, $\varepsilon$ $10^{-3}$ $\to$ 1} \\
Nominal task & 50 & 60 & 6.93 & 5.33 & 0.78$^{*}$ & 0.27$^{*}$ & 0.39$^{*}$ & 0.56$^{*}$ & 0.64$^{*}$ & 0.88$^{*}$ & 159 (1) & 62 (3) \\
Changing trips, 20\% & 20 & 60 & 6.75 & 4.86 & 0.71$^{*}$ & 0.33$^{*}$ & 0.42$^{*}$ & 0.57$^{*}$ & 0.59$^{*}$ & 0.94$^{*}$ & 6 (1) & 0 \\
Changing trips, 5\% & 20 & 60 & 6.83 & 5.15 & 0.74$^{*}$ & 0.31$^{*}$ & 0.40$^{*}$ & 0.55$^{*}$ & 0.61$^{*}$ & 0.86$^{*}$ & 0 & 0 \\
Changing trips, 10\% & 20 & 60 & 6.67 & 5.03 & 0.77$^{*}$ & 0.29$^{*}$ & 0.40$^{*}$ & 0.60$^{*}$ & 0.67$^{*}$ & 0.92$^{*}$ & 0 & 0 \\
Changing trips, 40\% & 20 & 60 & 6.11 & 4.41 & 0.73$^{*}$ & 0.37$^{*}$ & 0.43$^{*}$ & 0.62$^{*}$ & 0.63$^{*}$ & 0.95$^{*}$ & 0 & 0 \\
\bottomrule
\end{tabular*}
\end{table*}
\space
\begin{table*}[!t]\centering\scriptsize
\caption{The test sets of the 70 conditions and the adjusted $p$ of the three main comparisons of Table~\ref{tab:pB_summary}, first part (the second is Table~\ref{tab:pB_bf_holm_b}).  Test set: the set of conditions over which Holm\textquotesingle s correction runs.  The test sets are those of Appendix~\ref{app:setup}: trips (the changing trips), pay.+drift (the payload and the drifting friction), tempo, and gyro+2 ms (the repeated tasks with gyros and those of the Delta robot at 2~ms).  Fam.+rep.\ holds the task families with the identically repeated tasks of the six-link chains, the Pelican, the PUMA 560, and the Delta robot at 1~ms with S0 and T0.  Muscle holds the muscle joint, repeated and under changing trips, and the size of the change on it and on the Delta robot at 2~ms.  $m$: the number of tests in the test set, the same for the three comparisons.  $N_s$: the number of seeds.  The error of a seed is the mean of its final 5\% of the repetitions.  A ratio X/Y is the median over the seeds of the per-seed ratio of the error of X to that of Y, so below 1 X tracked better.  $p$ is that of the paired signed-rank test on the per-seed errors after Holm\textquotesingle s correction, significant below 0.05.  ref/E and rc/E: the ELSTR+ref and the ELSTR+rc against the ELSTR.  ref/L: the ELSTR+ref against the LSTR.}
\label{tab:pB_bf_holm_a}
\setlength{\tabcolsep}{4pt}
\begin{tabular}{@{}llrrrrrrrr@{}}
\toprule
Condition & Test set & $m$ & $N_s$ & ref/E & $p$ & rc/E & $p$ & ref/L & $p$ \\
\midrule
\multicolumn{10}{@{}l}{\it Nominal task} \\
Six-link N0 & fam.+rep. & 18 & 50 & 0.59 & $3.2{\cdot}10^{-14}$ & 0.54 & $2.8{\cdot}10^{-13}$ & 0.55 & $3.2{\cdot}10^{-14}$ \\
Six-link N1 & fam.+rep. & 18 & 50 & 0.63 & 0.056 & 0.71 & 1.00 & 0.69 & 0.057 \\
Six-link abs. N0 & fam.+rep. & 18 & 50 & 0.90 & $4.8{\cdot}10^{-10}$ & 0.95 & 0.002 & 1.18 & $1.6{\cdot}10^{-8}$ \\
Six-link abs. N1 & fam.+rep. & 18 & 50 & 0.84 & $3.2{\cdot}10^{-14}$ & 0.86 & $6.0{\cdot}10^{-14}$ & 0.94 & $3.7{\cdot}10^{-7}$ \\
Pelican S0 & fam.+rep. & 18 & 50 & 0.996 & 0.15 & 1.002 & 1.00 & 0.41 & $3.2{\cdot}10^{-14}$ \\
Pelican T0 & fam.+rep. & 18 & 50 & 0.97 & $3.2{\cdot}10^{-14}$ & 0.97 & $3.2{\cdot}10^{-14}$ & 1.05 & $1.9{\cdot}10^{-10}$ \\
PUMA 560 S0 & fam.+rep. & 18 & 50 & 0.51 & $3.2{\cdot}10^{-14}$ & 0.60 & $8.4{\cdot}10^{-10}$ & 0.55 & $3.2{\cdot}10^{-14}$ \\
PUMA 560 T0 & fam.+rep. & 18 & 50 & 0.99 & $7.5{\cdot}10^{-8}$ & 0.99 & $2.5{\cdot}10^{-4}$ & 1.11 & $3.2{\cdot}10^{-14}$ \\
Delta S0 & fam.+rep. & 18 & 20 & 0.18 & $2.3{\cdot}10^{-5}$ & 1.02 & 0.003 & 0.18 & $2.1{\cdot}10^{-5}$ \\
Delta T0 & fam.+rep. & 18 & 20 & 1.0002 & 0.21 & 1.0001 & 1.00 & 1.19 & $2.1{\cdot}10^{-5}$ \\
Pelican G0 & gyro+2 ms & 4 & 50 & 0.92 & $7.1{\cdot}10^{-15}$ & 0.98 & $1.0{\cdot}10^{-5}$ & 0.94 & $9.3{\cdot}10^{-12}$ \\
PUMA 560 G0 & gyro+2 ms & 4 & 50 & 0.84 & $7.1{\cdot}10^{-15}$ & 1.003 & 0.001 & 0.84 & $7.1{\cdot}10^{-15}$ \\
Delta 2 ms S0 & gyro+2 ms & 4 & 20 & 0.18 & $3.8{\cdot}10^{-6}$ & 1.11 & $7.6{\cdot}10^{-6}$ & 0.17 & $3.8{\cdot}10^{-6}$ \\
Delta 2 ms T0 & gyro+2 ms & 4 & 20 & 0.9997 & 0.11 & 0.9998 & 0.93 & 1.17 & $3.8{\cdot}10^{-6}$ \\
Muscle S0 & muscle & 10 & 50 & 0.56 & $1.8{\cdot}10^{-14}$ & 0.53 & $1.8{\cdot}10^{-14}$ & 0.61 & $1.8{\cdot}10^{-14}$ \\
Muscle T0 & muscle & 10 & 50 & 0.98 & 0.002 & 1.001 & 1.00 & 1.07 & $4.1{\cdot}10^{-7}$ \\
\multicolumn{10}{@{}l}{\it Changing trips} \\
Six-link N0 & trips & 14 & 20 & 0.76 & $2.7{\cdot}10^{-5}$ & 0.71 & $5.7{\cdot}10^{-4}$ & 0.71 & $2.7{\cdot}10^{-5}$ \\
Six-link N1 & trips & 14 & 20 & 0.69 & $2.7{\cdot}10^{-5}$ & 0.70 & 0.21 & 0.73 & $4.8{\cdot}10^{-5}$ \\
Six-link abs. N0 & trips & 14 & 20 & 0.96 & 0.49 & 1.04 & 0.075 & 0.91 & 0.036 \\
Six-link abs. N1 & trips & 14 & 20 & 0.95 & 0.033 & 1.05 & 0.14 & 0.92 & 0.080 \\
Pelican S0 & trips & 14 & 20 & 1.03 & $2.7{\cdot}10^{-5}$ & 1.03 & 0.005 & 0.42 & $2.7{\cdot}10^{-5}$ \\
Pelican T0 & trips & 14 & 20 & 0.99 & 0.11 & 0.99 & 0.009 & 1.11 & $2.7{\cdot}10^{-5}$ \\
Pelican G0 & trips & 14 & 20 & 0.95 & $2.7{\cdot}10^{-5}$ & 0.99 & 0.14 & 1.02 & 0.43 \\
PUMA 560 S0 & trips & 14 & 20 & 0.57 & $2.7{\cdot}10^{-5}$ & 0.71 & $2.7{\cdot}10^{-5}$ & 0.68 & $2.7{\cdot}10^{-5}$ \\
PUMA 560 T0 & trips & 14 & 20 & 0.997 & 0.49 & 0.999 & 1.00 & 1.10 & $2.7{\cdot}10^{-5}$ \\
PUMA 560 G0 & trips & 14 & 20 & 0.85 & $2.7{\cdot}10^{-5}$ & 1.02 & 0.13 & 0.87 & $5.3{\cdot}10^{-4}$ \\
Delta S0 & trips & 14 & 20 & 0.26 & $2.7{\cdot}10^{-5}$ & 1.02 & 0.011 & 0.27 & $2.7{\cdot}10^{-5}$ \\
Delta T0 & trips & 14 & 20 & 1.0001 & 0.81 & 0.9996 & 1.00 & 1.20 & $2.7{\cdot}10^{-5}$ \\
Delta 2 ms S0 & trips & 14 & 20 & 0.25 & $2.7{\cdot}10^{-5}$ & 1.09 & $2.7{\cdot}10^{-5}$ & 0.25 & $2.7{\cdot}10^{-5}$ \\
Delta 2 ms T0 & trips & 14 & 20 & 0.9995 & 0.042 & 0.9997 & 1.00 & 1.18 & $2.7{\cdot}10^{-5}$ \\
\multicolumn{10}{@{}l}{\it Task families} \\
Six-link N1 & fam.+rep. & 18 & 20 & 0.69 & 0.056 & 0.84 & 1.00 & 0.73 & 0.057 \\
Six-link abs. N1 & fam.+rep. & 18 & 20 & 0.95 & $2.3{\cdot}10^{-5}$ & 1.004 & 1.00 & 0.88 & $2.1{\cdot}10^{-5}$ \\
Pelican S0 & fam.+rep. & 18 & 20 & 1.07 & $9.3{\cdot}10^{-5}$ & 1.02 & 0.019 & 0.34 & $2.1{\cdot}10^{-5}$ \\
Pelican T0 & fam.+rep. & 18 & 20 & 0.98 & $7.6{\cdot}10^{-5}$ & 0.97 & $2.7{\cdot}10^{-5}$ & 1.08 & $2.1{\cdot}10^{-5}$ \\
PUMA 560 S0 & fam.+rep. & 18 & 20 & 0.57 & $2.3{\cdot}10^{-5}$ & 0.58 & $2.7{\cdot}10^{-5}$ & 0.60 & $2.1{\cdot}10^{-5}$ \\
PUMA 560 T0 & fam.+rep. & 18 & 20 & 0.99 & 0.006 & 0.99 & 0.085 & 1.08 & $2.1{\cdot}10^{-5}$ \\
Delta S0 & fam.+rep. & 18 & 20 & 0.23 & $2.3{\cdot}10^{-5}$ & 1.01 & 0.008 & 0.24 & $2.1{\cdot}10^{-5}$ \\
Delta T0 & fam.+rep. & 18 & 20 & 1.0001 & 0.45 & 1.001 & 1.00 & 1.19 & $2.1{\cdot}10^{-5}$ \\
\bottomrule
\end{tabular}
\end{table*}
\space
\begin{table*}[!t]\centering\scriptsize
\caption{The test sets and the adjusted $p$ of the three main comparisons of Table~\ref{tab:pB_summary}, second part, with the columns of Table~\ref{tab:pB_bf_holm_a}.}
\label{tab:pB_bf_holm_b}
\setlength{\tabcolsep}{4pt}
\begin{tabular}{@{}llrrrrrrrr@{}}
\toprule
Condition & Test set & $m$ & $N_s$ & ref/E & $p$ & rc/E & $p$ & ref/L & $p$ \\
\midrule
\multicolumn{10}{@{}l}{\it Changing payload} \\
Six-link N1 & pay.+drift & 16 & 20 & 0.52 & 0.008 & 0.66 & 1.00 & 0.58 & 0.018 \\
Six-link abs. N1 & pay.+drift & 16 & 20 & 0.84 & $3.1{\cdot}10^{-5}$ & 0.87 & $3.1{\cdot}10^{-5}$ & 0.96 & 0.004 \\
Pelican S0 & pay.+drift & 16 & 20 & 1.09 & 0.12 & 1.04 & 1.00 & 1.11 & 0.59 \\
Pelican T0 & pay.+drift & 16 & 20 & 1.04 & 0.008 & 1.01 & 1.00 & 1.06 & 0.49 \\
PUMA 560 S0 & pay.+drift & 16 & 20 & 0.67 & $3.1{\cdot}10^{-5}$ & 0.72 & $3.1{\cdot}10^{-5}$ & 0.84 & $4.0{\cdot}10^{-5}$ \\
PUMA 560 T0 & pay.+drift & 16 & 20 & 0.999 & 0.99 & 1.02 & $4.2{\cdot}10^{-5}$ & 1.14 & $3.1{\cdot}10^{-5}$ \\
Delta S0 & pay.+drift & 16 & 20 & 0.19 & $3.1{\cdot}10^{-5}$ & 0.99 & 1.00 & 0.20 & $3.1{\cdot}10^{-5}$ \\
Delta T0 & pay.+drift & 16 & 20 & 1.0004 & 0.12 & 1.0004 & 1.00 & 1.19 & $3.1{\cdot}10^{-5}$ \\
\multicolumn{10}{@{}l}{\it Drifting friction} \\
Six-link N1 & pay.+drift & 16 & 20 & 0.70 & 0.99 & 0.81 & 1.00 & 0.77 & 0.59 \\
Six-link abs. N1 & pay.+drift & 16 & 20 & 0.76 & $3.1{\cdot}10^{-5}$ & 0.78 & $3.1{\cdot}10^{-5}$ & 0.67 & $3.1{\cdot}10^{-5}$ \\
Pelican S0 & pay.+drift & 16 & 20 & 1.05 & 0.019 & 1.03 & 0.11 & 0.24 & $3.1{\cdot}10^{-5}$ \\
Pelican T0 & pay.+drift & 16 & 20 & 0.96 & $3.1{\cdot}10^{-5}$ & 0.98 & $3.1{\cdot}10^{-5}$ & 1.13 & $3.1{\cdot}10^{-5}$ \\
PUMA 560 S0 & pay.+drift & 16 & 20 & 0.61 & $3.1{\cdot}10^{-5}$ & 0.65 & $3.1{\cdot}10^{-5}$ & 0.54 & $3.1{\cdot}10^{-5}$ \\
PUMA 560 T0 & pay.+drift & 16 & 20 & 0.99 & 0.21 & 1.01 & 1.00 & 0.97 & 0.49 \\
Delta S0 & pay.+drift & 16 & 20 & 0.19 & $3.1{\cdot}10^{-5}$ & 0.99 & 0.19 & 0.17 & $3.1{\cdot}10^{-5}$ \\
Delta T0 & pay.+drift & 16 & 20 & 1.0002 & 0.99 & 1.0004 & 1.00 & 1.12 & $3.1{\cdot}10^{-5}$ \\
\multicolumn{10}{@{}l}{\it Changing tempo} \\
Six-link N1 & tempo & 8 & 20 & 0.83 & 1.00 & 0.80 & 1.00 & 0.76 & 0.33 \\
Six-link abs. N1 & tempo & 8 & 20 & 0.89 & $7.3{\cdot}10^{-4}$ & 0.97 & 1.00 & 0.80 & 0.11 \\
Pelican S0 & tempo & 8 & 20 & 1.09 & 0.008 & 1.02 & 0.95 & 0.95 & 0.93 \\
Pelican T0 & tempo & 8 & 20 & 1.003 & 1.00 & 0.99 & 0.46 & 1.19 & $1.5{\cdot}10^{-5}$ \\
PUMA 560 S0 & tempo & 8 & 20 & 1.04 & 0.57 & 1.02 & 1.00 & 1.32 & 0.009 \\
PUMA 560 T0 & tempo & 8 & 20 & 1.39 & 0.002 & 1.58 & $7.3{\cdot}10^{-4}$ & 1.49 & $6.7{\cdot}10^{-5}$ \\
Delta S0 & tempo & 8 & 20 & 0.49 & $1.5{\cdot}10^{-5}$ & 1.03 & $4.6{\cdot}10^{-5}$ & 0.50 & $1.5{\cdot}10^{-5}$ \\
Delta T0 & tempo & 8 & 20 & 1.0005 & 0.12 & 1.0001 & 1.00 & 1.19 & $1.5{\cdot}10^{-5}$ \\
\multicolumn{10}{@{}l}{\it Size of the change} \\
Delta 2 ms T0, 5\% & muscle & 10 & 20 & 0.9997 & 0.038 & 0.9996 & 1.00 & 1.17 & $1.5{\cdot}10^{-5}$ \\
Delta 2 ms T0, 10\% & muscle & 10 & 20 & 0.9997 & 0.052 & 0.9997 & 1.00 & 1.17 & $1.5{\cdot}10^{-5}$ \\
Delta 2 ms T0, 40\% & muscle & 10 & 20 & 0.9998 & 0.40 & 0.9996 & 1.00 & 1.19 & $1.5{\cdot}10^{-5}$ \\
Muscle S0, 5\% & muscle & 10 & 20 & 0.55 & $1.7{\cdot}10^{-5}$ & 0.54 & $1.7{\cdot}10^{-5}$ & 0.61 & $1.5{\cdot}10^{-5}$ \\
Muscle S0, 10\% & muscle & 10 & 20 & 0.60 & $1.7{\cdot}10^{-5}$ & 0.54 & $1.7{\cdot}10^{-5}$ & 0.63 & $1.5{\cdot}10^{-5}$ \\
Muscle S0, 40\% & muscle & 10 & 20 & 0.62 & $1.7{\cdot}10^{-5}$ & 0.59 & $1.7{\cdot}10^{-5}$ & 0.62 & $1.5{\cdot}10^{-5}$ \\
\multicolumn{10}{@{}l}{\it Muscle joint, trips} \\
Muscle S0 & muscle & 10 & 20 & 0.57 & $1.7{\cdot}10^{-5}$ & 0.56 & $1.7{\cdot}10^{-5}$ & 0.64 & $1.5{\cdot}10^{-5}$ \\
Muscle T0 & muscle & 10 & 20 & 1.002 & 0.96 & 1.02 & 1.00 & 1.10 & $4.8{\cdot}10^{-5}$ \\
\bottomrule
\end{tabular}
\end{table*}
\space
\begin{table*}[!t]\centering\scriptsize
\caption{The comparisons of Table~\ref{tab:pB_summary} with two measures of the final error.  Final 5\%: the error of a seed is the mean of its final 5\% of the $R_f$ repetitions, 3 at $R_f = 60$ and 6 at $R_f = 120$, the measure of the campaign.  Final 20: the mean of its final 20 repetitions up to $R_f$.  A ratio X/Y of a condition is the median over its seeds of the per-seed ratio of the error of X to that of Y, so below 1 X tracked better.  The ratio of a group is the median over its conditions.  W/L/T counts the conditions where X was significantly better, worse, or neither, by the paired signed-rank test after Holm\textquotesingle s correction over the test set of the condition.  The test sets are the same under both measures, and the best L/E/H and the best E/H+ref/rc members are chosen again under each.  Designators as in Table~\ref{tab:pB_designators}.}
\label{tab:pB_bf_window}
\setlength{\tabcolsep}{2.4pt}
\begin{tabular*}{\textwidth}{@{\extracolsep{\fill}}lrrrrrrrrrrrrr@{}}
\toprule
 & & \multicolumn{4}{c}{E+ref vs.\ E} & \multicolumn{4}{c}{E+rc vs.\ E} & \multicolumn{4}{c}{E+ref vs.\ L} \\
\cmidrule(lr){3-6}\cmidrule(lr){7-10}\cmidrule(lr){11-14}
 & & \multicolumn{2}{c}{final 5\%} & \multicolumn{2}{c}{final 20} & \multicolumn{2}{c}{final 5\%} & \multicolumn{2}{c}{final 20} & \multicolumn{2}{c}{final 5\%} & \multicolumn{2}{c}{final 20} \\
Group & Cond. & W/L/T & ratio & W/L/T & ratio & W/L/T & ratio & W/L/T & ratio & W/L/T & ratio & W/L/T & ratio \\
\midrule
Nominal task & 16 & 12/0/4 & 0.87 & 15/1/0 & 0.88 & 8/3/5 & 0.99 & 10/4/2 & 0.98 & 9/6/1 & 0.89 & 9/6/1 & 0.89 \\
Changing trips & 14 & 9/1/4 & 0.95 & 11/2/1 & 0.94 & 3/3/8 & 0.9997 & 3/6/5 & 0.9998 & 8/4/2 & 0.89 & 9/4/1 & 0.89 \\
Task families & 8 & 5/1/2 & 0.97 & 6/2/0 & 0.96 & 2/2/4 & 0.996 & 4/2/2 & 0.99 & 4/3/1 & 0.81 & 4/3/1 & 0.81 \\
Changing payload & 8 & 4/1/3 & 0.92 & 4/3/1 & 0.91 & 2/1/5 & 0.996 & 3/2/3 & 0.99 & 4/2/2 & 1.01 & 4/2/2 & 0.93 \\
Drifting friction & 8 & 4/1/3 & 0.86 & 5/2/1 & 0.85 & 3/0/5 & 0.98 & 4/2/2 & 0.97 & 4/2/2 & 0.72 & 5/2/1 & 0.68 \\
Changing tempo & 8 & 2/2/4 & 1.002 & 2/4/2 & 1.002 & 0/2/6 & 1.01 & 0/2/6 & 0.999 & 1/4/3 & 1.07 & 4/4/0 & 1.03 \\
Size of the change & 6 & 4/0/2 & 0.81 & 5/0/1 & 0.80 & 3/0/3 & 0.79 & 3/0/3 & 0.79 & 3/3/0 & 0.90 & 3/3/0 & 0.89 \\
Muscle joint, trips & 2 & 1/0/1 & 0.78 & 2/0/0 & 0.79 & 1/0/1 & 0.79 & 1/0/1 & 0.79 & 1/1/0 & 0.87 & 1/1/0 & 0.84 \\
\midrule
All & 70 & 41/6/23 & 0.95 & 50/14/6 & 0.94 & 22/11/37 & 0.999 & 28/18/24 & 0.99 & 34/25/11 & 0.89 & 39/25/6 & 0.89 \\
\bottomrule
\end{tabular*}
\vspace{6pt}
\begin{tabular*}{\textwidth}{@{\extracolsep{\fill}}lrrrrrrrrrrrrr@{}}
\toprule
 & & \multicolumn{4}{c}{E/H+ref/rc vs.\ L/E/H} & \multicolumn{4}{c}{E vs.\ ILC} & \multicolumn{4}{c}{E/H+ref/rc vs.\ ILC} \\
\cmidrule(lr){3-6}\cmidrule(lr){7-10}\cmidrule(lr){11-14}
 & & \multicolumn{2}{c}{final 5\%} & \multicolumn{2}{c}{final 20} & \multicolumn{2}{c}{final 5\%} & \multicolumn{2}{c}{final 20} & \multicolumn{2}{c}{final 5\%} & \multicolumn{2}{c}{final 20} \\
Group & Cond. & W/L/T & ratio & W/L/T & ratio & W/L/T & ratio & W/L/T & ratio & W/L/T & ratio & W/L/T & ratio \\
\midrule
Nominal task & 16 & 10/6/0 & 0.94 & 10/6/0 & 0.94 & 12/3/1 & 0.69 & 12/3/1 & 0.70 & 13/3/0 & 0.48 & 13/3/0 & 0.48 \\
Changing trips & 14 & 7/5/2 & 0.96 & 8/5/1 & 0.95 & 13/0/1 & 0.52 & 13/1/0 & 0.54 & 14/0/0 & 0.46 & 14/0/0 & 0.46 \\
Task families & 8 & 4/4/0 & 0.99 & 4/4/0 & 0.98 & 7/0/1 & 0.54 & 8/0/0 & 0.55 & 8/0/0 & 0.47 & 8/0/0 & 0.48 \\
Changing payload & 8 & 4/2/2 & 0.98 & 3/2/3 & 0.94 & 8/0/0 & 0.34 & 7/0/1 & 0.34 & 8/0/0 & 0.24 & 8/0/0 & 0.25 \\
Drifting friction & 8 & 4/2/2 & 0.89 & 5/3/0 & 0.88 & 8/0/0 & 0.27 & 7/0/1 & 0.29 & 8/0/0 & 0.18 & 8/0/0 & 0.18 \\
Changing tempo & 8 & 3/4/1 & 1.09 & 3/5/0 & 1.08 & 8/0/0 & 0.17 & 8/0/0 & 0.17 & 8/0/0 & 0.13 & 8/0/0 & 0.12 \\
Size of the change & 6 & 3/3/0 & 0.88 & 3/3/0 & 0.88 & 3/3/0 & 1.83 & 3/3/0 & 1.97 & 3/3/0 & 1.31 & 3/3/0 & 1.34 \\
Muscle joint, trips & 2 & 1/1/0 & 0.84 & 1/1/0 & 0.83 & 1/1/0 & 2.57 & 1/1/0 & 2.59 & 1/1/0 & 1.47 & 1/1/0 & 1.53 \\
\midrule
All & 70 & 36/27/7 & 0.96 & 37/29/4 & 0.96 & 60/7/3 & 0.42 & 59/8/3 & 0.42 & 63/7/0 & 0.33 & 63/7/0 & 0.34 \\
\bottomrule
\end{tabular*}
\end{table*}
\space

{\it By setup:}
A {\it setup} is a robot with its sensing and its sample period.
The 70 conditions come from 16 setups, with 2 to 6 conditions each, so a setup with many kinds of task weighs more in the counts.  %
Table~\ref{tab:pB_bf_setup} presents the counts and the median ratios of Table~\ref{tab:pB_summary} per setup, with the verdict of every condition unchanged.
The ELSTR+ref tracked better than the ELSTR alone in more conditions than worse on 14 of the 16 setups.  %
On the Delta robot with a velocity sensor at 1~ms it differed significantly from the ELSTR alone in none of the six conditions.  %
It tracked worse than the ELSTR alone in more conditions than better only on the Pelican with differenced velocities.  There it tracked worse by a median of 6\%, significantly in 4 of its 6 conditions and not significantly in 2.  %
Its median ratio was smallest on the Delta robot with differenced velocities, 0.21 at 1~ms and 0.22 at 2~ms.  %
Next came the muscle joint and the PUMA 560 with differenced velocities, at 0.57 and 0.59, and the serial six-link chain, at 0.67 and 0.69.  %
So the 41 conditions where it tracked better are spread over the setups and are not carried by a few of them.
The ELSTR+rc tracked better than the ELSTR alone in more conditions than worse on 7 setups, worse in more on 5, and level on 4.  %
Fourteen of its 22 wins came from three setups, the PUMA 560 and the muscle joint with differenced velocities and the Pelican with a velocity sensor.  %
On each of the five setups with a velocity sensor, the LSTR alone tracked better than the ELSTR+ref in more conditions, in 23 of their 25 in all.  %
The ELSTR alone tracked better than classical ILC on 13 of the 16 setups.  %
It tracked worse than classical ILC on the muscle joint with differenced velocities in all 5 conditions.  On the 2 conditions of the muscle joint with a velocity sensor it tracked better in one and worse in one, and on the serial chain at N0 not significantly differently.  %

{\it The test sets:}
Tables~\ref{tab:pB_bf_holm_a} and~\ref{tab:pB_bf_holm_b} list, for each of the 70 conditions, its test set of Appendix~\ref{app:setup} and the number of tests in that test set.  They also list the ratio and the adjusted $p$ of the three main comparisons.  With them every mark of the tables of Section~\ref{sec:results} can be checked.

{\it The learning layers on the H-ELSTR:}
Table~\ref{tab:pB_trans} compares every member with a learning layer with the ELSTR alone, so for the H-ELSTR+ref and the H-ELSTR+rc its ratios mix the hybrid start with the layer.
Tables~\ref{tab:pB_bf_htrans_a} and~\ref{tab:pB_bf_htrans_b} compare the two with the H-ELSTR alone instead, on the same 54 conditions whose task changes, the same seeds, and the same measures of the first repetitions.
Against the H-ELSTR alone, the H-ELSTR+ref had a significantly lower early error in 30 of the 54 conditions and a significantly higher one in 5, with a median ratio of 0.95.  %
Its worst repetition was significantly lower in 19 and significantly higher in 1, with a median ratio of 0.97.  %
Against the ELSTR, its worst repetition had a median ratio of 0.89 (Section~\ref{sec:results}), which mixes the layer with the hybrid start, and medians of per-seed ratios do not split it between the two.  %
The H-ELSTR+rc had a significantly lower early error than the H-ELSTR alone in 19 conditions and a significantly higher one in 4.  %
Its worst repetition was significantly lower in 8 and significantly higher in none, with median ratios of 0.99 for both measures.  %
By the median of each group, both members gained most under the size of the change and on the changing trips of the muscle joint.  There, with differenced velocities, their early error was 0.66 to 0.69 of that of the H-ELSTR alone.  %
For the changing trips of the muscle joint with a velocity sensor, the members with a learning layer come from the run after the second commissioning of its learned reference offset (Appendix~\ref{app:bf-comm}).  These tables, Table~\ref{tab:pB_trans}, and the tables of the final error all take them from that run.  %

{\it The window of the final error:}
The final error of a seed is the mean of its final 5\% of the repetitions, 3 of 60, which a single spike may dominate.
Table~\ref{tab:pB_bf_window} recomputes the comparisons of Table~\ref{tab:pB_summary} with the mean of the final 20 repetitions up to $R_f$, the window of Table~\ref{tab:pB_split}, with the same seeds and the same test sets.
The median ratios over all 70 conditions moved by at most 0.01, and those of single groups by up to 0.14 (the ELSTR against classical ILC under the size of the change).  The longer window, however, made more of the small differences significant.  %
With it, the ELSTR+ref tracked better than the ELSTR alone in 50 of the 70 conditions, worse in 14, and not significantly differently in 6, against 41, 6, and 23 with the final 5\%.  %
Six of the eight conditions where it newly tracked worse are on the Delta robot with a velocity sensor at 1~ms, where its ratio is 1.000 to three digits.  %
The other two are the payload on the Pelican and the tempo on the PUMA 560, both with differenced velocities, at 1.055 and 1.15 with the final 20 repetitions.  %
The ELSTR+rc tracked better than the ELSTR alone in 28, worse in 18, and not significantly differently in 24, against 22, 11, and 37.  %
Against classical ILC the counts hardly moved: the ELSTR went from 60, 7, and 3 to 59, 8, and 3, and E/H+ref/rc stayed at 63, 7, and 0.  %
On the Delta robot with differenced velocities at 1~ms, the verdicts of the ELSTR+rc turned over, from 0 conditions better, 4 worse, and 2 level to 4, 0, and 2.  %
There its error was still rising at $R_f$ (Section~\ref{sec:rescorr}), which the stopping rule of Appendix~\ref{app:setup}, made to detect a controller that still improves, does not catch.

{\it The iteration matrices on a trip:}
Proposition~\ref{prop:rc} treats the filters and the maps of the two layers as multipliers at every frequency, an approximation on a trip of finite length.
On a trip of $N$ samples from rest they are $N \times N$ matrices, and the mean learned signal of each layer follows a linear recursion from trip to trip about its fixed point.
Its iteration matrix is $\mathbf{I} - \phi_b \mathbf{Q}_b \mathbf{G}_c$ for the correction and $\mathbf{Q}(\mathbf{I} - \phi_d \mathbf{S}_{\nu}\mathbf{G}_{d,c})$ for the learned reference offset.  Here $\mathbf{S}_{\nu}$ shifts by the lead $\nu_{\mathrm{L}}$, and $\mathbf{Q}$, $\mathbf{Q}_b$, $\mathbf{G}_c$, and $\mathbf{G}_{d,c}$ are the $N \times N$ matrices of $Q$, $Q_b$, and of $G$ and $G_d$ at the gain $c$.   %
Table~\ref{tab:pB_bf_iter} builds both for the five setups with differenced velocities, with the filters of the code and their ends, and with the model of one joint of Equation~\ref{eq:tg}, simulated on the trip.  %
The spectral radius of an iteration matrix decides whether the mean learned signal converges over many trips.  The norm of $k$ iterations bounds how much $k$ trips can enlarge its departure from the fixed point.
For the learned reference offset, a single trip may enlarge the departure by up to 28\%, on the PUMA 560, but $R_f$ trips shrink it below $10^{-5}$ on every setup.  %
For the correction, the Eigenvectors of the largest Eigenvalues lie at the start of the trip, and with a filter of the same magnitude and without ends, the spectral radius is 1.  %
So the growth of the mean correction comes from the ends of the filter at the start of the trip, which an analysis in frequency does not see.
In the model, it may grow in those directions over the $R_f$ trips of the runs.  The factor is up to 1.6 on the PUMA 560, 3.9 on the muscle joint, 11 on the Pelican, 12 on the Delta robot at 1~ms, and 33 at 2~ms.  %
This is a worst case over the directions, and it does not say how much the residual excites them.
Over 1000 trips the factor exceeds $10^{13}$ on the Delta robot at 2~ms, a growth that the analysis in frequency of Section~\ref{sec:rescorr} shows only as the lack of contraction above the crossover.  %
The learned reference offset, which filters its whole update, contracts with the same kind of ends.  The correction filters only its increment, so Proposition~\ref{prop:rc} does not settle the stability of the correction over many trips on a trip of finite length.

{\it A changing tempo on the PUMA 560:}
The tempo on the PUMA 560 shows the trade-off of Section~\ref{sec:trips} with every other setting the same.
With a velocity sensor, the ELSTR+ref and the ELSTR+rc tracked 1\% better than the ELSTR alone on the repeated task.  Under the tempo, with the same settings, they had 1.39 and 1.58 times its error, the median of the per-seed ratios.  %
With differenced velocities, the ELSTR+ref had half the error of the ELSTR alone on the repeated task, 0.061 against 0.121~mrad, and under the tempo a per-seed ratio of 1.04 that is not significant.  %
Classical ILC commissioned on the nominal task, with a velocity sensor, rose from 0.187~mrad on the repeated task to 2.80~mrad under the tempo, 15 times.  Its feedback alone had 14.0 and 14.1~mrad.  Its rise is thus the floor of Remark~\ref{prop:floor}(b) and the factor of Equation~\ref{eq:amplify}, which the runs do not separate.  %

{\it Successive trips and lost repetitions:} %
A rerun of the runs of Table~\ref{tab:pB_split} reproduced its totals.  In it, the deviations of successive trips from the persistent mean were pooled over the joints and the samples.  Their median lag-one correlation over the seeds was $-0.41$ for all three members on the repeated task of the Pelican with differenced velocities and $-0.32$ to $-0.30$ on its changing trips.  A variation independent from trip to trip would yield about $-0.05$.  On the other rows the correlation was $-0.14$ to $0.65$.  %
On the repeated task of the serial chain at N1, with 50 seeds, the ELSTR+ref and the ELSTR+rc lost 9.9\% and 10.7\% of the repetitions up to $R_f$.  Their 95\% bootstrap intervals over the seeds are 3.4 to 17.7\% and 3.9 to 18.9\%.  The ELSTR alone lost 1.9\%, and the H-ELSTR+ref and the H-ELSTR+rc 1.0\% and 0.4\%.  %
Under the drift at N1, with 20 seeds, their shares of 12.4\% and 14.2\% have the intervals 1.5 to 26.8\% and 0.7 to 30.2\%.  %
Each of the five members lost its repetitions on 11 to 14 of the 50 seeds and on 4 or 5 of the 20.  Of these seeds, 11 and 4 are the same for all five.  %

{\it The base commissioned jointly:} %
Table~\ref{tab:pB_bf_neweps} lists every condition of Table~\ref{tab:pB_neweps}.
On the Delta robot the ELSTR alone on the new base had 0.093 to 0.11 of its error on the old base in all eight conditions.  The ELSTR with integral action on the old base had 0.28 to 0.52.  %
Commissioned again on the new base, the learned reference offset took the learning gain 0.025 on the PUMA 560 and 0.05 and 0.1 on the Delta robot at 1 and 2~ms instead of 0.2.  The correction took 0.3 instead of 0.05 and 0.025 on the Pelican and the PUMA 560.  Both layers kept their settings on the muscle joint.  %
\space %

\clearpage   %
\makeatletter\global\@colroom\@colht\global\vsize\@colht\makeatother   %
\raggedbottom   %
\section*{Acknowledgment}
The original research, the conception of the ideas, the derivations, the implementation, and the draft were done by the author without AI tools.  Claude Opus 5.5 (Anthropic)~\cite{r-m:anthropic-2026} was used, under the author's direction, for extending simulations, experiments, graphics, literature search, and editing part of the text.  The author reviewed and revised all of its output and takes full responsibility for the content of the paper.
\enlargethispage{3\baselineskip}   %

\bibliographystyle{IEEEtranDOI}
\bibliography{references}

\end{document}